\documentclass[longauth]{aa}  
\usepackage{graphicx}
\usepackage{txfonts}
\usepackage[colorlinks=true,
            linkcolor=blue,
            citecolor=blue,
            urlcolor=blue]{hyperref}
\newcommand{\orcit}[1]{\protect\href{https://orcid.org/#1}{\protect\includegraphics[width=8pt]{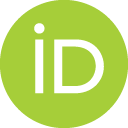}}}
\usepackage{color,soul}
\usepackage[svgnames]{xcolor}
\usepackage{ulem}
\usepackage{ragged2e}
\usepackage{multirow}
\usepackage{siunitx}
\usepackage{booktabs}
\usepackage{caption}
\usepackage{placeins}
\providecommand{\nolinenumbers}{}

\begin{document} 

   \title{\textit{Gaia} Data Release 4: Star clusters\thanks{This paper contains tables that are made available only through the \textit{Gaia} archive under performance verification.}}
   \subtitle{Detection, dynamics, and stellar variability}
   \titlerunning{Star clusters}

\author{
{\it Gaia} Collaboration
\and A.~Castro-Ginard\orcit{0000-0002-9419-3725}\inst{\ref{inst:0001},\ref{inst:0002},\ref{inst:0003}}
\and S.~Moreira\orcit{0009-0008-5421-9979}\inst{\ref{inst:0004},\ref{inst:0005}}
\and E.~Poggio\orcit{0000-0003-3793-8505}\inst{\ref{inst:0006}}
\and D.~Almeida\orcit{0009-0007-7230-1434}\inst{\ref{inst:0004},\ref{inst:0005},\ref{inst:0009}}
\and M.~Weiler\inst{\ref{inst:0003},\ref{inst:0002},\ref{inst:0001}}
\and I.N.~Kallimanis\orcit{0009-0003-9842-7087}\inst{\ref{inst:0013},\ref{inst:0014}}
\and E.~Pancino\orcit{0000-0003-0788-5879}\inst{\ref{inst:0015}}
\and C.~Soubiran\orcit{0000-0003-3304-8134}\inst{\ref{inst:0016}}
\and R.~Blomme\orcit{0000-0002-2526-346X}\inst{\ref{inst:0017}}
\and M.A.~Barstow\orcit{0000-0002-7116-3259}\inst{\ref{inst:0018}}
\and F.~Anders\orcit{0000-0003-4524-9363}\inst{\ref{inst:0002},\ref{inst:0001},\ref{inst:0003}}
\and L.~Balaguer-N\'{u}\~{n}ez\orcit{0000-0001-9789-7069}\inst{\ref{inst:0003},\ref{inst:0002},\ref{inst:0001}}
\and J.M.~Carrasco\orcit{0000-0002-3029-5853}\inst{\ref{inst:0001},\ref{inst:0002},\ref{inst:0003}}
\and L.~Casamiquela\orcit{0000-0001-5238-8674}\inst{\ref{inst:0028}}
\and C.~Fabricius\orcit{0000-0003-2639-1372}\inst{\ref{inst:0003},\ref{inst:0002},\ref{inst:0001}}
\and C.~Jordi\orcit{0000-0001-5495-9602}\inst{\ref{inst:0002},\ref{inst:0003},\ref{inst:0034}}
\and X.~Luri\orcit{0000-0001-5428-9397}\inst{\ref{inst:0002},\ref{inst:0001},\ref{inst:0003}}
\and E.~Masana\orcit{0000-0002-4819-329X}\inst{\ref{inst:0003},\ref{inst:0002},\ref{inst:0001}}
\and A.~Moitinho\orcit{0000-0003-0822-5995}\inst{\ref{inst:0004},\ref{inst:0005}}
\and A.~Vallenari\orcit{0000-0003-0014-519X}\inst{\ref{inst:0013}}
\and A.G.A.~Brown\orcit{0000-0002-7419-9679}\inst{\ref{inst:0044}}
\and J.~Sahlmann\orcit{0000-0001-9525-3673}\inst{\ref{inst:0045}}
\and J.H.J.~de Bruijne\orcit{0000-0001-6459-8599}\inst{\ref{inst:0046}}
\and T.~Prusti\orcit{0000-0003-3120-7867}\inst{\ref{inst:0047},\ref{inst:0046}}
\and F.~Arenou\orcit{0000-0003-2837-3899}\inst{\ref{inst:0049},\ref{inst:0028}}
\and C.~Babusiaux\orcit{0000-0002-7631-348X}\inst{\ref{inst:0051}}
\and J.~Bakker\inst{\ref{inst:0045}}
\and A.~Barbier\orcit{0009-0004-0983-931X}\inst{\ref{inst:0053}}
\and M.~Biermann\orcit{0000-0002-5791-9056}\inst{\ref{inst:0054}}
\and O.L.~Creevey\orcit{0000-0003-1853-6631}\inst{\ref{inst:0055}}
\and C.~Ducourant\orcit{0000-0003-4843-8979}\inst{\ref{inst:0016}}
\and D.W.~Evans\orcit{0000-0002-6685-5998}\inst{\ref{inst:0057}}
\and L.~Eyer\orcit{0000-0002-0182-8040}\inst{\ref{inst:0058}}
\and S.A.~Klioner\orcit{0000-0003-4682-7831}\inst{\ref{inst:0059}}
\and U.~Lammers\orcit{0000-0001-8309-3801}\inst{\ref{inst:0045}}
\and L.~Lindegren\orcit{0000-0002-5443-3026}\inst{\ref{inst:0061}}
\and F.~Mignard\orcit{0000-0002-9525-6505}\inst{\ref{inst:0055}}
\and S.~Randich\orcit{0000-0003-2438-0899}\inst{\ref{inst:0015}}
\and P.~Sartoretti\orcit{0000-0002-6574-7565}\inst{\ref{inst:0049},\ref{inst:0028}}
\and R.~Smiljanic\orcit{0000-0003-0942-7855}\inst{\ref{inst:0066}}
\and P.~Tanga\orcit{0000-0002-2718-997X}\inst{\ref{inst:0055},\ref{inst:0015}}
\and D.~Teyssier\orcit{0000-0002-6261-5292}\inst{\ref{inst:0045},\ref{inst:0070}}
\and N.A.~Walton\orcit{0000-0003-3983-8778}\inst{\ref{inst:0057}}
\and C.~Aerts\orcit{0000-0003-1822-7126}\inst{\ref{inst:0072},\ref{inst:0073},\ref{inst:0074}}
\and C.A.L.~Bailer-Jones\inst{\ref{inst:0074}}
\and U.~Bastian\orcit{0000-0002-8667-1715}\inst{\ref{inst:0054}}
\and M.~Cropper\orcit{0000-0003-4571-9468}\inst{\ref{inst:0077}}
\and R.~Drimmel\orcit{0000-0002-1777-5502}\inst{\ref{inst:0006}}
\and A.~Hutton\inst{\ref{inst:0045}}
\and F.~Jansen\inst{\ref{inst:0080}}
\and D.~Katz\orcit{0000-0001-7986-3164}\inst{\ref{inst:0028}}
\and M.G.~Lattanzi\orcit{0000-0003-0429-7748}\inst{\ref{inst:0006},\ref{inst:0083}}
\and C.~Nicolas\inst{\ref{inst:0053}}
\and F.~Th\'{e}venin\orcit{0000-0002-5032-2476}\inst{\ref{inst:0055}}
\and F.~van Leeuwen\orcit{0000-0003-1781-4441}\inst{\ref{inst:0057}}
\and R.~Andrae\orcit{0000-0001-8006-6365}\inst{\ref{inst:0074},\ref{inst:0088}}
\and M.~Audard\orcit{0000-0003-4721-034X}\inst{\ref{inst:0058}}
\and J.~Casta\~{n}eda\orcit{0000-0001-7820-946X}\inst{\ref{inst:0090},\ref{inst:0002},\ref{inst:0003}}
\and F.~De Angeli\orcit{0000-0003-1879-0488}\inst{\ref{inst:0057}}
\and M.~Fouesneau\orcit{0000-0001-9256-5516}\inst{\ref{inst:0074}}
\and Y.~Fr\'{e}mat\orcit{0000-0002-4645-6017}\inst{\ref{inst:0017}}
\and L.~Galluccio\orcit{0000-0002-8541-0476}\inst{\ref{inst:0055},\ref{inst:0097}}
\and A.~Guerrier\orcit{0009-0009-8218-5670}\inst{\ref{inst:0053}}
\and U.~Heiter\orcit{0000-0001-6825-1066}\inst{\ref{inst:0099}}
\and R.~Messineo\inst{\ref{inst:0100}}
\and K.~Nienartowicz\orcit{0000-0001-5415-0547}\inst{\ref{inst:0101},\ref{inst:0102}}
\and F.~Pailler\orcit{0000-0002-4834-481X}\inst{\ref{inst:0053}}
\and P.~Panuzzo\orcit{0000-0002-0016-8271}\inst{\ref{inst:0049},\ref{inst:0028}}
\and W.~Roux\orcit{0000-0002-7816-1950}\inst{\ref{inst:0053}}
\and G.M.~Seabroke\orcit{0000-0003-4072-9536}\inst{\ref{inst:0077}}
\and R.~Sordo\orcit{0000-0003-4979-0659}\inst{\ref{inst:0013}}
\and G.~Gracia-Abril\orcit{0009-0002-3537-2982}\inst{\ref{inst:0109},\ref{inst:0054}}
\and A.~Mora\inst{\ref{inst:0070}}
\and J.~Portell\orcit{0000-0002-8886-8925}\inst{\ref{inst:0090},\ref{inst:0002},\ref{inst:0003}}
\and M.~Altmann\orcit{0000-0002-0530-0913}\inst{\ref{inst:0054},\ref{inst:0116}}
\and K.~Benson\inst{\ref{inst:0077}}
\and J.~Berthier\orcit{0000-0003-1846-6485}\inst{\ref{inst:0116}}
\and P.W.~Burgess\orcit{0009-0002-6668-4559}\inst{\ref{inst:0057}}
\and D.~Busonero\orcit{0000-0002-3903-7076}\inst{\ref{inst:0006}}
\and G.~Busso\orcit{0000-0003-0937-9849}\inst{\ref{inst:0057}}
\and H.~C\'{a}novas\orcit{0000-0001-7668-8022}\inst{\ref{inst:0070}}
\and B.~Carry\orcit{0000-0001-5242-3089}\inst{\ref{inst:0055}}
\and A.~Cellino\orcit{0000-0002-6645-334X}\inst{\ref{inst:0006}}
\and N.~Cheek\inst{\ref{inst:0125}}
\and G.~Clementini\orcit{0000-0001-9206-9723}\inst{\ref{inst:0126}}
\and Y.~Damerdji\orcit{0000-0002-3107-4024}\inst{\ref{inst:0127},\ref{inst:0128},\ref{inst:0129}}
\and M.~Davidson\orcit{0000-0001-9271-4411}\inst{\ref{inst:0130}}
\and P.~de Teodoro\inst{\ref{inst:0045}}
\and L.~Delchambre\orcit{0000-0003-2559-408X}\inst{\ref{inst:0128}}
\and A.~Dell'Oro\orcit{0000-0003-1561-9685}\inst{\ref{inst:0015}}
\and E.~Fraile Garcia\orcit{0000-0001-7742-9663}\inst{\ref{inst:0134}}
\and D.~Garabato\orcit{0000-0002-7133-6623}\inst{\ref{inst:0135},\ref{inst:0136}}
\and P.~Garc\'{i}a-Lario\orcit{0000-0003-4039-8212}\inst{\ref{inst:0045}}
\and N.~Garralda Torres\inst{\ref{inst:0138}}
\and P.~Gavras\orcit{0000-0002-4383-4836}\inst{\ref{inst:0134}}
\and R.~Haigron\inst{\ref{inst:0049},\ref{inst:0028}}
\and N.C.~Hambly\orcit{0000-0002-9901-9064}\inst{\ref{inst:0130}}
\and D.L.~Harrison\orcit{0000-0001-8687-6588}\inst{\ref{inst:0057}}
\and D.~Hatzidimitriou\orcit{0000-0002-5415-0464}\inst{\ref{inst:0144}}
\and J.~Hern\'{a}ndez\orcit{0000-0002-0361-4994}\inst{\ref{inst:0045}}
\and S.T.~Hodgkin\orcit{0000-0002-5470-3962}\inst{\ref{inst:0057}}
\and B.~Holl\orcit{0000-0001-6220-3266}\inst{\ref{inst:0058},\ref{inst:0102}}
\and S.~Jamal\orcit{0000-0002-3929-6668}\inst{\ref{inst:0074}}
\and G.~Jevardat de Fombelle\orcit{0000-0001-6166-8221}\inst{\ref{inst:0058}}
\and S.~Jordan\orcit{0000-0001-6316-6831}\inst{\ref{inst:0054}}
\and A.~Krone-Martins\orcit{0000-0002-2308-6623}\inst{\ref{inst:0152},\ref{inst:0153}}
\and A.C.~Lanzafame\orcit{0000-0002-2697-3607}\inst{\ref{inst:0154},\ref{inst:0155}}
\and A.~Lobel\orcit{0000-0001-5030-019X}\inst{\ref{inst:0017}}
\and W.~L\"{o}ffler\orcit{0009-0003-1319-5601}\inst{\ref{inst:0054}}
\and A.~Lorca\orcit{0000-0002-7985-250X}\inst{\ref{inst:0158}}
\and O.~Marchal\orcit{0000-0001-7461-8928}\inst{\ref{inst:0159}}
\and P.M.~Marrese\orcit{0000-0002-8162-3810}\inst{\ref{inst:0097},\ref{inst:0161}}
\and P.~Montegriffo\orcit{0000-0001-5013-5948}\inst{\ref{inst:0126}}
\and K.~Muinonen\orcit{0000-0001-8058-2642}\inst{\ref{inst:0163},\ref{inst:0164}}
\and M.~Nu\~{n}ez Campos\inst{\ref{inst:0158}}
\and I.~Oreshina-Slezak\inst{\ref{inst:0055}}
\and P.~Osborne\orcit{0000-0003-4482-3538}\inst{\ref{inst:0057}}
\and T.~Pauwels\inst{\ref{inst:0017}}
\and A.~Recio-Blanco\orcit{0000-0002-6550-7377}\inst{\ref{inst:0055}}
\and M.~Riello\orcit{0000-0002-3134-0935}\inst{\ref{inst:0057}}
\and A.C.~Robin\orcit{0000-0001-8654-9499}\inst{\ref{inst:0171}}
\and T.~Roegiers\orcit{0000-0002-1231-4440}\inst{\ref{inst:0172}}
\and L.M.~Sarro\orcit{0000-0002-5622-5191}\inst{\ref{inst:0173}}
\and C.~Siopis\orcit{0000-0002-6267-2924}\inst{\ref{inst:0174},\ref{inst:0175}}
\and M.~Smith\inst{\ref{inst:0077}}
\and A.~Sozzetti\orcit{0000-0002-7504-365X}\inst{\ref{inst:0006}}
\and E.~Utrilla\inst{\ref{inst:0178}}
\and K.~Weingrill\orcit{0000-0002-8163-2493}\inst{\ref{inst:0179}}
\and H.~Zhao\orcit{0000-0003-2645-6869}\inst{\ref{inst:0180}}
\and U.~Abbas\orcit{0000-0002-5076-766X}\inst{\ref{inst:0006}}
\and P.~\'{A}brah\'{a}m\orcit{0000-0001-6015-646X}\inst{\ref{inst:0182},\ref{inst:0183}}
\and A.~Abreu Aramburu\orcit{0000-0003-3959-0856}\inst{\ref{inst:0184}}
\and S.~Ahmed\orcit{0000-0001-8304-5586}\inst{\ref{inst:0057}}
\and V.S.~Akhmetov\orcit{0000-0001-8824-9385}\inst{\ref{inst:0006},\ref{inst:0187},\ref{inst:0188}}
\and B.~Alessi\orcit{0000-0003-3900-0254}\inst{\ref{inst:0004}}
\and G.~Altavilla\orcit{0000-0002-9934-1352}\inst{\ref{inst:0097},\ref{inst:0161}}
\and M.A.~\'{A}lvarez\orcit{0000-0002-6786-2620}\inst{\ref{inst:0135},\ref{inst:0136}}
\and R.I.~Anderson\orcit{0000-0001-8089-4419}\inst{\ref{inst:0194}}
\and E.~Anglada Varela\orcit{0000-0001-7563-0689}\inst{\ref{inst:0158}}
\and T.~Antoja\orcit{0000-0003-2595-5148}\inst{\ref{inst:0002},\ref{inst:0001},\ref{inst:0003}}
\and S.~Baig\orcit{0009-0004-8992-680X}\inst{\ref{inst:0199}}
\and D.~Baines\orcit{0000-0002-6923-3756}\inst{\ref{inst:0045}}
\and S.G.~Baker\orcit{0000-0002-6436-1257}\inst{\ref{inst:0077}}
\and Z.~Balog\orcit{0000-0003-1748-2926}\inst{\ref{inst:0054}}
\and C.~Barache\inst{\ref{inst:0116}}
\and A.~Barbieri\orcit{0009-0004-8303-0076}\inst{\ref{inst:0014},\ref{inst:0013},\ref{inst:0058}}
\and S.~Bartolom\'{e}\orcit{0000-0002-6290-6030}\inst{\ref{inst:0090},\ref{inst:0002},\ref{inst:0003}}
\and D.~Bashi\orcit{0000-0002-9035-2645}\inst{\ref{inst:0210},\ref{inst:0211},\ref{inst:0057}}
\and J.-L.~Bassilana\inst{\ref{inst:0213}}
\and N.~Baudeau\orcit{0009-0002-9116-3296}\inst{\ref{inst:0214}}
\and U.~Becciani\orcit{0000-0002-4389-8688}\inst{\ref{inst:0154}}
\and M.~Bellazzini\orcit{0000-0001-8200-810X}\inst{\ref{inst:0126}}
\and W.~Beordo\orcit{0000-0002-5094-1306}\inst{\ref{inst:0006},\ref{inst:0218}}
\and M.~Bernet\orcit{0000-0001-7503-1010}\inst{\ref{inst:0002},\ref{inst:0001},\ref{inst:0003}}
\and C.~Bertolotto\inst{\ref{inst:0100}}
\and S.~Bertone\orcit{0000-0001-9885-8440}\inst{\ref{inst:0006},\ref{inst:0224}}
\and L.~Bianchi\orcit{0000-0002-7999-4372}\inst{\ref{inst:0225}}
\and A.~Binnenfeld\orcit{0000-0002-9319-3838}\inst{\ref{inst:0226}}
\and J.~Bland-Hawthorn\orcit{0000-0001-7516-4016}\inst{\ref{inst:0227}}
\and T.~Boch\orcit{0000-0001-5818-2781}\inst{\ref{inst:0159}}
\and C.~Boeche\inst{\ref{inst:0013}}
\and F.~Boix Duran\orcit{0009-0000-6092-1256}\inst{\ref{inst:0003},\ref{inst:0002},\ref{inst:0001}}
\and A.~Bombrun\inst{\ref{inst:0233}}
\and D.~Bossini\orcit{0000-0002-9480-8400}\inst{\ref{inst:0014},\ref{inst:0013}}
\and S.~Bouquillon\inst{\ref{inst:0116}}
\and J.~Braine\orcit{0000-0003-1740-1284}\inst{\ref{inst:0016}}
\and L.~Bramante\inst{\ref{inst:0100}}
\and E.~Breedt\orcit{0000-0001-6180-3438}\inst{\ref{inst:0057}}
\and N.~Brouillet\orcit{0000-0002-3274-7024}\inst{\ref{inst:0016}}
\and B.~Bucciarelli\orcit{0000-0002-5303-0268}\inst{\ref{inst:0006},\ref{inst:0218}}
\and A.G.~Butkevich\orcit{0000-0002-4098-3588}\inst{\ref{inst:0006}}
\and R.~Buzzi\orcit{0000-0001-9389-5701}\inst{\ref{inst:0006}}
\and I.~Caballero\orcit{0000-0001-7675-7956}\inst{\ref{inst:0245}}
\and D.~Cabezas\inst{\ref{inst:0125}}
\and E.~Caffau\orcit{0000-0001-6011-6134}\inst{\ref{inst:0028}}
\and R.~Cancelliere\orcit{0000-0002-9120-3799}\inst{\ref{inst:0248}}
\and T.~Cantat-Gaudin\orcit{0000-0001-8726-2588}\inst{\ref{inst:0074}}
\and D.~Capilla Guilarte\inst{\ref{inst:0057}}
\and R.~Carballo\orcit{0000-0001-7412-2498}\inst{\ref{inst:0251}}
\and M.I.~Carnerero\orcit{0000-0001-5843-5515}\inst{\ref{inst:0006}}
\and A.R.~Casey\orcit{0000-0003-0174-0564}\inst{\ref{inst:0253},\ref{inst:0254}}
\and M.~Castellani\orcit{0000-0002-7650-7428}\inst{\ref{inst:0097}}
\and V.~Cesare\orcit{0000-0003-1119-4237}\inst{\ref{inst:0256}}
\and S.~Chamarthi\inst{\ref{inst:0057}}
\and P.~Charlot\orcit{0000-0002-9142-716X}\inst{\ref{inst:0016}}
\and C.~Chaudet\orcit{0000-0003-2535-0202}\inst{\ref{inst:0102}}
\and L.~Chemin\orcit{0000-0002-3834-7937}\inst{\ref{inst:0260},\ref{inst:0159}}
\and A.~Chiavassa\orcit{0000-0003-3891-7554}\inst{\ref{inst:0055}}
\and N.~Chornay\orcit{0000-0002-8767-3907}\inst{\ref{inst:0102}}
\and D.~Chosson\orcit{0009-0009-2092-5514}\inst{\ref{inst:0049},\ref{inst:0028}}
\and M.~Chritin\inst{\ref{inst:0058}}
\and W.J.~Cooper\orcit{0000-0003-3501-8967}\inst{\ref{inst:0199},\ref{inst:0006}}
\and T.~Cornez\inst{\ref{inst:0213}}
\and A.~Couanon\inst{\ref{inst:0213}}
\and S.~Cowell\inst{\ref{inst:0057}}
\and N.~Cristi-Cambiaso\orcit{0009-0005-2053-1671}\inst{\ref{inst:0055},\ref{inst:0273}}
\and M.~Crosta\orcit{0000-0003-4369-3786}\inst{\ref{inst:0006},\ref{inst:0275}}
\and C.~Crowley\orcit{0000-0002-9391-9360}\inst{\ref{inst:0276}}
\and M.~Cruz Reyes\orcit{0000-0003-2443-173X}\inst{\ref{inst:0277}}
\and C.~Dafonte\orcit{0000-0003-4693-7555}\inst{\ref{inst:0135},\ref{inst:0136}}
\and M.~Dal Ponte\orcit{0000-0003-1056-2747}\inst{\ref{inst:0013}}
\and M.~David\orcit{0000-0002-4172-3112}\inst{\ref{inst:0281}}
\and P.~de Laverny\orcit{0000-0002-2817-4104}\inst{\ref{inst:0055}}
\and R.~De March\orcit{0000-0003-0567-842X}\inst{\ref{inst:0100}}
\and J.~De Ridder\orcit{0000-0001-6726-2863}\inst{\ref{inst:0072}}
\and G.~De Somma\orcit{0000-0002-5819-3461}\inst{\ref{inst:0285},\ref{inst:0286}}
\and R.~de Souza\orcit{0009-0007-7669-0254}\inst{\ref{inst:0287}}
\and A.~de Torres\inst{\ref{inst:0276}}
\and E.F.~del Peloso\inst{\ref{inst:0054}}
\and M.~Delbo\orcit{0000-0002-8963-2404}\inst{\ref{inst:0055}}
\and A.~Delgado\inst{\ref{inst:0134}}
\and J.-B.~Delisle\orcit{0000-0001-5844-9888}\inst{\ref{inst:0058}}
\and L.~Denglos\inst{\ref{inst:0053}}
\and T.E.~Dharmawardena\orcit{0000-0002-9583-5216}\inst{\ref{inst:0074},\ref{inst:0254},\ref{inst:0253}}
\and F.~Di Giacomo\orcit{0000-0002-9180-1019}\inst{\ref{inst:0013}}
\and C.~Diener\inst{\ref{inst:0057},\ref{inst:0299}}
\and E.~Distefano\orcit{0000-0002-2448-2513}\inst{\ref{inst:0154}}
\and C.~Dolding\orcit{0009-0003-7199-6108}\inst{\ref{inst:0077}}
\and I.~Dolgakov\orcit{0009-0009-8144-3789}\inst{\ref{inst:0059}}
\and K.~Dsilva\orcit{0000-0002-1476-9772}\inst{\ref{inst:0174},\ref{inst:0175}}
\and K.~El-Badry\orcit{0000-0002-6871-1752}\inst{\ref{inst:0305},\ref{inst:0074}}
\and H.~Enke\orcit{0000-0002-2366-8316}\inst{\ref{inst:0179}}
\and J.J.~Escribano\inst{\ref{inst:0070}}
\and P.~Esquej\inst{\ref{inst:0134}}
\and M.~Fabrizio\orcit{0000-0001-5829-111X}\inst{\ref{inst:0097},\ref{inst:0161}}
\and S.~Faes\orcit{0009-0005-3013-7774}\inst{\ref{inst:0049}}
\and S.~Faigler\orcit{0000-0002-8368-5724}\inst{\ref{inst:0313}}
\and M.~Fatovi\'{c}\orcit{0000-0003-1911-4326}\inst{\ref{inst:0314},\ref{inst:0315},\ref{inst:0285}}
\and G.~Fedorets\orcit{0000-0002-8418-4809}\inst{\ref{inst:0317}}
\and A.~Fernandez Centeno\inst{\ref{inst:0125}}
\and J.~Fern\'{a}ndez-Hern\'{a}ndez\inst{\ref{inst:0134}}
\and P.~Fernique\orcit{0000-0002-3304-2923}\inst{\ref{inst:0159}}
\and A.~Fienga\orcit{0000-0002-4755-7637}\inst{\ref{inst:0321},\ref{inst:0322}}
\and F.~Figueras\orcit{0000-0002-3393-0007}\inst{\ref{inst:0002},\ref{inst:0001},\ref{inst:0003}}
\and L.~Filipello\orcit{0009-0004-1059-5316}\inst{\ref{inst:0006},\ref{inst:0218}}
\and C.~Fouron\inst{\ref{inst:0214}}
\and M.~Gai\orcit{0000-0001-9008-134X}\inst{\ref{inst:0006}}
\and N.~Gaillard\orcit{0009-0007-9914-4109}\inst{\ref{inst:0045},\ref{inst:0331}}
\and M.~Galinier\orcit{0000-0001-7920-0133}\inst{\ref{inst:0332}}
\and A.~Garcia-Serrano\orcit{0009-0001-7124-2766}\inst{\ref{inst:0003},\ref{inst:0002},\ref{inst:0001}}
\and A.~Garofalo\orcit{0000-0002-5907-0375}\inst{\ref{inst:0126}}
\and E.~Gerlach\orcit{0000-0002-9533-2168}\inst{\ref{inst:0059}}
\and R.~Geyer\orcit{0000-0001-6967-8707}\inst{\ref{inst:0059}}
\and P.~Giacobbe\orcit{0000-0001-7034-7024}\inst{\ref{inst:0006}}
\and G.~Gilmore\orcit{0000-0003-4632-0213}\inst{\ref{inst:0057},\ref{inst:0341}}
\and S.~Girona\orcit{0000-0002-1975-1918}\inst{\ref{inst:0342}}
\and G.~Giuffrida\orcit{0000-0002-8979-4614}\inst{\ref{inst:0097}}
\and A.~Gomboc\orcit{0000-0002-0908-914X}\inst{\ref{inst:0344}}
\and A.~Gomez\orcit{0000-0002-3796-3690}\inst{\ref{inst:0135}}
\and J.~Gonz\'{a}lez-N\'{u}\~{n}ez\orcit{0000-0001-5311-5555}\inst{\ref{inst:0125},\ref{inst:0347}}
\and E.~Gosset\inst{\ref{inst:0128}}
\and M.~Granvik\orcit{0000-0002-5624-1888}\inst{\ref{inst:0163},\ref{inst:0350}}
\and V.~Gregori Barrera\inst{\ref{inst:0003},\ref{inst:0002},\ref{inst:0001}}
\and B.~Grieger\orcit{0000-0002-9420-4295}\inst{\ref{inst:0158}}
\and R.~Guerra\orcit{0000-0002-9850-8982}\inst{\ref{inst:0045}}
\and R.~Guti\'{e}rrez-S\'{a}nchez\orcit{0009-0003-1500-4733}\inst{\ref{inst:0356}}
\and S.~Harnqvist\orcit{0000-0002-6315-5531}\inst{\ref{inst:0130}}
\and M.~Haywood\orcit{0000-0003-0434-0400}\inst{\ref{inst:0028}}
\and A.~Helmi\orcit{0000-0003-3937-7641}\inst{\ref{inst:0359}}
\and S.L.~Hidalgo\orcit{0000-0002-0002-9298}\inst{\ref{inst:0360},\ref{inst:0361}}
\and T.~Hilger\orcit{0000-0003-1646-0063}\inst{\ref{inst:0059}}
\and D.~Hobbs\orcit{0000-0002-2696-1366}\inst{\ref{inst:0061}}
\and C.~Hottier\orcit{0000-0002-3498-3944}\inst{\ref{inst:0049}}
\and H.E.~Huckle\inst{\ref{inst:0077}}
\and P.~Huijse\orcit{0000-0003-3541-1697}\inst{\ref{inst:0072},\ref{inst:0367}}
\and J.~Hurtado Moreno\inst{\ref{inst:0090},\ref{inst:0002},\ref{inst:0003}}
\and M.~Illingworth\inst{\ref{inst:0130}}
\and \'{O}.~Jim\'{e}nez-Arranz\orcit{0000-0001-7434-5165}\inst{\ref{inst:0061}}
\and A.~Jorissen\orcit{0000-0002-1883-4578}\inst{\ref{inst:0174},\ref{inst:0175}}
\and J.~Juaristi Campillo\inst{\ref{inst:0054}}
\and T.~Juhasz\inst{\ref{inst:0182}}
\and Z.~Kaczmarek\orcit{0009-0007-4089-5012}\inst{\ref{inst:0054}}
\and P.~Kervella\orcit{0000-0003-0626-1749}\inst{\ref{inst:0028},\ref{inst:0379}}
\and S.~Khanna\orcit{0000-0002-2604-4277}\inst{\ref{inst:0006}}
\and G.~Kordopatis\orcit{0000-0002-9035-3920}\inst{\ref{inst:0055}}
\and A.J.~Korn\orcit{0000-0002-3881-6756}\inst{\ref{inst:0099}}
\and \'{A}.~K\'{o}sp\'{a}l\orcit{0000-0001-7157-6275}\inst{\ref{inst:0182}}
\and Z.~Kostrzewa-Rutkowska\inst{\ref{inst:0044},\ref{inst:0138}}
\and K.~Kruszy\'{n}ska\orcit{0000-0002-2729-5369}\inst{\ref{inst:0386},\ref{inst:0387}}
\and V.~Lainey\orcit{0000-0003-1618-4281}\inst{\ref{inst:0116}}
\and S.~Lambert\orcit{0000-0001-6759-5502}\inst{\ref{inst:0389}}
\and A.F.~Lanza\orcit{0000-0001-5928-7251}\inst{\ref{inst:0154}}
\and C. F. P.~Laporte\inst{\ref{inst:0028},\ref{inst:0392}}
\and A.~Latorre\inst{\ref{inst:0002}}
\and J.-F.~Le Campion\inst{\ref{inst:0016}}
\and Y.~Lebreton\orcit{0000-0002-4834-2144}\inst{\ref{inst:0028},\ref{inst:0396}}
\and T.~Lebzelter\orcit{0000-0002-0702-7551}\inst{\ref{inst:0183}}
\and S.~Leccia\orcit{0000-0001-5685-6930}\inst{\ref{inst:0285}}
\and N.~Leclerc\orcit{0009-0001-5569-6098}\inst{\ref{inst:0049},\ref{inst:0028}}
\and I.~Lecoeur-Taibi\orcit{0000-0003-0029-8575}\inst{\ref{inst:0102}}
\and G.~Lecoutre\inst{\ref{inst:0171}}
\and S.~Liao\orcit{0000-0002-9346-0211}\inst{\ref{inst:0083},\ref{inst:0006},\ref{inst:0405}}
\and L.~Liberato\orcit{0000-0003-3433-6269}\inst{\ref{inst:0055}}
\and E.~Licata\orcit{0000-0002-5203-0135}\inst{\ref{inst:0006}}
\and T.A.~Lister\orcit{0000-0002-3818-7769}\inst{\ref{inst:0386}}
\and Z.~Liu\orcit{0009-0004-6815-5794}\inst{\ref{inst:0116}}
\and J.~L\'{o}pez-Miralles\orcit{0000-0002-6187-2713}\inst{\ref{inst:0245}}
\and C.~Loup\inst{\ref{inst:0159}}
\and M.~Madar\'{a}sz\orcit{0009-0005-4037-5506}\inst{\ref{inst:0182},\ref{inst:0413}}
\and L.~Mahy\orcit{0000-0003-0688-7987}\inst{\ref{inst:0017}}
\and K.~Makan\orcit{0000-0003-3157-1191}\inst{\ref{inst:0179}}
\and H.~Manche\inst{\ref{inst:0116}}
\and R.~Manick\orcit{0000-0001-7633-7038}\inst{\ref{inst:0049}}
\and R.G.~Mann\orcit{0000-0002-0194-325X}\inst{\ref{inst:0130}}
\and M.~Manteiga\orcit{0000-0002-7711-5581}\inst{\ref{inst:0135},\ref{inst:0136}}
\and C.P.~Marcellino\orcit{0009-0004-1508-1218}\inst{\ref{inst:0154}}
\and J.M.~Marchant\orcit{0000-0002-3678-3145}\inst{\ref{inst:0422}}
\and M.~Marconi\orcit{0000-0002-1330-2927}\inst{\ref{inst:0285}}
\and D.~Mar\'{i}n Pina\orcit{0000-0001-6482-1842}\inst{\ref{inst:0002},\ref{inst:0003},\ref{inst:0426}}
\and S.~Marinoni\orcit{0000-0001-7990-6849}\inst{\ref{inst:0097},\ref{inst:0161}}
\and D.J.~Marshall\orcit{0000-0003-3956-3524}\inst{\ref{inst:0429}}
\and J.~Mart\'{i}n Lozano\orcit{0009-0001-2435-6680}\inst{\ref{inst:0125}}
\and L.~Martin Polo\inst{\ref{inst:0125}}
\and J.M.~Mart\'{i}n-Fleitas\orcit{0000-0002-8594-569X}\inst{\ref{inst:0158}}
\and G.~Marton\orcit{0000-0002-1326-1686}\inst{\ref{inst:0182}}
\and C.~Mas\inst{\ref{inst:0058}}
\and D.~Mascarenhas\orcit{0000-0003-1574-4304}\inst{\ref{inst:0213}}
\and A.~Masip\orcit{0000-0003-1419-0020}\inst{\ref{inst:0090},\ref{inst:0002},\ref{inst:0003}}
\and S.~Massalkhi\orcit{0000-0002-7387-9787}\inst{\ref{inst:0439}}
\and T.~Mazeh\orcit{0000-0002-3569-3391}\inst{\ref{inst:0313}}
\and P.J.~McMillan\orcit{0000-0002-8861-2620}\inst{\ref{inst:0018}}
\and J.~Meichsner\orcit{0000-0002-9900-7864}\inst{\ref{inst:0059}}
\and J.~Merc\orcit{0000-0001-6355-2468}\inst{\ref{inst:0443},\ref{inst:0360}}
\and S.~Messina\orcit{0000-0002-2851-2468}\inst{\ref{inst:0154}}
\and Sz.~M\'{e}sz\'{a}ros\orcit{0000-0001-8237-5209}\inst{\ref{inst:0182},\ref{inst:0447}}
\and N.R.~Millar\inst{\ref{inst:0057}}
\and A.~Mints\orcit{0000-0002-8440-1455}\inst{\ref{inst:0179}}
\and D.~Mohamed\inst{\ref{inst:0450}}
\and A.~Mohandasan\orcit{0000-0001-5182-0330}\inst{\ref{inst:0171}}
\and D.~Molina\orcit{0000-0003-4814-0275}\inst{\ref{inst:0001},\ref{inst:0002},\ref{inst:0003}}
\and R.~Molinaro\orcit{0000-0003-3055-6002}\inst{\ref{inst:0285}}
\and L.~Moln\'{a}r\orcit{0000-0002-8159-1599}\inst{\ref{inst:0182},\ref{inst:0457}}
\and G.~Monari\orcit{0000-0002-6863-0661}\inst{\ref{inst:0159}}
\and M.~Mongui\'{o}\orcit{0000-0002-4519-6700}\inst{\ref{inst:0002},\ref{inst:0460}}
\and A.~Montero\inst{\ref{inst:0125}}
\and L.~Monti\orcit{0000-0002-2087-0535}\inst{\ref{inst:0126}}
\and D.~Morris\orcit{0000-0002-1952-6251}\inst{\ref{inst:0130}}
\and N.~Mowlavi\orcit{0000-0003-1578-6993}\inst{\ref{inst:0058}}
\and R.~Mudimadugula\inst{\ref{inst:0179}}
\and T.~Muraveva\orcit{0000-0002-0969-1915}\inst{\ref{inst:0126}}
\and C.~Murphy\inst{\ref{inst:0045}}
\and I.~Musella\orcit{0000-0001-5909-6615}\inst{\ref{inst:0285}}
\and Z.~Nagy\orcit{0000-0002-3632-1194}\inst{\ref{inst:0182}}
\and N.~Nardetto\orcit{0000-0002-7399-0231}\inst{\ref{inst:0055}}
\and C.~Navarrete\orcit{0000-0002-4777-9934}\inst{\ref{inst:0055},\ref{inst:0472}}
\and B.~O'Brien\orcit{0009-0004-2026-9952}\inst{\ref{inst:0130}}
\and A.~Ogden\inst{\ref{inst:0057}}
\and J.~Oliveira\inst{\ref{inst:0245}}
\and C.~Ordenovic\inst{\ref{inst:0055}}
\and O.~Orenstein\orcit{0009-0008-5052-6226}\inst{\ref{inst:0313},\ref{inst:0478}}
\and I.~Ortiz de Landaluce\orcit{0000-0003-4899-1184}\inst{\ref{inst:0070}}
\and C.~Pagani\orcit{0000-0001-5477-4720}\inst{\ref{inst:0018}}
\and I.~Pagano\orcit{0000-0001-9573-4928}\inst{\ref{inst:0154}}
\and J.~Palacios Calatayud\inst{\ref{inst:0125}}
\and L.~Palaversa\orcit{0000-0003-3710-0331}\inst{\ref{inst:0315}}
\and P.A.~Palicio\orcit{0000-0002-7432-8709}\inst{\ref{inst:0055},\ref{inst:0360},\ref{inst:0361}}
\and L.~Pallas-Quintela\orcit{0000-0001-9296-3100}\inst{\ref{inst:0135},\ref{inst:0136}}
\and M.~Pawlak\orcit{0000-0002-5632-9433}\inst{\ref{inst:0061}}
\and S.~Payne-Wardenaar\inst{\ref{inst:0054}}
\and S.~Pearson\inst{\ref{inst:0044}}
\and A.~Penttil\"{a}\orcit{0000-0001-7403-1721}\inst{\ref{inst:0163}}
\and X.~P\'{e}rez-Couto\orcit{0000-0001-5797-252X}\inst{\ref{inst:0135},\ref{inst:0136}}
\and S.~Perina\orcit{0000-0001-6189-3883}\inst{\ref{inst:0006}}
\and J.~Phillips\inst{\ref{inst:0057}}
\and M.~Pinamonti\orcit{0000-0002-4445-1845}\inst{\ref{inst:0006}}
\and F.-X.~Pineau\orcit{0000-0002-2335-4499}\inst{\ref{inst:0159}}
\and E.~Plachy\orcit{0000-0002-5481-3352}\inst{\ref{inst:0182}}
\and G.~Plum\inst{\ref{inst:0500}}
\and A.~Polidoro\inst{\ref{inst:0213}}
\and D.~Pourbaix$^\dagger$\orcit{0000-0002-3020-1837}\inst{\ref{inst:0174},\ref{inst:0503}}
\and A.~Pr\v{s}a\orcit{0000-0002-1913-0281}\inst{\ref{inst:0504}}
\and L.~Pulone\orcit{0000-0002-5285-998X}\inst{\ref{inst:0097}}
\and M.~Rainer\orcit{0000-0002-8786-2572}\inst{\ref{inst:0506}}
\and C.M.~Raiteri\orcit{0000-0003-1784-2784}\inst{\ref{inst:0006}}
\and P.~Ramos\orcit{0000-0002-5080-7027}\inst{\ref{inst:0508},\ref{inst:0002},\ref{inst:0003}}
\and M.~Ramos-Lerate\orcit{0009-0005-4677-8031}\inst{\ref{inst:0070}}
\and M.~Ratajczak\orcit{0000-0002-3218-2684}\inst{\ref{inst:0387}}
\and P.~Re Fiorentin\orcit{0000-0002-4995-0475}\inst{\ref{inst:0006}}
\and C.~Reyl\'{e}\orcit{0000-0003-2258-2403}\inst{\ref{inst:0171}}
\and L.~Rimoldini\orcit{0000-0002-0306-585X}\inst{\ref{inst:0102}}
\and C.~Rios Diaz\inst{\ref{inst:0134}}
\and V.~Ripepi\orcit{0000-0003-1801-426X}\inst{\ref{inst:0285}}
\and A.~Riva\orcit{0000-0002-6928-8589}\inst{\ref{inst:0006}}
\and H.-W.~Rix\orcit{0000-0003-4996-9069}\inst{\ref{inst:0074}}
\and G.~Rixon\orcit{0000-0003-4399-6568}\inst{\ref{inst:0057}}
\and N.~Robichon\orcit{0000-0003-4545-7517}\inst{\ref{inst:0028}}
\and C.~Robin\inst{\ref{inst:0213}}
\and M.~Romero-G\'{o}mez\orcit{0000-0003-3936-1025}\inst{\ref{inst:0002},\ref{inst:0001},\ref{inst:0003}}
\and N.~Rowell\orcit{0000-0003-3809-1895}\inst{\ref{inst:0130}}
\and D.~Ruz Mieres\orcit{0000-0002-9455-157X}\inst{\ref{inst:0057}}
\and K.A.~Rybicki\orcit{0000-0002-9326-9329}\inst{\ref{inst:0387}}
\and G.~Sadowski\orcit{0000-0002-3411-1003}\inst{\ref{inst:0174},\ref{inst:0175}}
\and A.~S\'{a}ez N\'{u}\~{n}ez\orcit{0009-0001-6078-0868}\inst{\ref{inst:0003},\ref{inst:0002},\ref{inst:0001}}
\and A.~Sagrist\`{a} Sell\'{e}s\orcit{0000-0001-6191-2028}\inst{\ref{inst:0054}}
\and L.~Sairam\orcit{0000-0001-8102-3033}\inst{\ref{inst:0057}}
\and J.~Saiz Santos\inst{\ref{inst:0134}}
\and V.~Sanchez Gimenez\orcit{0000-0003-1797-3557}\inst{\ref{inst:0003},\ref{inst:0002},\ref{inst:0001}}
\and N.~Sanna\orcit{0000-0001-9275-9492}\inst{\ref{inst:0015}}
\and T.~Santana-Ros\orcit{0000-0002-0143-9440}\inst{\ref{inst:0541},\ref{inst:0002}}
\and M.~Sarasso\orcit{0000-0001-5121-0727}\inst{\ref{inst:0006}}
\and M.~Sch\"{o}lch\orcit{0009-0001-3227-2145}\inst{\ref{inst:0002},\ref{inst:0001},\ref{inst:0003}}
\and M.~Schultheis\orcit{0000-0002-6590-1657}\inst{\ref{inst:0055}}
\and E.~Sciacca\orcit{0000-0002-5574-2787}\inst{\ref{inst:0154}}
\and D.~S\'{e}gransan\orcit{0000-0003-2355-8034}\inst{\ref{inst:0058}}
\and M.~Semczuk\orcit{0000-0002-8191-8918}\inst{\ref{inst:0002},\ref{inst:0001},\ref{inst:0003}}
\and E.~Serpell\orcit{0009-0005-2537-1793}\inst{\ref{inst:0553}}
\and S.~Shahaf\orcit{0000-0001-9298-8068}\inst{\ref{inst:0554}}
\and A.~Siebert\orcit{0000-0001-8059-2840}\inst{\ref{inst:0159},\ref{inst:0556}}
\and L.~Siltala\orcit{0000-0002-6938-794X}\inst{\ref{inst:0163},\ref{inst:0558}}
\and E.~Slezak\inst{\ref{inst:0055}}
\and R.L.~Smart\orcit{0000-0002-4424-4766}\inst{\ref{inst:0006},\ref{inst:0199}}
\and O.N.~Snaith\orcit{0000-0003-1414-1296}\inst{\ref{inst:0500},\ref{inst:0563},\ref{inst:0564}}
\and E.~Solano\orcit{0000-0003-1885-5130}\inst{\ref{inst:0356}}
\and T.~Soler-Terricabras\orcit{0009-0004-1989-9754}\inst{\ref{inst:0002},\ref{inst:0001},\ref{inst:0003}}
\and F.~Solitro\inst{\ref{inst:0100}}
\and D.~Souami\orcit{0000-0003-4058-0815}\inst{\ref{inst:0028},\ref{inst:0571}}
\and F.~Spoto\orcit{0000-0001-7319-5847}\inst{\ref{inst:0572}}
\and L.A.~Squillante\orcit{0009-0007-6460-9279}\inst{\ref{inst:0100}}
\and I.A.~Steele\orcit{0000-0001-8397-5759}\inst{\ref{inst:0422}}
\and H.~Steidelm\"{u}ller\inst{\ref{inst:0059}}
\and M.~Stuhlinger\inst{\ref{inst:0125}}
\and L.~Szabados\orcit{0000-0002-2046-4131}\inst{\ref{inst:0182}}
\and M.~Szil\'{a}gyi\orcit{0000-0002-3648-433X}\inst{\ref{inst:0182}}
\and F.~Taris\inst{\ref{inst:0116}}
\and M.B.~Taylor\orcit{0000-0002-4209-1479}\inst{\ref{inst:0580}}
\and R.~Teixeira\orcit{0000-0002-6806-6626}\inst{\ref{inst:0287}}
\and T.~Tepper-Garcia\orcit{0000-0002-1081-883X}\inst{\ref{inst:0227}}
\and W.~Thuillot\orcit{0000-0002-5203-6932}\inst{\ref{inst:0116}}
\and L.~Tolomei\orcit{0000-0002-3541-3230}\inst{\ref{inst:0100}}
\and N.~Tonello\orcit{0000-0003-0550-1667}\inst{\ref{inst:0342}}
\and F.~Torra\orcit{0000-0002-8429-299X}\inst{\ref{inst:0134},\ref{inst:0002},\ref{inst:0003}}
\and G.~Torralba Elipe\orcit{0000-0001-8738-194X}\inst{\ref{inst:0135},\ref{inst:0590},\ref{inst:0136}}
\and M.~Trabucchi\orcit{0000-0002-1429-2388}\inst{\ref{inst:0014},\ref{inst:0013},\ref{inst:0058}}
\and E.~Trentin\orcit{0000-0002-3899-566X}\inst{\ref{inst:0285}}
\and M.~Tsantaki\orcit{0000-0002-0552-2313}\inst{\ref{inst:0015}}
\and C.~Turon\orcit{0000-0003-1236-5157}\inst{\ref{inst:0028}}
\and A.~Ulla\orcit{0000-0001-6424-5005}\inst{\ref{inst:0598},\ref{inst:0599}}
\and N.~Unger\orcit{0000-0003-3993-7127}\inst{\ref{inst:0058}}
\and M.~van Leeuwen\orcit{0000-0001-9698-2392}\inst{\ref{inst:0057}}
\and O.~Vanel\orcit{0000-0002-7898-0454}\inst{\ref{inst:0049},\ref{inst:0028}}
\and A.~Vecchiato\orcit{0000-0003-1399-5556}\inst{\ref{inst:0006}}
\and M.~Dirk\orcit{0009-0000-5181-7924}\inst{\ref{inst:0605},\ref{inst:0006}}
\and D.~Vicente\orcit{0000-0002-1584-1182}\inst{\ref{inst:0342}}
\and E.~Villar\orcit{0009-0004-9526-4224}\inst{\ref{inst:0138},\ref{inst:0002},\ref{inst:0003}}
\and S.~Voutsinas\inst{\ref{inst:0130}}
\and M.~Wicker\orcit{0009-0006-7642-0943}\inst{\ref{inst:0387}}
\and \L{}.~Wyrzykowski\orcit{0000-0002-9658-6151}\inst{\ref{inst:0387},\ref{inst:0614}}
\and A.~Yoldas\inst{\ref{inst:0057}}
\and J.~Zorec\orcit{0000-0003-1257-6915}\inst{\ref{inst:0616}}
\and S.~Zucker\orcit{0000-0003-3173-3138}\inst{\ref{inst:0617},\ref{inst:0313}}
\and A.~\v{Z}upi\'{c}\orcit{0009-0002-0811-2931}\inst{\ref{inst:0135},\ref{inst:0136}}
}
\institute{
\and Departament de F\'{i}sica Qu\`{a}ntica i Astrof\'{i}sica (FQA), Universitat de Barcelona (UB), c. Mart\'{i} i Franqu\`{e}s 1, 08028 Barcelona, Spain\label{inst:0001}
\and Institut de Ci\`{e}ncies del Cosmos (ICCUB), Universitat  de  Barcelona  (UB), Mart\'{i} i  Franqu\`{e}s  1, 08028 Barcelona, Spain\label{inst:0002}
\and Institut d'Estudis Espacials de Catalunya (IEEC), c. Esteve Terradas 1, 08860 Castelldefels (Barcelona), Spain\label{inst:0003}
\and Universidade de Lisboa - Faculdade de Ci\^{e}ncias, Campo Grande, 1749-016 Lisboa, Portugal\label{inst:0004}
\and LIP, Laboratory for Instrumentation and Experimental Particle Physics, Av. Prof. Gama Pinto 2, Lisbon 1649-003, Portugal\label{inst:0005}
\and INAF - Osservatorio Astrofisico di Torino, via Osservatorio 20, 10025 Pino Torinese (TO), Italy\label{inst:0006}
\and CENTRA - Centro de Astrof\'{i}sica e Gravita\c{c}\~{a}o, IST, Universidade de Lisboa, 1049-001 Lisboa, Portugal\label{inst:0009}
\and INAF - Osservatorio astronomico di Padova, Vicolo Osservatorio 5, 35122 Padova, Italy\label{inst:0013}
\and Department of Physics and Astronomy G. Galilei, University of Padova, Vicolo dell'Osservatorio 3, 35122, Padova, Italy\label{inst:0014}
\and INAF - Osservatorio Astrofisico di Arcetri, Largo Enrico Fermi 5, 50125 Firenze, Italy\label{inst:0015}
\and Laboratoire d'astrophysique de Bordeaux, Univ. Bordeaux, CNRS, B18N, all{\'e}e Geoffroy Saint-Hilaire, 33615 Pessac, France\label{inst:0016}
\and Royal Observatory of Belgium, Ringlaan 3, 1180 Brussels, Belgium\label{inst:0017}
\and School of Physics and Astronomy, University of Leicester, University Road, Leicester LE1 7RH, United Kingdom\label{inst:0018}
\and LIRA, Observatoire de Paris, Universit\'{e} PSL, Sorbonne Universit\'{e}, Universit\'{e} Paris Cit\'{e}, CY Cergy Paris Universit\'{e}, CNRS, 5 Place Jules Janssen, 92190 Meudon, France\label{inst:0028}
\and Institut d'Estudis Catalans (IEC), c. del Carme 47, 08001 Barcelona, Spain\label{inst:0034}
\and Leiden Observatory, Leiden University, Einsteinweg 55, 2333 CC Leiden, The Netherlands\label{inst:0044}
\and European Space Agency (ESA), European Space Astronomy Centre (ESAC), Camino bajo del Castillo, s/n, 28692 Villanueva de la Ca\~{n}ada, 28692 Madrid, Spain\label{inst:0045}
\and European Space Agency (ESA), European Space Research and Technology Centre (ESTEC), Keplerlaan 1, 2201AZ Noordwijk, The Netherlands\label{inst:0046}
\and Department of Theoretical Physics and Astrophysics, Faculty of Science, Masaryk University, Kotl\'{a}\v{r}sk\'{a} 2, 611 37 Brno, Czechia\label{inst:0047}
\and UNIDIA, Observatoire de Paris, Universit\'{e} PSL, CNRS, 5 Place Jules Janssen, 92190 Meudon, France\label{inst:0049}
\and Univ. Grenoble Alpes, CNRS, IPAG, 38000 Grenoble, France\label{inst:0051}
\and CNES Centre Spatial de Toulouse, 18 avenue Edouard Belin, 31401 Toulouse Cedex 9, France\label{inst:0053}
\and Astronomisches Rechen-Institut, Zentrum f\"{u}r Astronomie der Universit\"{a}t Heidelberg, M\"{o}nchhofstr. 12-14, 69120 Heidelberg, Germany\label{inst:0054}
\and Universit\'{e} C\^{o}te d'Azur, Observatoire de la C\^{o}te d'Azur, CNRS, Laboratoire Lagrange, Bd de l'Observatoire, CS 34229, 06304 Nice Cedex 4, France\label{inst:0055}
\and Institute of Astronomy, University of Cambridge, Madingley Road, Cambridge CB3 0HA, United Kingdom\label{inst:0057}
\and Department of Astronomy, University of Geneva, Chemin Pegasi 51, 1290 Versoix, Switzerland\label{inst:0058}
\and Lohrmann Observatory, Technische Universit\"{a}t Dresden, Mommsenstra{\ss}e 13, 01062 Dresden, Germany\label{inst:0059}
\and Lund Observatory, Division of Astrophysics, Department of Physics, Lund University, Box 118, 22100 Lund, Sweden\label{inst:0061}
\and Nicolaus Copernicus Astronomical Center, Polish Academy of Sciences, ul. Bartycka 18, 00-716 Warsaw, Poland\label{inst:0066}
\and Telespazio UK S.L. for European Space Agency (ESA), European Space Astronomy Centre (ESAC), Camino bajo del Castillo, s/n, 28692 Villanueva de la Ca\~{n}ada, 28692 Madrid, Spain\label{inst:0070}
\and Institute of Astronomy, KU Leuven, Celestijnenlaan 200D, 3001 Leuven, Belgium\label{inst:0072}
\and Department of Astrophysics/IMAPP, Radboud University, P.O.Box 9010, 6500 GL Nijmegen, The Netherlands\label{inst:0073}
\and Max Planck Institute for Astronomy, K\"{o}nigstuhl 17, 69117 Heidelberg, Germany\label{inst:0074}
\and Mullard Space Science Laboratory, University College London, Holmbury St Mary, Dorking, Surrey RH5 6NT, United Kingdom\label{inst:0077}
\and European Space Agency (ESA, retired), European Space Research and Technology Centre (ESTEC), Keplerlaan 1, 2201AZ Noordwijk, The Netherlands\label{inst:0080}
\and Shanghai Astronomical Observatory, Chinese Academy of Sciences, 80 Nandan Road, Shanghai 200030, People's Republic of China\label{inst:0083}
\and Deutsches Zentrum f\"{u}r Astrophysik, Postplatz 1, 02826 G\"{o}rlitz, Germany\label{inst:0088}
\and DAPCOM Data Services, Vilabella, 5-7, 08500 Vic, Barcelona, Spain\label{inst:0090}
\and INAF - Osservatorio Astronomico di Roma, Via Frascati 33, 00078 Monte Porzio Catone (Roma), Italy\label{inst:0097}
\and Observational Astrophysics, Division of Astronomy and Space Physics, Department of Physics and Astronomy, Uppsala University, Box 524, 751 20 Uppsala, Sweden\label{inst:0099}
\and ALTEC S.p.a, Corso Marche, 79,10146 Torino, Italy\label{inst:0100}
\and Sednai S\`{a}rl, Geneva, Switzerland\label{inst:0101}
\and Department of Astronomy, University of Geneva, Chemin d'Ecogia 16, 1290 Versoix, Switzerland\label{inst:0102}
\and Gaia DPAC Project Office, ESAC, Camino bajo del Castillo, s/n, Urbanizaci\'{o}n Villafranca del Castillo, Villanueva de la Ca\~{n}ada, 28692 Madrid, Spain\label{inst:0109}
\and LTE, Observatoire de Paris, Universit\'{e} PSL, Sorbonne Universit\'{e}, Universit\'{e} de Lille, LNE, CNRS, 61 avenue de l'Observatoire, Paris, 75014, France\label{inst:0116}
\and Serco Gesti\'{o}n de Negocios for European Space Agency (ESA), European Space Astronomy Centre (ESAC), Camino bajo del Castillo, s/n, 28692 Villanueva de la Ca\~{n}ada, 28692 Madrid, Spain\label{inst:0125}
\and INAF - Osservatorio di Astrofisica e Scienza dello Spazio di Bologna, via Piero Gobetti 93/3, 40129 Bologna, Italy\label{inst:0126}
\and CRAAG - Centre de Recherche en Astronomie, Astrophysique et G\'{e}ophysique, Route de l'Observatoire Bp 63 Bouzareah 16340 Algiers, Algeria\label{inst:0127}
\and Institut d'Astrophysique et de G\'{e}ophysique, Universit\'{e} de Li\`{e}ge, 19c, All\'{e}e du 6 Ao\^{u}t, B-4000 Li\`{e}ge, Belgium\label{inst:0128}
\and Research Center in Applied Mathematics, CRMA. Sidi Abdellah Scientific and Technological Hub, Algeria\label{inst:0129}
\and Institute for Astronomy, University of Edinburgh, Royal Observatory, Blackford Hill, Edinburgh EH9 3HJ, United Kingdom\label{inst:0130}
\and Starion for European Space Agency (ESA), European Space Astronomy Centre (ESAC), Camino bajo del Castillo, s/n, 28692 Villanueva de la Ca\~{n}ada, 28692 Madrid, Spain\label{inst:0134}
\and Universidade da Coru\~{n}a (UDC), Department of Computer Science and Information Technologies, Campus de Elvi\~{n}a s/n, 15071, A Coru\~{n}a, Galicia, Spain\label{inst:0135}
\and CIGUS CITIC, Centre for Information and Communications Technologies Research, Universidade da Coru\~{n}a, Campus de Elvi\~{n}a s/n, 15071 A Coru\~{n}a, Galicia, Spain\label{inst:0136}
\and ATG Europe for European Space Agency (ESA), European Space Astronomy Centre (ESAC), Camino bajo del Castillo, s/n, 28692 Villanueva de la Ca\~{n}ada, 28692 Madrid, Spain\label{inst:0138}
\and Department of Physics, Section of Astrophysics, Astronomy and Mechanics, National and Kapodistrian University of Athens, University Campus Zografos, GR 15784, Athens, Greece\label{inst:0144}
\and Donald Bren School of Information and Computer Sciences, University of California, Irvine, CA 92697, USA\label{inst:0152}
\and Instituto de Astrof\'{i}sica e Ci\^{e}ncias do Espa\c{c}o, Faculdade de Ci\^{e}ncias, Universidade de Lisboa, Campo Grande, 1749-016 Lisboa, Portugal\label{inst:0153}
\and INAF - Osservatorio Astrofisico di Catania, via S. Sofia 78, 95123 Catania, Italy\label{inst:0154}
\and Dipartimento di Fisica e Astronomia "Ettore Majorana", Universit\`{a} di Catania, Via S. Sofia 64, 95123 Catania, Italy\label{inst:0155}
\and Aurora Technology for European Space Agency (ESA), European Space Astronomy Centre (ESAC), Camino bajo del Castillo, s/n, 28692 Villanueva de la Ca\~{n}ada, 28692 Madrid, Spain\label{inst:0158}
\and Universit\'{e} de Strasbourg, CNRS, Observatoire astronomique de Strasbourg, UMR 7550,  11 rue de l'Universit\'{e}, 67000 Strasbourg, France\label{inst:0159}
\and Space Science Data Center - ASI, Via del Politecnico SNC, 00133 Roma, Italy\label{inst:0161}
\and Department of Physics, University of Helsinki, P.O. Box 64, 00014 Helsinki, Finland\label{inst:0163}
\and Finnish Geospatial Research Institute FGI, Vuorimiehentie 5, 02150 Espoo, Finland\label{inst:0164}
\and Universit\'{e} Marie et Louis Pasteur, CNRS, Observatoire des Sciences de l’Univers THETA Franche-Comt\'{e} Bourgogne, Institut UTINAM, Observatoire de Besan\c{c}on, BP~1615, 25010 Besan\c{c}on Cedex, France\label{inst:0171}
\and HE Space Operations BV for European Space Agency (ESA), European Space Research and Technology Centre (ESTEC), Keplerlaan 1, 2201AZ Noordwijk, The Netherlands\label{inst:0172}
\and Dpto. de Inteligencia Artificial, UNED, c/ Juan del Rosal 16, 28040 Madrid, Spain\label{inst:0173}
\and Institut d'Astronomie et d'Astrophysique, Universit\'{e} Libre de Bruxelles CP 226, Avenue Franklin Roosevelt 50, 1050 Brussels, Belgium\label{inst:0174}
\and Brussels Laboratory of the Universe (BLU-ULB), Universit\'{e} libre de Bruxelles, Brussels, Belgium\label{inst:0175}
\and Aurora Technology for European Space Agency (ESA), European Space Astronomy Centre (ESAC), Camino bajo del Castillo, s/n, 28692 Villanueva de la Ca\~{n}ada, 28692 Madrid, Spain\label{inst:0178}
\and Leibniz Institute for Astrophysics Potsdam (AIP), An der Sternwarte 16, 14482 Potsdam, Germany\label{inst:0179}
\and Institute of Astronomy and Physics, Inner Mongolia University, Hohhot 010021, People's Republic of China\label{inst:0180}
\and Konkoly Observatory, HUN-REN Research Centre for Astronomy and Earth Sciences, MTA Centre of Excellence, H-1121, Konkoly Thege Mikl\'os \'ut 15-17, Budapest, Hungary\label{inst:0182}
\and University of Vienna, Department of Astrophysics, T\"{u}rkenschanzstra{\ss}e 17, A1180 Vienna, Austria\label{inst:0183}
\and Universidad Complutense de Madrid, Av. Complutense, s/n, Moncloa - Aravaca, 28040 Madrid, Spain\label{inst:0184}
\and Main Astronomical Observatory, National  Academy of Sciences of Ukraine, 27 Akademika Zabolotnoho St, 03143 Kyiv, Ukraine\label{inst:0187}
\and Institute of Astronomy, V.N.Karazin Kharkiv National University, Svobody sq. 4, 61022, Kharkiv, Ukraine\label{inst:0188}
\and Institut f\"ur Astrophysik und Geophysik, Georg-August-Universit\"at G\"ottingen, Friedrich-Hund-Platz 1, 37077 G\"ottingen, Germany\label{inst:0194}
\and Centre for Astrophysics Research, University of Hertfordshire, College Lane, AL10 9AB, Hatfield, United Kingdom\label{inst:0199}
\and Astrophysics Group, Cavendish Laboratory, University of Cambridge, JJ Thomson Avenue, Cambridge CB3 0HE, United Kingdom\label{inst:0210}
\and Department of Physics, Bar-Ilan University, Ramat Gan 5290002, Israel\label{inst:0211}
\and Thales Services for CNES Centre Spatial de Toulouse, 18 avenue Edouard Belin, 31401 Toulouse Cedex 9, France\label{inst:0213}
\and Telespazio for CNES Centre Spatial de Toulouse, 18 avenue Edouard Belin, 31401 Toulouse Cedex 9, France\label{inst:0214}
\and University of Turin, Department of Physics, Via Pietro Giuria 1, 10125 Torino, Italy\label{inst:0218}
\and University of Maryland, College Park, MD, USA\label{inst:0224}
\and EURIX S.r.l., Corso Vittorio Emanuele II 61, 10128, Torino, Italy\label{inst:0225}
\and Institute of Physics, Ecole Polytechnique F\'ed\'erale de Lausanne (EPFL), Observatoire de Sauverny, 1290 Versoix, Switzerland\label{inst:0226}
\and Sydney Institute for Astronomy, School of Physics, University of Sydney, NSW 2006, Australia\label{inst:0227}
\and bombrunbecker GmbH, Bergstr. 6, 69120 Heidelberg, Germany\label{inst:0233}
\and SSC Space for European Space Agency (ESA), European Space Astronomy Centre (ESAC), Camino bajo del Castillo, s/n, 28692 Villanueva de la Ca\~{n}ada, 28692 Madrid, Spain\label{inst:0245}
\and University of Turin, Department of Computer Sciences, Corso Svizzera 185, 10149 Torino, Italy\label{inst:0248}
\and Dpto. de Matem\'{a}tica Aplicada y Ciencias de la Computaci\'{o}n, Univ. de Cantabria, ETS Ingenieros de Caminos, Canales y Puertos, Avda. de los Castros s/n, 39005 Santander, Spain\label{inst:0251}
\and Monash University, 10 College Walk, Monash University, Clayton, VIC 3800, Australia\label{inst:0253}
\and Center for Computational Astrophysics, Flatiron Institute, 162 Fifth Ave, New York, NY 10010, USA\label{inst:0254}
\and IRA, Medicina Radio Astronomical Station, INAF, Via Fiorentina 3513, 40059, Medicina (BO), Italy\label{inst:0256}
\and Universidad Andres Bello, Facultad de Ciencias Exactas, Departamento de Ciencias F\'{\i}sicas - Instituto de Astrof\'{\i}sica, Fernandez Concha 700, Las Condes, Santiago, Chile\label{inst:0260}
\and Centre d’Etudes et de Recherche de Grasse (CERGA), ACRI-ST, Avenue Nicolas Copernic, Grasse, 06130, Provence-Alpes-C\^{o}te-d’Azur, France\label{inst:0273}
\and University of Turin, Mathematical Department "G.Peano", Via Carlo Alberto 10, 10123 Torino, Italy\label{inst:0275}
\and HE Space Operations BV for European Space Agency (ESA), European Space Astronomy Centre (ESAC), Camino bajo del Castillo, s/n, 28692 Villanueva de la Ca\~{n}ada, 28692 Madrid, Spain\label{inst:0276}
\and Department of Physics and Astronomy, Johns Hopkins University, Baltimore, MD 21218, USA\label{inst:0277}
\and University of Antwerp, Onderzoeksgroep Toegepaste Wiskunde, Middelheimlaan 1, 2020 Antwerp, Belgium\label{inst:0281}
\and INAF - Osservatorio Astronomico di Capodimonte, Via Moiariello 16, 80131, Napoli, Italy\label{inst:0285}
\and Istituto Nazionale di Fisica Nucleare (INFN) -- Sezione di Napoli, Complesso Universitario di Monte Sant'Angelo, Edificio G, Via Cinthia, 80126 Napoli, Italy\label{inst:0286}
\and Instituto de Astronomia, Geof\`{i}sica e Ci\^{e}ncias Atmosf\'{e}ricas, Universidade de S\~{a}o Paulo, Rua do Mat\~{a}o, 1226, Cidade Universitaria, 05508-900 S\~{a}o Paulo, SP, Brazil\label{inst:0287}
\and State Secretariat for Education, Research and Innovation (SERI), Switzerland\label{inst:0299}
\and Department of Astronomy, California Institute of Technology, 1200 E. California Blvd., Pasadena, CA 91125, USA\label{inst:0305}
\and School of Physics and Astronomy, Tel Aviv University, Tel Aviv 6997801, Israel\label{inst:0313}
\and Dipartimento di Fisica "Ettore Pancini'', Universit\`{a} di Napoli Federico II, Via Cintia 80126, Naples, Italy\label{inst:0314}
\and Ru{\dj}er Bo\v{s}kovi\'{c} Institute, Bijeni\v{c}ka cesta 54, 10000 Zagreb, Croatia\label{inst:0315}
\and Finnish Centre for Astronomy with ESO, University of Turku, FI-20014 Turku, Finland\label{inst:0317}
\and Universit\'{e} C\^{o}te d'Azur, Observatoire de la C\^{o}te d'Azur, CNRS, Laboratoire G\'{e}oazur, Bd de l'Observatoire, CS 34229, 06304 Nice Cedex 4, France\label{inst:0321}
\and IMCCE, Observatoire de Paris, Universit\'{e} PSL, CNRS, Sorbonne Universit{\'e}, Univ. Lille, 77 av. Denfert-Rochereau, 75014 Paris, France\label{inst:0322}
\and Forest, Nature and Landscape Unit, KU Leuven, Celestijnenlaan 200E, 3001 Leuven-Heverlee, Belgium\label{inst:0331}
\and Istituto di Astrofisica e Planetologia Spaziali, Istituto Nazionale di Astrofisica, via del Fosso del Cavaliere, 100, Rome, Italy\label{inst:0332}
\and Institute of Astrophysics, FORTH, Crete, Greece\label{inst:0341}
\and Barcelona Supercomputing Center (BSC), Pla\c{c}a Eusebi G\"{u}ell 1-3, 08034-Barcelona, Spain\label{inst:0342}
\and Center for Astrophysics and Cosmology, University of Nova Gorica, Vipavska 13, 5000 Nova Gorica, Slovenia\label{inst:0344}
\and Escola de Enxe\~{n}ar\'{i}a de Telecomunicaci\'{o}n, Universidade de Vigo, Campus Lagoas-Marcosende, 36310 Vigo, Galicia, Spain\label{inst:0347}
\and Asteroid Engineering Laboratory, Lule\aa{} University of Technology, Box 848, 981 28 Kiruna, Sweden\label{inst:0350}
\and Departamento de Astrof\'{i}sica, Centro de Astrobiolog\'{i}a (CSIC-INTA), ESA-ESAC. Camino Bajo del Castillo s/n. 28692 Villanueva de la Ca\~{n}ada, Madrid, Spain\label{inst:0356}
\and Kapteyn Astronomical Institute, University of Groningen, Landleven 12, 9747 AD Groningen, The Netherlands\label{inst:0359}
\and IAC - Instituto de Astrofisica de Canarias, Via L\'{a}ctea s/n, 38200 La Laguna S.C., Tenerife, Spain\label{inst:0360}
\and Department of Astrophysics, University of La Laguna, Via L\'{a}ctea s/n, 38200 La Laguna S.C., Tenerife, Spain\label{inst:0361}
\and Millennium Institute of Astrophysics, Nuncio Monse\~{n}or Sotero Sanz 100, Of. 104, Providencia, Santiago, Chile\label{inst:0367}
\and French-Chilean Laboratory for Astronomy, IRL 3386, CNRS and U. de Chile, Casilla 36-D, Santiago, Chile\label{inst:0379}
\and Las Cumbres Observatory, 6740 Cortona Drive Suite 102, Goleta, CA 93117, USA\label{inst:0386}
\and Astronomical Observatory, University of Warsaw, Al. Ujazdowskie 4, 00-478 Warszawa, Poland\label{inst:0387}
\and SYRTE, Observatoire de Paris, Universit\'{e} PSL, CNRS, Sorbonne Universit\'{e}, LNE, 61 avenue de l'Observatoire 75014 Paris, France\label{inst:0389}
\and Kavli IPMU (WPI), UTIAS, The University of Tokyo, Kashiwa, Chiba 277-8583, Japan\label{inst:0392}
\and Universit\'{e} Rennes, CNRS, IPR (Institut de Physique de Rennes) - UMR 6251, 35000 Rennes, France\label{inst:0396}
\and University of Chinese Academy of Sciences, No.19(A) Yuquan Road, Shijingshan District, Beijing 100049, People's Republic of China\label{inst:0405}
\and Department of Experimental Physics, Institute of Physics, University of Szeged, D\'{o}m t\'{e}r 9, 6720 Szeged, Hungary\label{inst:0413}
\and Astrophysics Research Institute, Liverpool John Moores University, 146 Brownlow Hill, Liverpool L3 5RF, United Kingdom\label{inst:0422}
\and Institut f\"{u}r Theoretische Astrophysik, Zentrum f\"{u}r Astronomie der Universit\"{a}t Heidelberg, M\"{o}nchhofstr. 12-14, 69120 Heidelberg, Germany\label{inst:0426}
\and Institut de Recherche en Astrophysique et Plan\'{e}tologie (IRAP), CNRS, CNES, Universit\'{e} de Toulouse, France\label{inst:0429}
\and Quasar Science Resources, S.L. for European Space Agency (ESA), European Space Astronomy Centre (ESAC), Camino bajo del Castillo, s/n, 28692 Villanueva de la Ca\~{n}ada, 28692 Madrid, Spain\label{inst:0439}
\and Astronomical Institute, Faculty of Mathematics and Physics, Charles University, V Hole\v{s}ovi\v{c}k{\'a}ch 2, 180 00 Prague, Czech Republic\label{inst:0443}
\and ELTE E\"{o}tv\"{o}s Lor\'and University, Gothard Astrophysical Observatory, 9700, Szombathely, Szent Imre H. st. 112, Hungary\label{inst:0447}
\and SII for CNES Centre Spatial de Toulouse, 18 avenue Edouard Belin, 31401 Toulouse Cedex 9, France\label{inst:0450}
\and Institute of Physics and Astronomy, ELTE E\"{o}tv\"{o}s Lor\'and University, H-1117, P\'azm\'any P\'eter s\'et\'any 1A, Budapest, Hungary\label{inst:0457}
\and Dribia Data Research S.L., Pg. de Gr\`acia, 55, 3r 4a, 08007 Barcelona\label{inst:0460}
\and Departamento de F\'{i}sica, Universidad T\'{e}cnica Federico Santa Mar\'{i}a, Vicu\~{n}a Mackenna 3939, San Joaqu\'{i}n, Santiago de Chile, Chile\label{inst:0472}
\and Department of Computer Science and Applied Mathematics, Weizmann Institute of Science, Rehovot 7610001, Israel\label{inst:0478}
\and GEPI, Observatoire de Paris, Universit\'{e} PSL, CNRS, 5 Place Jules Janssen, 92190 Meudon, France\label{inst:0500}
\and F.R.S.-FNRS, Rue d'Egmont 5, 1000 Brussels, Belgium\label{inst:0503}
\and Villanova University, Department of Astrophysics and Planetary Science, 800 E Lancaster Avenue, Villanova PA 19085, USA\label{inst:0504}
\and INAF - Osservatorio Astronomico di Brera, via E. Bianchi, 46, 23807 Merate (LC), Italy\label{inst:0506}
\and National Astronomical Observatory of Japan, 2-21-1 Osawa, Mitaka, Tokyo 181-8588, Japan\label{inst:0508}
\and Departamento de F\'{\i}sica, Ingenier\'{\i}a de Sistemas y Teor\'{\i}a de la Se\~{n}al, Universidad de Alicante, Carr. San Vicente del Raspeig, s/n, 03690 San Vicente del Raspeig, Alicante, Spain\label{inst:0541}
\and Telespazio Germany for European Space Agency (ESA), European Space Operations Centre (ESOC), Robert-Bosch Strasse 5, 64293 Darmstadt, Germany\label{inst:0553}
\and Department of Particle Physics and Astrophysics, Weizmann Institute of Science, Rehovot 7610001, Israel\label{inst:0554}
\and Centre de Donn\'{e}es Astronomique de Strasbourg, Strasbourg, France\label{inst:0556}
\and Department of Systems Innovation, University of Tokyo, Tokyo, 113-8656, Japan\label{inst:0558}
\and Research Software Engineering, Newcastle University, Newcastle upon Tyne,  NE4 5TG, England, United Kingdom\label{inst:0563}
\and Astrophysics Group, Department of Physics and Astronomy, University of Exeter, Exeter EX4 4QL, United Kingdom\label{inst:0564}
\and naXys, Department of Mathematics, University of Namur, Rue de Bruxelles 61, 5000 Namur, Belgium\label{inst:0571}
\and Harvard-Smithsonian Center for Astrophysics, 60 Garden St., MS 15, Cambridge, MA 02138, USA\label{inst:0572}
\and H H Wills Physics Laboratory, University of Bristol, Tyndall Avenue, Bristol BS8 1TL, United Kingdom\label{inst:0580}
\and Escuela Superior de Ingenier\'{i}a y Tecnolog\'{i}a - Universidad Internacional de la Rioja, Spain\label{inst:0590}
\and Applied Physics Department, Universidade de Vigo, 36310 Vigo, Spain\label{inst:0598}
\and Centro de Investigaci\~{o}n Mari\~{n}a, Universidade de Vigo, CIM/GEOMA, 36310 Vigo, Galicia, Spain\label{inst:0599}
\and University of Hertfordshire, Hertfordshire, United Kingdom\label{inst:0605}
\and Astrophysics Division, National Centre for Nuclear Research, Pasteura 7, 02-093, Warsaw, Poland\label{inst:0614}
\and Sorbonne Universit\'{e}, CNRS, UMR7095, Institut d'Astrophysique de Paris, 98bis bd. Arago, 75014 Paris, France\label{inst:0616}
\and Department of Earth and Planetary Sciences, Tel Aviv University, Tel Aviv 6997801, Israel\label{inst:0617}
}
\vfill

   \date{Received ; accepted }

  \abstract
   {The field of Galactic star clusters is among the fields of research on which the \textit{Gaia} mission has had the most profound impact. The new fourth \textit{Gaia} data release (DR4) promises to again impact our understanding of open clusters (OCs) as laboratories of stellar evolution and tracers of Galactic disc structure, and globular clusters (GCs) as fossil tracers of the Galaxy's halo assembly.}
   {We use a broad range of \textit{Gaia} DR4 data to study star clusters in unprecedented detail, showcasing new science opportunities in the field of Galactic star cluster populations.} 
   {We detected new clusters as astrometric overdensities and redetermined memberships with a modified \texttt{pyUPMASK} pipeline that includes photometric cleaning. Building on these memberships, we jointly fitted mean parallaxes and proper motions and estimated radial velocities, and then derived Bayesian isochrone ages, internal velocity fields, epoch-spectra time series, and population-level kinematics and chemistry.}
   {A search of the Galactic anti-centre yielded $50$ new OCs (relative to DR3), including $39$ re-detections and $11$ reported for the first time; this was enabled by proper motions and parallaxes that are on average $3$ and $2.5$ times more concentrated than in DR3. We redetermined homogeneous memberships for known OCs, $131$ GCs, and the new detections, and derived mean astrometric parameters and variability-cleaned radial-velocity parameters. A new Bayesian isochrone method yields ages for the new clusters and for OCs hosting white dwarfs, whose cooling-sequence ages agree within $3\sigma$ for most. Velocity-field reconstruction confirms previously ambiguous DR3 rotation and expansion patterns in two example clusters. Epoch BP/RP spectra reveal $89$ H$\alpha$-variable sources, including a probable Be-star disc-decretion event. For $4\,119$ OCs, we report a sign-alternating radial-velocity ridge pattern in the space of Galactic azimuthal velocity versus Galactocentric radius that is in qualitative agreement with previous results from field stars, and to our knowledge not previously reported for OCs. We also report a low-scatter metallicity gradient from $2\,199$ clusters. For the GCs, radial-velocity membership numbers more than double and the variable-star census grows from about $3\,000$ to nearly $70\,000$.} 
   {Together, these results showcase \textit{Gaia} DR4's promised impact for OCs and extend it to GCs. The gains, following from DR4's longer baseline, are not confined to the clusters or region shown here and should reach OC and GC science more broadly.}


   \maketitle
   \nolinenumbers

\section{Introduction} 
\label{sec:introduction}

Star clusters are among the most powerful probes of the Milky Way's formation and evolution. As coeval, co-spatial, and chemically homogeneous stellar groups born from a single molecular cloud, open clusters (OCs) provide accurate tracers of the Galactic disc at their birthplace and time of formation. Studying a large and diverse population of OCs therefore means sampling the disc simultaneously in space and time, which makes them natural tracers of the Milky Way's kinematic, chemical, and structural history. The much more ancient globular clusters (GCs) extend this reach to the Galactic halo and encode the earliest stages of Milky Way assembly. The \textit{Gaia} mission \citep{GaiaCollaboration2016} has had a profound impact on the study of both populations, with each successive release substantially advancing the census and characterisation of star clusters. 

Before \textit{Gaia}, the known census of star clusters was a heterogeneous compilation assembled from decades of ground-based surveys with varying depths and precisions \citep{2002A&A...389..871D,2013A&A...558A..53K}, which fundamentally limited systematic population studies. The first \textit{Gaia} data release \citep[DR1;][]{2016A&A...595A...2G} already showed the power of \textit{Gaia} in the field of star clusters. \citet{GaiaCollaboration2017vL} used the \textit{Tycho}-\textit{Gaia} astrometric solution \citep{Michalik2015} to study about a dozen nearby clusters, showing that precise proper motions and parallaxes can cleanly separate cluster members from the field. The transformative step came with \textit{Gaia} DR2 \citep{2018A&A...616A...1G}, when, for the first time, precise five-parameter astrometry and three-band photometry were available simultaneously for over one billion sources within a single homogeneous dataset. This produced the first absolute Hertzsprung-Russell diagrams for large cluster samples \citep{GaiaCollaboration2018B} and enabled the study of GC internal kinematics from proper motions alone for the first time \citep{GaiaCollaboration2018H}. This homogeneity also enabled systematic membership determination across thousands of clusters at once \citep{Cantat-Gaudin2018}, the characterisation of their astrophysical parameters \citep{Cantat-Gaudin2020}, and the first all-sky blind searches for new OCs \citep{2018A&A...618A..59C,2020A&A...635A..45C}. \textit{Gaia} Early Data Release 3 \citep[EDR3;][]{2021A&A...649A...1G} extended these gains through further improvements in astrometric precision, advancing the characterisation of nearby stellar groups \citep{GaiaCollaboration2021S} and clusters in the distant outer disc \citep{GaiaCollaboration2021A}. With \textit{Gaia} DR3 \citep{GaiaCollaboration2023V}, the cluster census has evolved to its current form, represented by the blind all-sky search of \citet{2023A&A...673A.114H} and its quality-selected working catalogue \citep{2024A&A...686A..42H}. Together, they provide the most complete and homogeneous view of the Galactic cluster population to date.

Open clusters anchor some of the most direct measurements of the Galactic disc's evolution (see \citealt{2024NewAR..9901696C} for a full review on OCs). Their ages and Galactocentric positions trace the disc metallicity gradient, its flattening in the outer disc, and the dependence of both on age, showing how chemical enrichment and radial migration have shaped the Galaxy \citep[e.g.][]{GaiaCollRecioBlanco:2023,2025A&A...699A.246H,2026AJ....171...91O}. As a population, their mean velocities trace the Galactic rotation curve and the secular heating of the disc through the age-velocity dispersion relation, and reveal streaming motions aligned with spiral arm patterns \citep{Tarricq:2021}. The youngest OCs, still close to their birth sites, additionally pin down the geometry and pattern speeds of the spiral arms \citep{2021A&A...652A.162C}. For individual OCs, their precise colour-magnitude diagrams (CMDs), made possible by clean membership lists, serve as calibration benchmarks for stellar evolution theory and enable the study of specific stellar populations, for example extended main-sequence turnoffs, blue stragglers, white dwarfs (WDs), and variable and binary stars, that cannot be cleanly isolated in field samples \citep{2024MNRAS.532.1547C,2021A&A...650A..67R,2021A&A...645A..13P,2025A&A...700L..13A,2026A&A...706A..62M}. \textit{Gaia} astrometry has further revealed that clusters are not static disc tracers but extended and dissolving systems: tidal tails stretching hundreds of parsecs record the ongoing mass loss of nearby clusters to the Galactic field \citep[e.g.][]{2019A&A...621L...3M,2024A&A...689A.268V,2025A&A...694A.258R}, while coherent rotation, expansion, and contraction are now detectable within individual OCs \citep[e.g.][]{Guilherme-garcia_2023,2024A&A...687A..89J}, opening a window onto formation conditions and the dissolution processes. OCs are thus unique probes that simultaneously resolve AU-scale stellar interactions, the parsec-scale internal dynamics that govern cluster survival, and the kiloparsec-scale processes that record Galactic disc evolution.

Globular clusters, as old, massive, and chemically distinct populations distributed through the Galactic halo and bulge, are direct fossil records of the Milky Way's hierarchical assembly. \textit{Gaia} astrometry has enabled the systematic characterisation of the orbital properties of nearly all known Galactic GCs \citep{Vasiliev2021}, allowing the origin of the majority to be traced to specific formation channels, i.e. in situ or accretion from satellite galaxies \citep{2019A&A...630L...4M,2024NewAR..9901706D}. The stellar streams that dissolving clusters deposit into the Galactic field open an independent window onto the global gravitational potential of the Milky Way and, through the statistics of stream density variations and gaps, onto the mass function of dark matter sub-haloes that would otherwise go undetected (see \citealt{2025NewAR.10001713B} for a review on the topic). Within individual GCs, pulsating variable stars, most notably RR Lyrae, serve as distance anchors and stellar population diagnostics that bridge the Galactic and extragalactic distance scales \citep[e.g.][]{2024A&A...684A.173C}. \textit{Gaia} DR4 extends the reach of these topics simultaneously with improved astrometric precision, better radial velocity (RV) coverage, and a substantially expanded variable star classification. 

\textit{Gaia} DR4 \citep{DR4-DPACP-297}, which is based on nearly twice the observing baseline of DR3, delivers substantial improvements in astrometric and photometric precision, RV coverage, and astrophysical characterisation, alongside new epoch-level data products. In this paper, we exploit \textit{Gaia} DR4 to describe the Galactic star cluster population and highlight how the new data advance the science topics discussed above. Section~\ref{sec:discoveries} presents an exploratory search for new star clusters in the Galactic anti-centre, which resulted in $39$ re-detections and $11$ OCs reported here for the first time. In Sect.~\ref{sec:membership} we redetermine the memberships of known clusters with the new \textit{Gaia} DR4 data, in particular showcasing the impact of the improvement in the proper motion and parallax measurements. In Sect.~\ref{sec:cluster_params} we derive the mean cluster parameters for our sample, including parallax, proper motions, and RVs. The generated catalogues are presented in Appendix~\ref{app:figures}. Section~\ref{sec:internalKinematics} studies the internal kinematics of a few OCs that show very clear rotating/expanding patterns in the proper motions of their members. Section~\ref{sec:OCkinematics} then places our OC sample in the context of Galactic kinematics. In Sect.~\ref{sec:ages}, we estimate ages alongside other astrophysical parameters for two samples of OCs: the 50 OCs not found with DR3 and the OCs containing WDs. Section~\ref{sec:stellarvariability} exploits the expanded variability information for two different applications: refining the OCs' estimated RVs, including information about stellar variability and binarity (Sect.~\ref{sec:RVvariability}), and studying the variability of the H$\alpha$ line in BP/RP spectra (Sect.~\ref{sec:Halphavariability}). Section~\ref{sec:GC} highlights several use cases of \textit{Gaia} DR4 for the study of GCs. Finally, Sect.~\ref{sec:conclusions} concludes our paper with final remarks on the use of \textit{Gaia} DR4 for future work on star clusters.
 
\section{Cluster detection and catalogue completeness in the Galactic anti-centre} 
\label{sec:discoveries}

The goal of this section is to demonstrate the scientific impact of \textit{Gaia} DR4 improved astrometry on the Galactic star cluster population. We targeted the Galactic anti-centre, as the region where the improvement is most exploitable. Towards the Galactic centre, dust reddening and crowding are the dominant limitations on cluster detectability, so the improved astrometry alone cannot be leveraged to detect more clusters. The anti-centre also offers a lower stellar background density than other Galactic directions, improving the contrast of astrometric overdensities and making automated detection more tractable. Additionally, we explored how the improved \textit{Gaia} DR4 astrometry can extend the completeness of the OC catalogue in this region by enabling the discovery of clusters that escaped detection in \citet{2024A&A...686A..42H}. In particular, we used the \texttt{gaia\_source} table to find new cluster candidates as overdensities in the 5D astrometric space, and validated these candidates as real objects through the three-band photometry.

\subsection{Search region and detection pipeline}
\label{subsec:region-detection}

The Galactic anti-centre, defined as $\ell \in (\ang{140},\ang{240})$ and $b \in (\ang{-10},\ang{10})$, is the target region for our cluster search. Despite being the subject of several dedicated searches with previous \textit{Gaia} data releases \citep[e.g.][in DR2; or \citealt{2026MNRAS.548ag621F} in DR3]{2019A&A...627A..35C,2019A&A...624A.126C}, the cluster census in this direction remains incomplete: the outer disc hosts clusters at distances where their detectability in DR3 falls off for all ages and masses. \citet{2025A&A...699A.273H} characterised this incompleteness over the same footprint through injection-recovery modelling, finding that young massive clusters are close to complete out to $R_{\mathrm{GC}} \sim 13$\,kpc but drop sharply beyond, and that old clusters ($\log t > 8.5$) are $2.97 \pm 0.11$ times more common at $13$\,kpc than in the local neighbourhood. 

We used \textit{Gaia} DR4 sources within the anti-centre footprint with valid $G$-, $G_\mathrm{BP}$- and $G_\mathrm{RP}$-band photometry, positive parallax, and $G \leq 20$\,mag.  This magnitude limit is two magnitudes deeper than the $G \leq 18$ cut applied in a similar DR3 search \citep{2022A&A...661A.118C}, and is made possible by the improved astrometric precision of \textit{Gaia}~DR4 at faint magnitudes (\citealt{DR4-DPACP-208}; see \citealt{2021A&A...649A...2L} for DR3), which delivers sufficiently precise five-parameter solutions to support overdensity detection in proper motion and parallax space. We applied no further astrometric quality filtering, as the classifier used by \citet{2023A&A...673A.114H} to remove spurious \textit{Gaia}~DR3 solutions \citep{2022MNRAS.510.2597R} has no DR4 equivalent yet, and such cuts can also remove genuine sources whose astrometric solutions are degraded by, for example, unresolved binarity \citep{2020MNRAS.496.1922B,2024A&A...688A...1C}. After these selections, the input catalogue contains $50\,377\,752$ sources.

We detected cluster candidates using \texttt{OCfinder} \citep{2018A&A...618A..59C}, which has already been applied to successfully detect over a thousand new clusters in \textit{Gaia} DR2 and EDR3 \citep[][respectively]{2020A&A...635A..45C,2022A&A...661A.118C}. \texttt{OCfinder} tiles the sky into overlapping cells of size $L \times L$ (in degrees) and applies \mbox{DBSCAN}  \citep{1996kddm.conf..226E} in the 5D astrometric space $(\ell, b, \varpi, \mu_{\alpha^*}, \mu_\delta)$, as in previous \texttt{OCfinder} runs. Galactic coordinates follow the low-latitude footprint of the search, while proper motions are kept in the native \textit{Gaia} frame, which does not affect detection since a cluster is equally compact in either frame.  Within each cell, the DBSCAN $\varepsilon$ parameter, which defines the hypersphere radius in the standardised astrometric space such that two stars are considered neighbours if their distance is smaller than $\varepsilon$, is set automatically by comparing the $k$th-nearest-neighbour distance distribution of the observed sources to that of a field-only simulation (with $k = \mathrm{minPts} - 1$, where minPts is the minimum number of neighbours within $\varepsilon$ required for a star to be considered a cluster member) so that the density threshold adapts to the local stellar density. The sky tiling is repeated with offsets of $L/3$ and $2L/3$ to mitigate boundary effects, and detections from overlapping tiles are merged. A known limitation of \mbox{DBSCAN} is that each $(\varepsilon, \mathrm{minPts})$ pair fixes a density threshold, making the search blind to clusters below that threshold. Moreover, the choice of $\mathrm{minPts}$ also sets an implicit lower bound on the detectable clusters. \texttt{OCfinder} mitigates this by running multiple $(L, \mathrm{minPts})$ combinations, recovering clusters across a range of densities while keeping a low false positive rate, and candidates recovered across more combinations receive higher reliability. This contrasts with the \mbox{HDBSCAN}-based approach of \citet{2024A&A...686A..42H}, which achieves a similar density sensitivity through an algorithmic $\varepsilon$-hierarchy at the cost of a substantially higher candidate count requiring extensive post-processing (see \citealt{2021A&A...646A.104H} for a comparison of the two methods).
 
For this DR4 run, we tiled the anti-centre footprint with cells of $L \in [10,15]$\,deg and explored $\mathrm{minPts} \in [8,16]$ for each $L$ value, the ranges found to maximise the recovery of simulated OCs by \citet{2022A&A...661A.118C}, with $\varepsilon$ determined automatically per cell as described above. This results in $1616$ cluster candidates across all parameter combinations, which are passed to the following validation step.

\subsection{Candidate validation}
\label{subsec:candidate-validation}

The $1616$ candidates found by \texttt{OCfinder} include both rediscoveries of known clusters and potentially new objects. We validated them in two steps: a crossmatch against the existing census to separate known from new objects, and a visual inspection of the astrometric and photometric distribution of each candidate. 

We crossmatched the candidate list against the all-sky \textit{Gaia} DR3 catalogue of \citet{2024A&A...686A..42H}. Two objects are considered a match if either: (i) their central sky coordinates lie within a $\ang{0.5}$ radius and their mean parallaxes and proper motions agree within $2\sigma$ (combining the uncertainties reported in both catalogues), or (ii) they share at least $50\%$ of their members, with the overlap evaluated symmetrically. The same criterion is used to de-duplicate the candidate list internally. This crossmatch is deliberately simple and is adequate for the present purpose; a more rigorous catalogue crossmatch is out of the scope of the paper and left to future dedicated work. Of the $1616$ candidates, $826$ ($51\%$) match an \citet{2024A&A...686A..42H} object and are classified as known, the remainder are analysed as new cluster candidates. 

The fraction of the known census that \texttt {OCfinder} recovers provides a check on the reliability of the DR4 search. \citet{2024A&A...686A..42H} contains $1517$ clusters within the anti-centre footprint, of which we recover $826$ ($54\%$). Restricting the comparison to the $989$ clusters that pass the recommended quality filters raises the recovered fraction to $60\%$ ($589$ matched clusters), and restricting it further to the $813$ clusters for which we derived reliable DR4 memberships (see Sect.~\ref{sec:membership}) raises it to $71\%$ ($577$ matched clusters). The recovered fraction monotonically increases as the comparison sample is restricted to better-characterised clusters, indicating that the unrecovered objects are dominated by marginal, low-reliability objects in the \citet{2024A&A...686A..42H} classification rather than by failures of the pipeline. Part of the difference is also expected from the methodology: \texttt{OCfinder}'s grid of \mbox{DBSCAN} $(L,\mathrm{minPts})$ pairs samples astrometric density space differently from the \mbox{HDBSCAN} used to build \citet{2024A&A...686A..42H}, so the searches do not return an identical set of objects even on the same data \citep{2021A&A...646A.104H}. The fractions discussed above are not to be interpreted as completeness estimates, for which a dedicated analysis similar to \citet{2025A&A...699A.273H} would be required, and it is out of the scope of this work.

\subsection{\textit{Gaia} DR4 improvement for new cluster detections}
\label{subsec:new-clusters}

Of the $790$ candidates not matched to the \citet{2024A&A...686A..42H} catalogue, $50$ pass visual inspection and are classified as new clusters. This validation step is usually automated by a neural network classifier \citep[as in previous searches, e.g.][]{2020A&A...635A..45C}, which would increase the true positive rate and reduce the manual validation effort. However, training such a classifier requires either a curated catalogue of OCs characterised with \textit{Gaia} DR4 or realistic simulations of DR4 photometry, neither of which is currently available. We therefore validated the candidates through visual inspection alone, using a dedicated web application through which the authors independently classified each candidate. For each candidate, the application displays the distribution of member stars (and field, for comparison) in the five astrometric parameters and in a CMD, alongside detection statistics such as the number of \texttt{OCfinder} realisations in which the candidate was recovered, the number of member stars, and whether it was crossmatched to an existing object.

We crossmatched these $50$ detections to the Unified Cluster Catalogue \citep[UCC;][]{Perren_2023} to recover OCs that may have escaped detection in \citet{2024A&A...686A..42H}. The UCC, containing above $18\,000$ objects, is a non-curated compilation of every OC that has been reported in the literature, including pre-\textit{Gaia} catalogues known to carry a high false-positive rate, and often containing multiple entries for the same physical object. We used the same crossmatch strategy as in Sect.~\ref{subsec:candidate-validation} and were able to identify $39$ of the $50$ OCs found here, which were not reported in \citet{2024A&A...686A..42H}. Of these $39$ OCs, $27$ were reported in \citet{2023ApJS..264....8H} as \texttt{CWNU} clusters, and $8$ were reported in more than one study, notably \texttt{Ruprecht\_4}, which has been reported on five occasions in five different studies. The majority of these re-detected OCs do not correspond to UBC clusters \citep{2022A&A...661A.118C}, confirming that they represent genuine gains enabled by the improved \textit{Gaia} DR4 data rather than objects previously missed by \citet{2024A&A...686A..42H} alone. We report the remaining $11$ OCs as genuine new detections as we could not crossmatch them to any other catalogue using the described crossmatch strategy. We designate these objects \texttt{GaiaDR4\_OC\_1} through \texttt{GaiaDR4\_OC\_11}.

\begin{figure*}
    \centering
    \includegraphics[width=\textwidth]{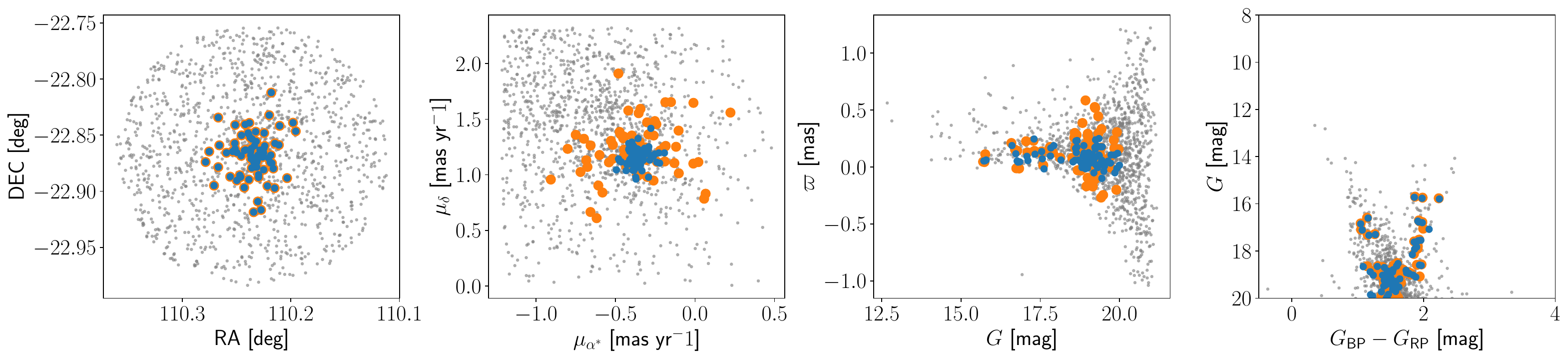}
    \includegraphics[width=\textwidth]{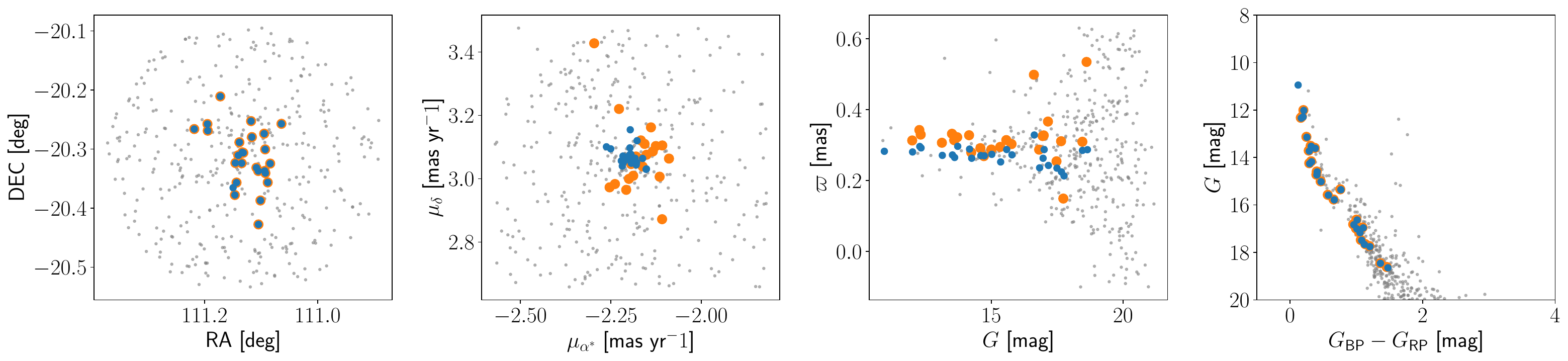}
    \caption{Two representative OCs detected in this work: the re-detection of \texttt{CWNU\_3282} (top row) and the newly discovered \texttt{GaiaDR4\_OC\_1} (bottom row). They showcase the improvement in astrometric precision between \textit{Gaia} DR3 and DR4 that enabled their detection. From left to right, the panels show (i) the sky coordinates in right ascension and declination, (ii) proper motions in both dimensions, (iii) parallax as a function of G, and (iv) a CMD. In all panels, blue points are DR4 member stars derived as described in Sect.~\ref{sec:membership}, orange points are the same sources crossmatched by \texttt{source\_id} into \textit{Gaia} DR3, and grey points are the field stars within twice the cluster angular radius and within $15\sigma$ of the cluster mean in parallax and proper motions. The DR4 member distributions are significantly more concentrated in proper motion and parallax than their DR3 counterparts.}
    \label{fig:newOC_DR3DR4}
\end{figure*}

Figure~\ref{fig:newOC_DR3DR4} shows two representative examples, \texttt{CWNU\_3282} and \texttt{GaiaDR4\_OC\_1}. In each case, the \textit{Gaia} DR4 member stars (blue) are compared to the same sources crossmatched into DR3 (orange) against the field population (grey). The DR4 members are significantly more concentrated in proper motions and parallaxes, while remaining the same in sky position and photometry given the higher accuracies of these measurements. We quantified this improvement for each new cluster by computing the ratio of combined proper motion dispersions between the data releases, and the analogous parallax ratio. Across the $50$ clusters, the proper motion concentration ratio is on average $3$, i.e. member stars are on average three times more concentrated in DR4, with individual clusters ranging from $1$ (same OC size in proper motion) to $5.3$. Similarly, the mean parallax ratio is $2.5$, ranging from $1.1$ to $5$. A mean factor-of-three improvement in the compactness of the astrometric overdensity is enough to carry these clusters above the local density threshold imposed by the \texttt{OCfinder} search, explaining why they went undetected in a systematic search on DR3.

We estimated ages and distances, among other astrophysical parameters, for these $50$ OCs as described in Sect.~\ref{sec:ages}. It is worth noting that given the sparse member distributions of these OCs, the estimation of these parameters carries substantial uncertainties (see the discussion in Sect.~\ref{sec:ages}). Therefore, the trends described below should be read as indicative rather than a quantitative test of completeness. Of the $48$ OCs for which we obtained reliable fits, their heliocentric distances range from $1.9$ to $10.7$ kpc with a mean of $4.3$ kpc. The ages span $\log t \in [7,9.6]$ with mean $\log t \approx 8.7$. Of these, $31$ ($65\%$) have $\log t \geq 8.5$, and the mean age nearly doubles between the near- and far-distance halves ($385$ vs $762$ Myr), consistent with the old cluster excess reported in \citet{2025A&A...699A.273H}. Only $7$ clusters exceed $\log t = 9$, indicating the detectability drop above $1$ Gyr persists despite the astrometric gains. These results suggest how astrometric gains might extend to an all-sky search. The factor-of-three improvement in astrometric compactness is a property of \textit{Gaia} DR4 astrometric solution itself, not of the anti-centre footprint, and should therefore apply to other low-extinction, low-background directions in the same way. Lines of sight closer to the Galactic centre, where extinction and crowding rather than astrometric precision limit detectability, are unlikely to benefit as directly and a dedicated study comparing with an all-sky selection function for OCs \citep{2026A&A...706A.341H} would be needed to quantify this.

\section{Cluster membership estimation} 
\label{sec:membership}

We redetermined memberships for three samples: (i) the OCs catalogued in \citet{2023A&A...673A.114H} that satisfy the quality criteria recommended in \citet[Table 3]{2024A&A...686A..42H}; (ii) 131 GCs listed in \citet{Vasiliev2021}; and (iii) the new cluster (re-)detections presented in Sect.~\ref{sec:discoveries}. For each cluster, we constructed a local stellar field using its reference centre, radius, proper motion, and parallax. For \citet{2024A&A...686A..42H} clusters, the initial field radius was set to twice the reported total radius (\texttt{rtot}). For the OCs not in \citet[][including new detections]{2024A&A...686A..42H} and for the GCs catalogued in \citet{Vasiliev2021}, the field extent was defined from the reported dispersions in right ascension and declination, adopting a $5\sigma$ spatial window around the reference centre. We selected sources within $5\sigma$ of the reference proper motions and parallax dispersions. For a small number of targets, this selection was too restrictive, and we expanded the astrometric window to $10\sigma$.

We determined memberships using a modified version of \texttt{pyUPMASK} \citep{pyUPMASK}, based on the original \texttt{UPMASK} algorithm \citep[Unsupervised Photometric Membership Assignment in Stellar Clusters;][]{UPMASK}. We refer the reader to those works for a full description and summarise only the main steps here. \texttt{UPMASK} first clusters the data in a chosen feature space, typically using astrometric and/or photometric observables. It then applies a spatial validation to each group, testing whether its sky distribution is more concentrated than expected from a random uniform distribution. Groups that fail this test are rejected as likely field contamination.

The procedure was repeated iteratively within each run until no further groups were removed. The complete process was then repeated over several independent \texttt{pyUPMASK} runs, and the frequentist membership probability assigned to each star is the fraction of realisations in which it survives the full procedure.

\subsection{\texttt{pyUPMASK} parameter setup}
\label{subsec:parameter_setup}

For each target, we repeated the membership determination over 25 independent realisations. In each realisation, we sampled the astrometric observables according to their reported uncertainties, assuming Gaussian errors. We considered only sources with $G \leq 20$\,mag, except for the GCs, where we imposed no magnitude limit.

We performed the clustering step in the astrometric space defined by $(\mu_{\alpha *}, \mu_{\delta}, \varpi)$, using a \texttt{GaussianMixture} model (GMM) implementation \footnote{https://scikit-learn.org}. We evaluated the spatial veto using the sky coordinates $(\alpha,\delta)$ after orthographic projection. The GMM requires the number of mixture components to be specified a priori. Within the \texttt{pyUPMASK} framework, this number is set through the user-defined parameter $N_{\rm membs}$, which defines the approximate number of stars assigned to each group. The astrometric sample is therefore partitioned into many relatively small groups so that the subsequent spatial-veto test can be applied independently to each one. For a sample containing $N_{\rm input}$ stars at a given  iteration, the number of desired mixture components supplied to the clustering algorithm is computed as
\begin{equation}
N_{\rm components} = N_{\rm input} \mathbin{//} N_{\rm membs}, \label{eq:n_groups}
\end{equation}
where \texttt{//} denotes integer floor division. $N_{\rm membs}$ is the hyper-parameter that controls the approximate number of stars per group: smaller values produce a larger number of mixture components and a finer partition of the astrometric sample.

For the OC in \citet{2023A&A...673A.114H} and the new ones discussed in Sect.~\ref{subsec:new-clusters}, we adopted $N_{\rm membs} = 15$, which is also the recommended value in \citet{pyUPMASK}. For the more populated GC fields, we used smaller values of $N_{\rm membs}$, namely $N_{\rm membs} = 10$ or $N_{\rm membs} = 7$, depending on the configuration of the method, in order to obtain a finer partition of the astrometric sample. We selected these values empirically based on the convergence behaviour of the cleaning procedure. In particular, when the method continued to remove stars only very gradually after a large number of iterations ($\sim 50$), this indicated that the adopted number of mixture components was not optimally matched to the cluster field, and it likely produces contaminated final membership lists. In such cases, we adopted a smaller value of $N_{\rm membs}$ to improve the partitioning and accelerate convergence.

\subsection{Additional astrometric cleaning}
\label{subsec:astrometric_cleaning}

A practical limitation of this approach is its dependence on the hyper-parameter $N_{\rm membs}$. An optimal choice of this parameter is complex and depends on the density of the target cluster, its contrast with the field population, the presence of neighbouring overdensities, and the clustering method adopted. Since the sample contains clusters with very different properties, manually calibrating this parameter for each object would not be practical. To reduce this dependence, we introduced an additional refinement stage after the initial convergence of the algorithm. We refer to the original execution as \texttt{phase\_0} and to this refinement step as \texttt{phase\_1}. 

The surviving sample should ideally correspond to a single astrometric overdensity associated with the target cluster and therefore be adequately represented by a single Gaussian component. Therefore, after \texttt{phase\_0} converged, we fitted a set of GMMs to the surviving stars, varying the number of mixture components. We selected the preferred representation using the Bayesian information criterion (BIC). When a single-component model was preferred, no evidence of additional astrometric substructure was found and the solution was considered converged. When more than one component was preferred, the remaining sample was interpreted as potentially containing residual field contamination or multiple overdensities. In these cases, we compared the centroid of each Gaussian component with the catalogue parameters of the target cluster. For each relevant coordinate, we computed a normalised offset as 
\begin{equation}
Z_x = \frac{x_{\rm centroid} - x_{\rm catalogued}}{s_x},
\label{eq:component_offset}
\end{equation}
where $x_{\rm centroid}$ is the centroid of the Gaussian component, $x_{\rm catalogued}$ is the corresponding catalogue value of the target cluster, and $s_x$ is the relevant scale adopted for that coordinate. The comparison included the projected sky coordinates $x$ and $y$, together with $\mu_{\alpha *}$, $\mu_{\delta}$, and $\varpi$. For the projected sky coordinates, the reported cluster radius was adopted as the relevant scale when available, whereas for $\mu_{\alpha *}$, $\mu_{\delta}$, and $\varpi$ we used the corresponding catalogue dispersions.

We then combined the normalised offsets across all relevant coordinates into a Euclidean distance,
\begin{equation}
D = \left[\sum_x Z_x^2\right]^{1/2},
\label{eq:combined_component_offset}
\end{equation}
and we classified components with $D>2$ as unrelated overdensities and removed them before resuming the iterative cleaning procedure. We calibrated this threshold empirically through inspection of a representative set of clusters spanning different levels of field contamination and contrast against the background. The threshold of $D = 2$ is not as restrictive as it may appear because it is not applied directly to individual stars. Such a criterion would be excessively restrictive, since ordinary measurement scatter could place genuine members at comparable offsets in several dimensions simultaneously. In practice, the criterion is applied only to the centroid of each Gaussian component. It therefore tests whether the mean location of an entire component is systematically displaced from the target cluster, rather than rejecting individual stars that are scattered around the cluster distribution.

\begin{figure*}
    \centering
    \includegraphics[width=\textwidth]{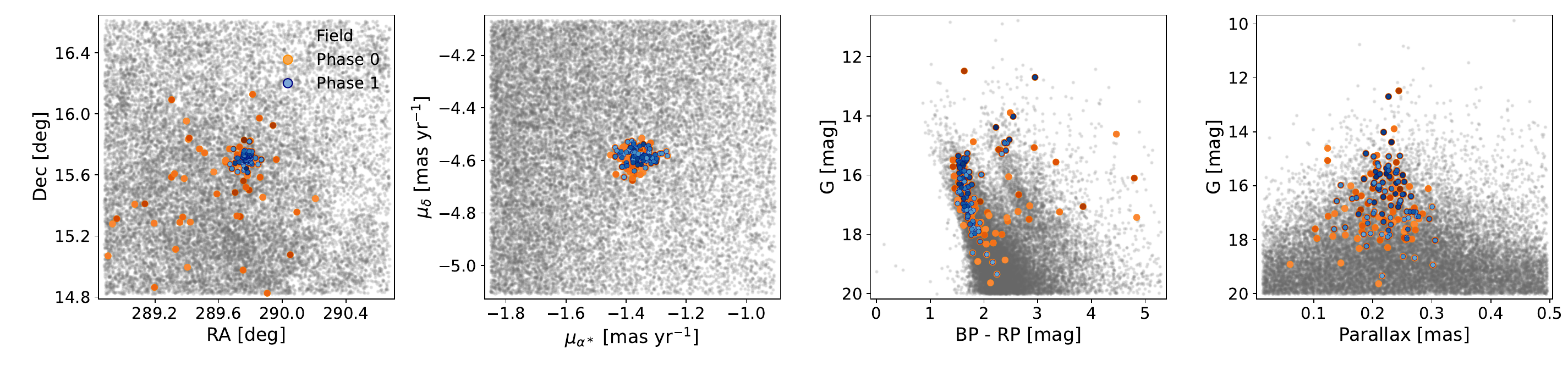}
    \includegraphics[width=\textwidth]{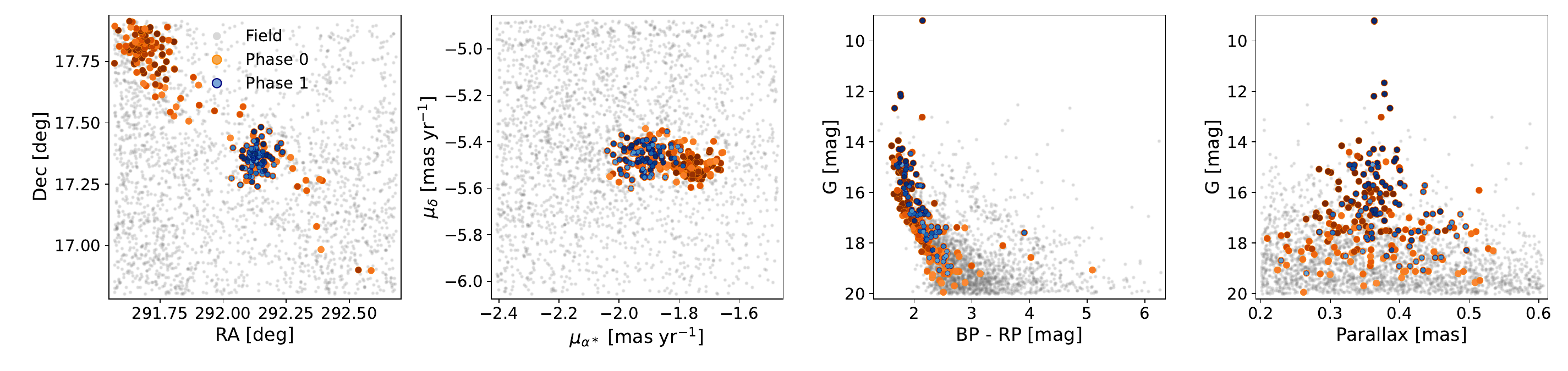}
    \caption{Examples of the \texttt{phase\_1} refinement of the membership determination. From left to right, the panels show the (i) sky distribution, (ii) proper-motion diagram, (iii) CMD, and (iv) parallax as a function of $G$. The stars are colour-coded by membership probability, with darker colours indicating higher probabilities. The top panel illustrates the removal of contaminating sources remaining after \texttt{phase\_0} for \texttt{Berkeley\_45}. The bottom panel shows \texttt{Berkeley\_47}, a case in which \texttt{phase\_1} identifies and removes a distinct additional astrometric overdensity, together with a smaller residual level of contamination.}
    \label{fig:phase0_vs_phase1}
\end{figure*}

\texttt{phase\_1} therefore has two main purposes. First, it can remove residual field contamination when the initial value of $N_{\rm membs}$ does not produce an optimal partition of the astrometric space. The top panel of Fig.~\ref{fig:phase0_vs_phase1} illustrates such a case, where the \texttt{phase\_1} refinement produces a cleaner spatial distribution and a better-defined sequence in the CMD. Second, it can identify and remove neighbouring overdensities without requiring a cross-match with existing cluster catalogues. This is shown in the bottom panel of Fig.~\ref{fig:phase0_vs_phase1}, where \texttt{phase\_1} removes a spatially distinct overdensity that overlaps with the target cluster in parallax and has relatively similar proper motions.

In many cases, however, the membership lists obtained in \texttt{phase\_0} and \texttt{phase\_1} are similar. \texttt{phase\_1} should therefore be regarded as a more restrictive refinement of the \texttt{phase\_0} selection rather than as a fundamentally different membership solution. For instance, this additional restriction can exclude faint stars whose larger parallax uncertainties broaden their astrometric distribution enough for the GMM to identify them as sufficiently detached from the main cluster component and remove them. The choice between the two phases consequently depends on the required balance between sample purity and completeness. We provide the results of phases 0 and 1 as \texttt{probs\_final\_0} and \texttt{probs\_final\_1}, respectively. Nevertheless, some difficult cases remain. These are often neighbouring clusters with very similar proper motions and parallaxes, and can be difficult to separate automatically when their main distinction is their position on the sky. These cases were identified through visual inspection of the astrometric and photometric spaces, and were inspected individually during the validation stage.

\subsection{Photometric cleaning}
\label{subsec:photometric_cleaning}

Although the astrometric procedure removes most contaminants, residual field stars remain visible in the photometric diagrams for some cases. We therefore introduced an additional photometric cleaning step based on the $G-G_{\rm RP}$ versus $G_{\rm BP}-G_{\rm RP}$ colour-colour diagram (CCD). This diagram was selected because cluster members usually define a narrow and well-behaved sequence, allowing contaminants to be identified without relying on stellar evolution models.

\begin{figure*}
    \centering
    \includegraphics[width=\textwidth]{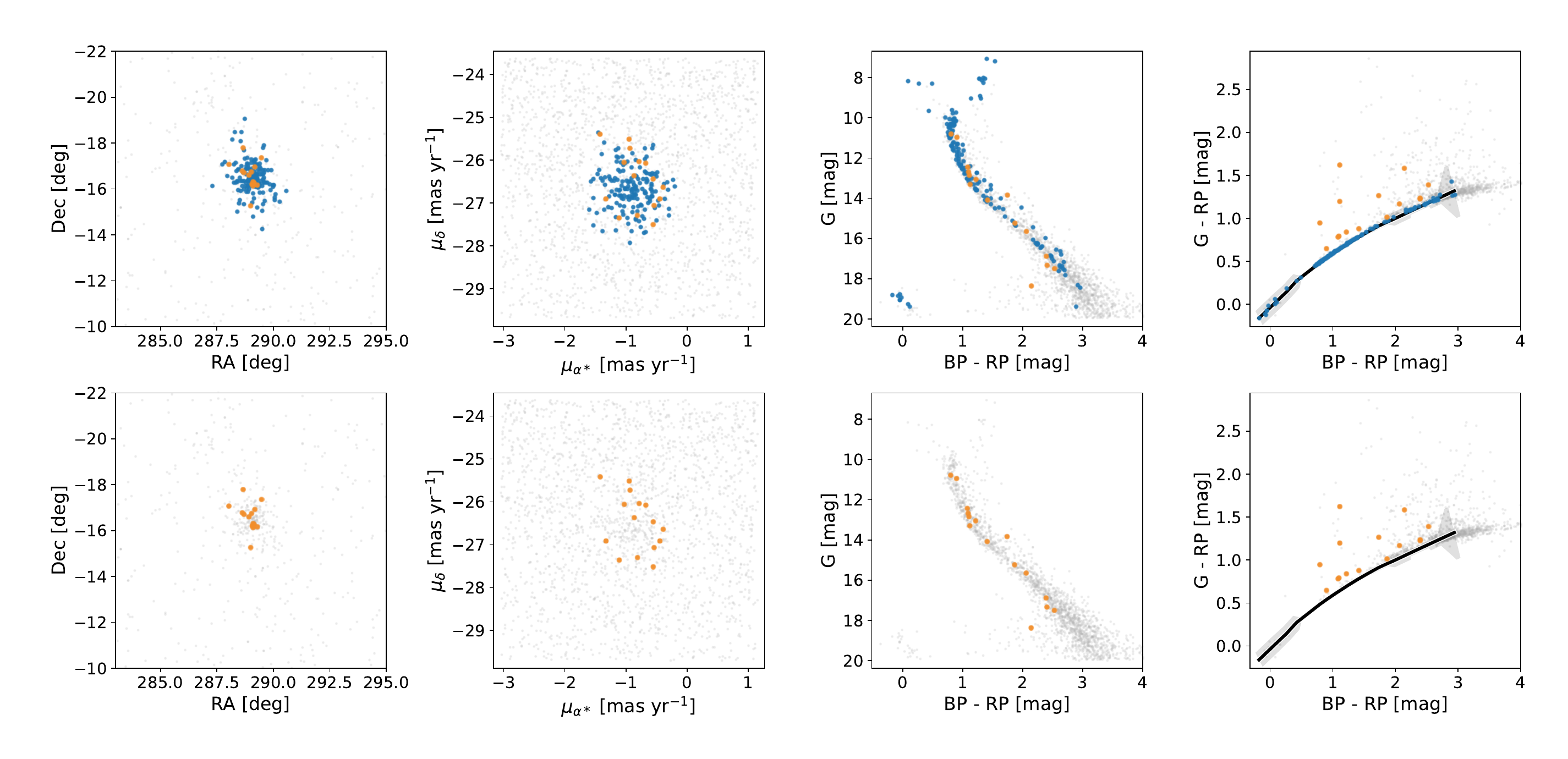}
    \caption{Example of the LOWESS-based photometric cleaning for \texttt{Ruprecht\_147}. From left to right, the panels show the (i) sky distribution, (ii) proper-motion diagram, (iii)  CMD, and (iv)  CCD. Top row: Astrometrically selected stars. Blue points are stars retained by the photometric cleaning, and orange points are stars flagged by the LOWESS procedure. Bottom row: Same diagnostics but highlighting only the flagged stars. Grey points are the surrounding field population. In the CCD panels, the black curve shows the fitted LOWESS relation and the shaded region the local tolerance interval.}
    \label{fig:lowess_removal}
\end{figure*}

For each cluster, we fitted a locally weighted scatterplot smoothing (LOWESS) regression \citep{Cleveland_1979} to the observed CCD sequence. We estimated the local intrinsic width of the sequence along the fitted relation using overlapping windows of width $0.25$\,mag, sampled every $0.1$\,mag, with a minimum of five stars required per window. When a window contained fewer than five stars, its width was increased in increments of $0.1$\,mag until this condition was satisfied. Within each window, we computed the total expected scatter by combining the dispersion of the member stars around the LOWESS relation with their individual photometric uncertainties. Stars lying at Euclidean distances larger than $5\sigma$ from the local sequence, or at distances larger than 0.5\,mag, were flagged, indicating that this procedure would remove them. This is repeated iteratively until no further stars are flagged.  Figure \ref{fig:lowess_removal} shows an example of the stars flagged by this method. Note that because the tolerance region is estimated locally along the CCD relation, it naturally adapts to the varying photometric precision across the magnitude range. The procedure remains fully data-driven and does not require an isochrone comparison. It also preserves objects such as blue stragglers and WDs because they remain consistent with the observed cluster sequence, avoiding the typical limitations of isochrone-based filtering. Flagged stars are retained in the provided membership tables and identified through the \texttt{is\_removed\_lowess} column, so the use of this flag is optional. Because these sources are flagged rather than removed from the released membership lists, their inclusion should be determined by the scientific objective of the analysis, depending on whether completeness or sample purity is prioritised. An important caveat concerning very crowded clusters is discussed in Sect.~\ref{sec:caveats}.

\subsection{Recommended usage}
\label{subsec:recommenadations}

For most applications, we recommend selecting stars that satisfy
\begin{align}
&\texttt{probs\_final\_1} > 0.5,  \nonumber \\
&\texttt{is\_removed\_lowess} \neq \texttt{True}.
\end{align}
This selection retains sources for which the photometric cleaning could not be evaluated, i.e. those with \texttt{is\_removed\_lowess} = \texttt{NaN}, because one or more Gaia photometric measurements were unavailable. These sources remain valid astrometric members and may be relevant for analyses that do not require complete photometry. Users requiring a sample for which the photometric cleaning has been successfully evaluated can instead adopt
\begin{align}
&\texttt{probs\_final\_1} > 0.5, \nonumber \\
&\texttt{is\_removed\_lowess} = \texttt{False}.
\end{align}
This more restrictive selection excludes stars flagged by the LOWESS procedure as well as sources without sufficient photometry to evaluate the CCD cleaning.

We also provide, in the mean cluster parameters table (Table~\ref{tab:mean_cluster_params}), the Jaccard similarity between the \texttt{phase\_0} and \texttt{phase\_1} membership selections obtained by retaining stars with membership probabilities greater than $0.5$ in both cases. The Jaccard similarity is defined as
\begin{equation}
J = \frac{\left| M_0 \cap M_1 \right|}
{\left| M_0 \cup M_1 \right|},
\label{eq:jaccard_similarity}
\end{equation}
where $M_0$ and $M_1$ are the set of stars selected from \texttt{phase\_0} and \texttt{phase\_1}, respectively.  This quantity measures the fraction of members shared by the two selections relative to their combined sample, and can be used as an additional diagnostic of the impact of the \texttt{phase\_1} refinement. When $J$ is high, typically $\gtrsim 0.8$, the \texttt{phase\_0} selection is generally consistent with the refined \texttt{phase\_1} solution and can provide a more complete sample, although it can retain residual contamination. Conversely, lower $J$ values indicate that \texttt{phase\_1} produced a significant change in the membership list. In these cases, \texttt{phase\_0} should be used with caution, since the \texttt{phase\_0} can contain a neighbouring cluster or a substantial level of contamination. These values should not be interpreted as strict thresholds, since the appropriate balance between completeness and purity depends on the characteristics of each cluster and on the goal of the scientific analysis.

\subsection{Caveats on the obtained memberships}
\label{sec:caveats}

\begin{figure*}
    \centering
    \includegraphics[width=\textwidth]{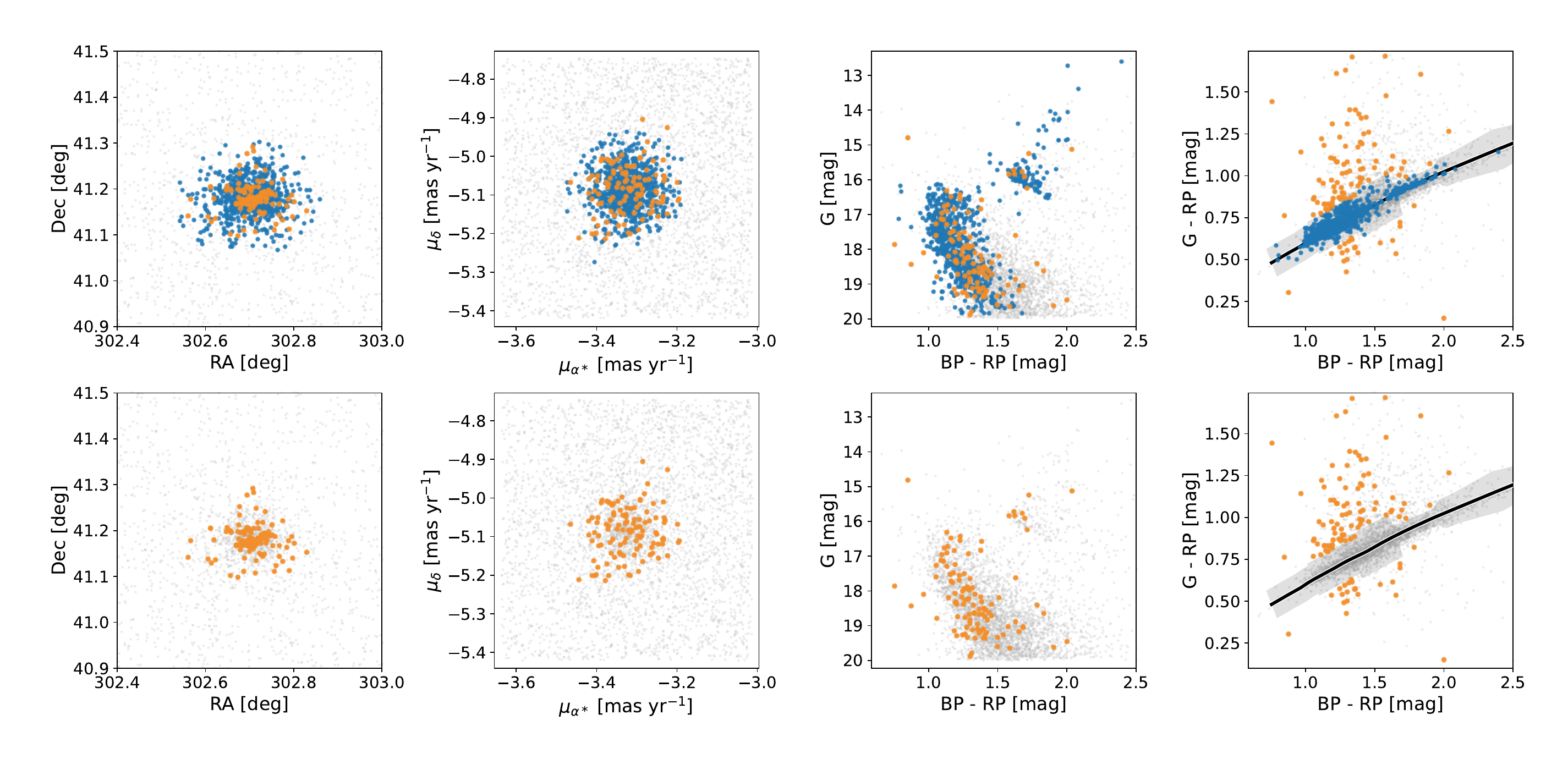}
    \caption{Same as Fig.~\ref{fig:lowess_removal} but for \texttt{IC\_1311}. Although the flagged stars are more dispersed in the CCD, many remain consistent with the cluster in astrometry, illustrating that the photometric cleaning can exclude likely members in crowded fields.}
    \label{fig:crowding}
\end{figure*}

An important caveat concerns the LOWESS-based photometric flag. The photometric uncertainties used to define the local tolerance region do not fully capture the additional scatter caused by crowding and blending. Figure~\ref{fig:crowding} illustrates such a case. Although a substantial number of stars are flagged by the LOWESS procedure, many of them remain concentrated in the same astrometric region as the retained cluster members. Their removal is therefore unlikely to reflect purely astrometric contamination, but rather the increased spread of the photometric sequence in crowded regions. Consequently, valid members in crowded or highly populated clusters can deviate from the narrow CCD sequence and be incorrectly flagged. The \texttt{is\_removed\_lowess} flag is therefore most useful when obtaining a clean photometric sequence is more important than retaining every possible member. For analyses requiring maximum membership completeness, particularly in crowded clusters, the astrometric selection should be preferred, and the photometric flag treated as an optional quality indicator.

Finally, the spatial veto requires a sufficient number of candidate members to determine whether their sky distribution is inconsistent with a random uniform field. Its performance can be uncertain for very sparse systems, particularly those with fewer than $\sim 30$ candidate members. The goal of this procedure was not to maximise the number of recovered clusters, but to obtain reliable and homogeneous membership lists for those we analysed. Some clusters not retained by the pipeline may correspond to low-contrast or otherwise difficult detections, and could potentially be recovered with a different hyper-parameter calibration or with a dedicated manual treatment. In the context of this paper, however, we prioritised membership reliability and traceability over completeness.

\section{Clusters parallax, proper motions, and radial velocity}
\label{sec:cluster_params}

We were able to estimate memberships for $3\,336$ clusters. For each analysed cluster, we provide the final membership list together with updated mean astrometric parameters, $\mu_{\alpha *}$, $\mu_{\delta}$, and $\varpi$, and their associated uncertainties. When RVs were available for a sufficient number of member stars, we also estimated the cluster RV and its uncertainty.

The membership catalogue is presented in Table~\ref{tab:membership_catalogue}, and contains the \textit{Gaia} DR4 \texttt{source\_id}, the astrometric and photometric measurements, and the probabilities obtained after \texttt{phase\_0} and \texttt{phase\_1}, named \texttt{probs\_final\_0} and \texttt{probs\_final\_1}, respectively. The table also includes the \texttt{is\_removed\_lowess} flag, which identifies stars rejected by the photometric LOWESS filtering procedure. 

Additionally, we present the mean cluster-parameter catalogue in Table~\ref{tab:mean_cluster_params}, providing the median sky position of the adopted members, the estimated cluster parallax and proper motions along with their corresponding errors, the observed dispersions of the member-star distributions and, when available, the RV estimated from the member stars. We emphasise that the reported standard deviations describe the spread of the individual member-star measurements rather than the intrinsic velocity dispersions of the clusters. Since measurement uncertainties are not accounted for, these values will generally overestimate the intrinsic dispersions, particularly for RVs. This distinction is important because intrinsic velocity dispersions have a physical interpretation in terms of the internal kinematics and dynamical state of the clusters.

The purpose of this table is not to define a new cleaned catalogue of confirmed clusters, but rather to characterise the DR3 cluster population reported by \citet{2023A&A...673A.114H} using \textit{Gaia} DR4 data. This enables a consistent comparison of the properties derived from \textit{Gaia} DR3 and DR4, including objects whose memberships were not redetermined in the present work. The column \texttt{membership\_source} identifies the membership list used for each object. For clusters whose memberships we redetermined in this work, \texttt{membership\_source = pyupmask\_dr4}. For the remaining objects, we cross-matched the original \citet{2023A&A...673A.114H} member lists to \textit{Gaia} DR4 and applied the same parameter-estimation procedure. These entries are identified by \texttt{membership\_source = hunt\_xmatched\_dr4}.

We estimated the cluster proper motions and parallaxes jointly by modelling the member-star distribution as a Gaussian population in the 3D space $(\varpi,\mu_{\alpha *},\mu_{\delta})$. The adopted values correspond to the maximum-likelihood solution for the mean vector, accounting for the individual \textit{Gaia} measurement uncertainties and the full astrometric covariance matrices. Before computing this solution, we retained only stars for which \texttt{tentative\_parallax\_bias} is available. We subtracted this bias from the measured parallax of each star, ensuring that the same parallax-bias correction was applied consistently to all stars entering the joint astrometric solution. This selection has a limited impact on the membership samples: the median retention fraction was $\sim 95\%$, and even for the cluster most affected by this cut, $81\%$ of the original members were retained. Additionally, we applied a $5\sigma$ clipping procedure based on the median absolute deviation (MAD) in the astrometric space before estimating the mean parameters.

The uncertainties we report for parallax and proper motions are the formal errors of the maximum likelihood mean, and they capture only the random component of the astrometric error budget. \textit{Gaia} parallaxes also carry a spatially correlated systematic error that varies smoothly across the sky, and for stars distributed on an angular scale of a cluster this component acts as a common offset rather than as an independent per-star error. This systematic term does not average down with the number of members, and it sets a floor on the accuracy of the mean parallax that is independent of cluster richness \citep{DR4-DPACP-207}. For comparison purposes, \citet[][priv. comm.]{DR4-DPACP-207} estimated both terms for our membership lists following their recipe, which models the covariance of the member-star parallax errors as a diagonal random term plus a spatially correlated systematic term that depends on the positions and magnitudes of each pair of sources, and propagates it to the weighted mean parallax of the cluster. The random term agrees with our tabulated parallax error, with the exception of some of the nearer and richer clusters where our error estimation does not absorb the line-of-sight depth of the cluster. The systematic term depends on ecliptic latitude $\beta$, and it is larger for low $|\beta|$ where the \textit{Gaia} scanning law delivers sparser and less uniform sky coverage than near the ecliptic poles. Combining random and systematic terms together, we see that our reported parallax error is underestimated by a factor of $1.6$ for clusters at $|\beta| > \ang{45}$ and a factor of $2.2$ for clusters at $|\beta| < \ang{45}$. We kept the formal random errors as the tabulated uncertainties and refer the reader to \citet{DR4-DPACP-207} for the propagation of the complete error budget.

We estimated RVs separately using a non-parametric approach. We considered only stars with \texttt{radial\_velocity\_origin = all\_source\_rvs}. We first applied a $3\sigma$ MAD-based clipping to remove discrepant RV measurements. We then modelled the RV distribution of the remaining member stars with a kernel density estimate (KDE), selecting the bandwidth through $k$-fold ($k = 5$) cross-validation. To estimate the uncertainty, we resampled the selected stars $1000$ times through bootstrap realisations, including random Gaussian sampling according to the individual RV uncertainties. For each realisation, we recorded the position of the KDE peak. We defined the final cluster RV as the mean of the $1000$ peak positions, and its uncertainty as their standard deviation.

\section{Open cluster internal kinematics}
\label{sec:internalKinematics}

The characterisation of the internal kinematics of OCs has advanced considerably with \textit{Gaia}, yet it remains challenging because the expected kinematic signatures must be inferred from sparse stellar distributions and proper-motion measurements whose uncertainties are often comparable to the signal itself. \citet{Guilherme-garcia_2023} showed that this problem can be addressed through a vector-field reconstruction approach to infer the underlying proper-motion field of OCs and searched systematically for coherent rotational and expansion/contraction patterns. Given that the reconstruction of the internal velocity fields critically depends on the quality of the proper-motion measurements, the improved astrometric precision of \textit{Gaia} DR4 enables a more robust detection of the kinematic patterns, also in more distant OCs. In this section, we follow a similar approach to \citet{Guilherme-garcia_2023} and search for clear signatures of internal OC kinematics in the \textit{Gaia} DR4 data.

\subsection{Kinematic reconstruction method}
\label{sec:kinematic-reconstruction}
    
In our analysis, we used the cluster parameters described in Sect.~\ref{sec:cluster_params}. For the reconstruction of the velocity fields, we considered a sample of stars with \texttt{probs\_final\_1} $> 0.5$, $G$ magnitudes below $19$ mag, matching the magnitude range of the DR3 memberships used for comparison in Sect.~\ref{sec:improved-patterns} (including DR4 stars down to $G = 20$ yields very similar results). We applied the same $5\sigma$ and $3\sigma$ MAD-based clipping as in Sect.~\ref{sec:cluster_params} to the total proper motion and RVs, respectively, keeping stars without measured RV.

To infer the internal kinematics, we used a Gaussian process regressor to reconstruct the smooth velocity field of each cluster. We started by applying a perspective correction \citep{van_Leeuwen_2009} and removed the bulk motion of each cluster. Then, we applied an orthographic projection to project the stars to the tangent plane centred on the cluster. Finally, we fitted the Gaussian process regressor with a radial basis function kernel. This function describes the spatial correlation between points depending only on their relative distances. The kernel length-scale was treated as a free parameter and optimised by maximising the log-marginal likelihood with $100$ optimiser restarts. After reconstructing the velocity field in the location of the observed stars and in a regular grid, we decomposed the velocity field into its angular ($V_\theta$) and radial ($V_\rho$) components. We repeated the process to assess the robustness of the results, including sampling of the stellar velocities with their errors, and verified that we recovered the same kinematical patterns. For an easier detection of the kinematic patterns, we used the LOWESS regression technique to adaptively smooth the trend in the angular and RV components. In the following plots, we adopt a regularisation factor $f = 0.5$, and a linear local approximation. 

\subsection{Improved kinematic patterns}
\label{sec:improved-patterns}

\begin{figure*}[]
    \centering
    \includegraphics[width = 0.93\textwidth]{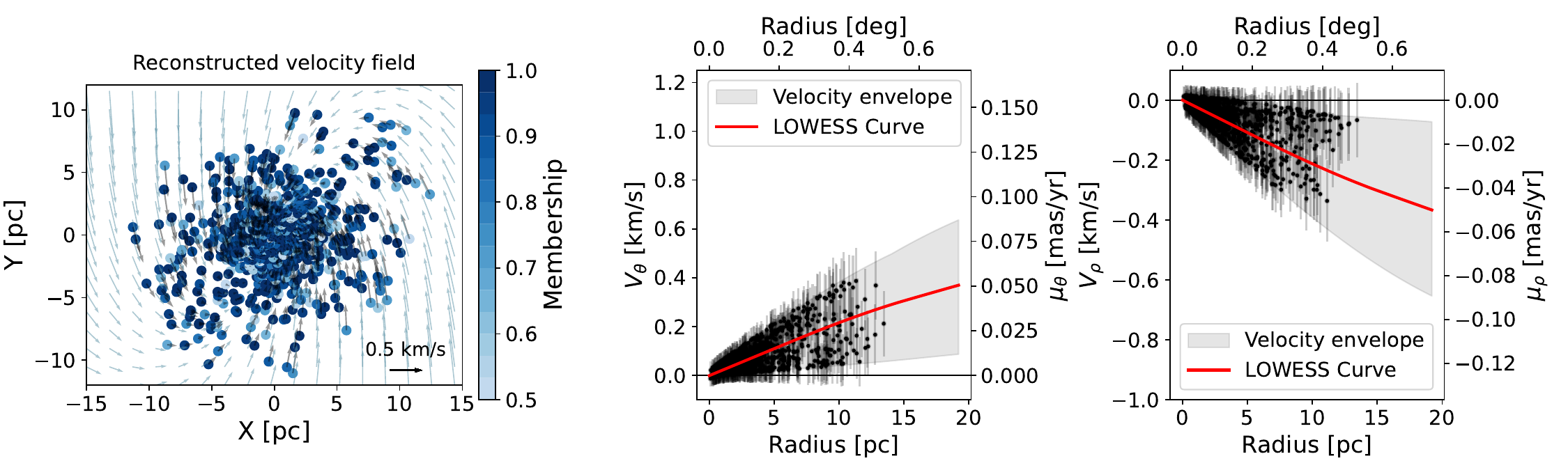}\
    \includegraphics[width = 0.93\textwidth]{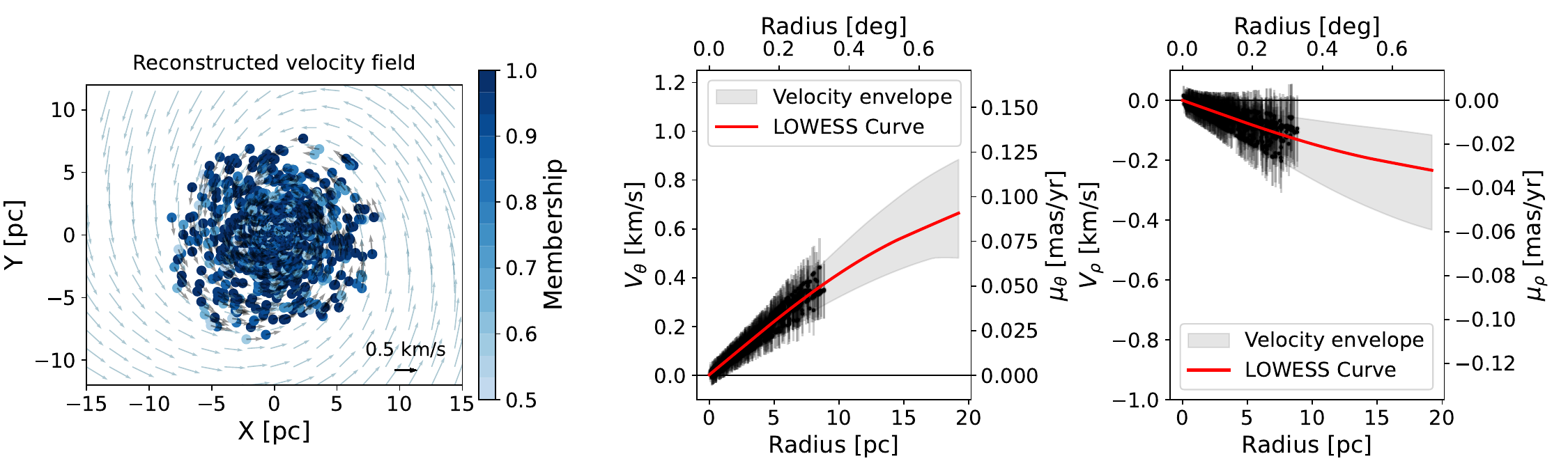}
    \caption{Spatio-kinematic analysis for the rotating cluster \texttt{NGC\_7654} with \textit{Gaia} DR3 (top panels) and DR4 data (bottom panels). From left to right, columns show: (i) sky positions of the OC members together with the reconstructed velocity fields, where darker stars correspond to more certain members; (ii) the angular velocity component of the member stars; and (iii) the radial component of the velocity. For both the middle and right columns, the velocity envelope (shown as a shaded area) corresponds to the $1_\text{st}$ and $99_\text{th}$ percentiles of the velocity values measured along the circumference at a given radius, and the obtained LOWESS curve is shown in red.}
    \label{fig:NGC_7654_dr3_vs_dr4}
\end{figure*}

\begin{figure*}[]
    \centering
    \includegraphics[width = 0.95\textwidth]{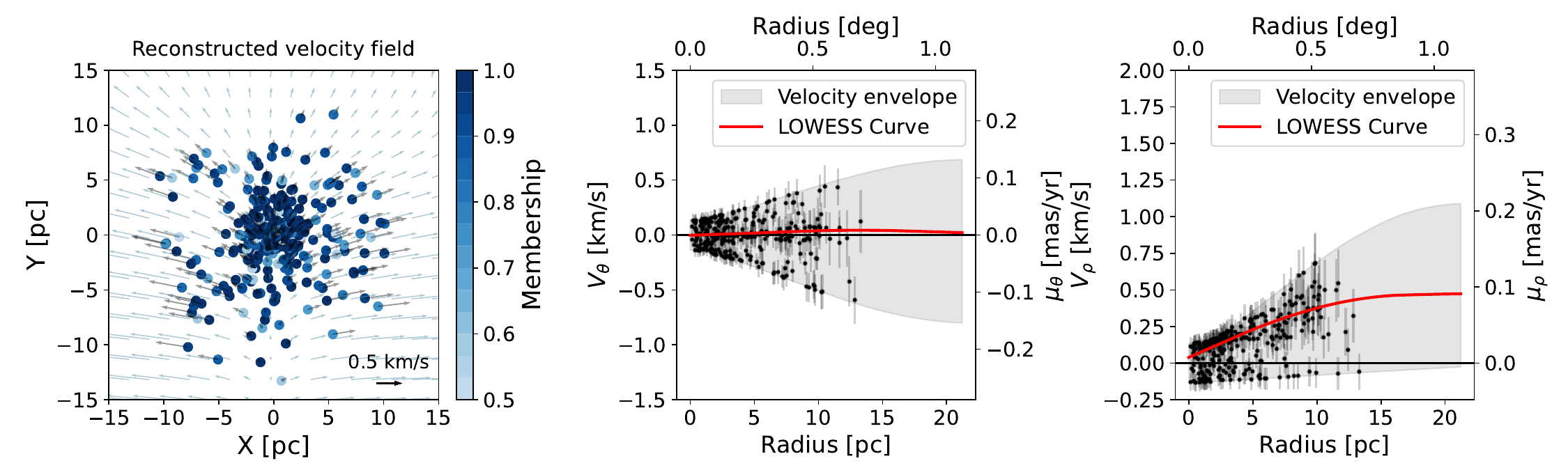}\
    \includegraphics[width = 0.95\textwidth]{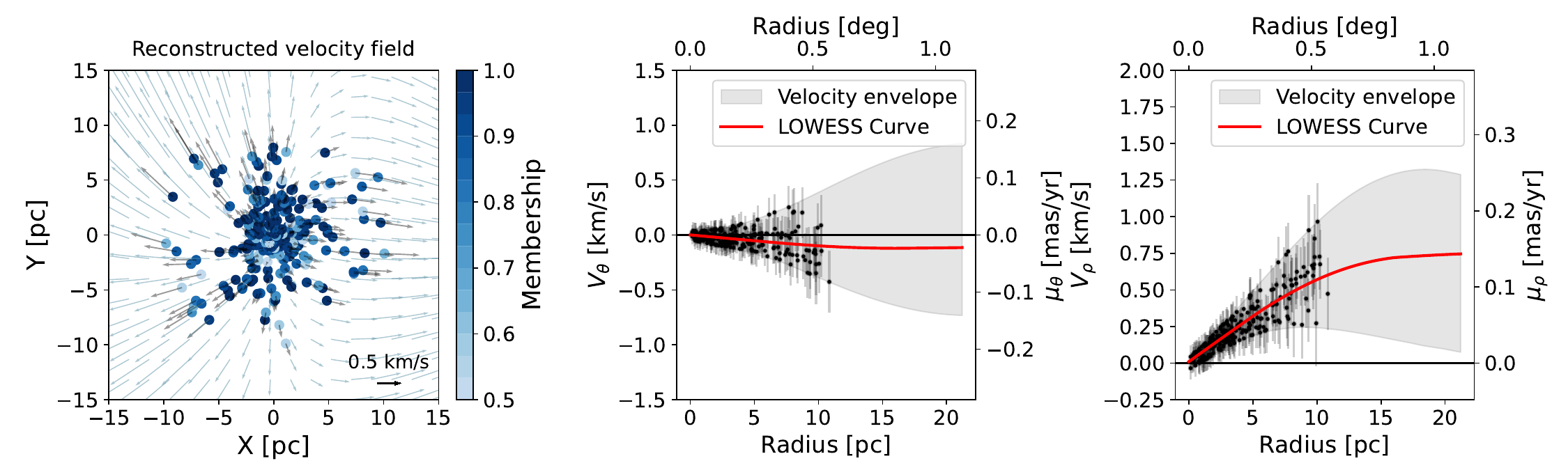}
    \caption{Same as Fig.~\ref{fig:NGC_7654_dr3_vs_dr4} but for the expanding cluster \texttt{NGC\_6811}.}
    \label{fig:NGC_6811_dr3_vs_dr4}
\end{figure*}

We applied our method to the membership lists presented in Sect.~\ref{sec:membership}. To illustrate the gains in data quality from \textit{Gaia} DR3 to DR4, we recomputed memberships using the method described in Sect.~\ref{sec:membership} using DR3 data and compared the resulting kinematical maps. Figure~\ref{fig:NGC_7654_dr3_vs_dr4} shows the improved kinematical pattern through the reconstructed velocity field for \texttt{NGC\_7654}. In the left panels, the sky positions of the member stars are plotted with the corresponding reconstructed velocity vectors overlaid. For the redetermined members using DR3 data (top left panel), only a distorted rotation is seen, while when using DR4 data (bottom left panel) a very clear face-on rotation appears. In both cases (DR3 and DR4), we see a positive trend in the LOWESS regression (red line) in the angular component $V_\theta$ (middle panels), with the trend found in \textit{Gaia} DR4 being much clearer. In the radial component $V_\rho$, we detect a weak negative trend, which can be indicative of contraction. Another example is presented in Fig.~\ref{fig:NGC_6811_dr3_vs_dr4} for \texttt{NGC\_6811}. The redetermined members for DR3 data (top panels) show a distorted pattern possibly hinting at an expansion, but where all stars seem to move in the same direction. When considering DR4 data, the expansion becomes evident, and it is confirmed by the positive trend in the radial component $V_\rho$. The angular component $V_\theta$ has a flat trend around 0, indicating a lack of rotation.

These two cases show how the kinematical patterns become increasingly clear due to the data quality improvements from DR3 to DR4.  Additionally, to further characterise the improvement derived from the new membership lists, we also applied our method to the members reported by \citet{2024A&A...686A..42H} for these two OCs. The detection of rotation for \texttt{NGC\_7654} is less clear and has larger scatter. No signal is detected for \texttt{NGC\_6811}. Altogether, this shows the importance of both the gains in data quality from \textit{Gaia} DR4 and a robust membership determination to reveal kinematical patterns that could be partially or entirely masked when using the DR3 memberships from \citet{2024A&A...686A..42H}.

\section{Open cluster population kinematics and chemistry}
\label{sec:OCkinematics}

In this section, we investigate the kinematics and chemistry of the OC population to illustrate the improvement of \textit{Gaia} DR4 over DR3 in spectroscopic observations from the Radial Velocity Spectrometer (RVS). The impact of the increased magnitude limit, precision, and accuracy of RVs on cluster studies is described in detail in \citet{DR4-DPACP-249}, while metallicities ([M/H]) from GSP-Spec are described in \citet{DR4-DPACP-265}. We adopted the list of OCs from \citet{2024A&A...686A..42H}, with the new memberships and recommended selection described in Sect.~\ref{sec:membership}, appending the objects that \citet{2024A&A...686A..42H} classify as moving groups. These are mainly dissolving clusters, and remain representative of the OC population. Cluster parallaxes, proper motions, and RVs are obtained through the procedure described in Sect.~\ref{sec:cluster_params}.

\subsection{Kinematic ridges and streaming motions}
\label{subsec:ridges-streaming}

Galactic kinematics can reveal important clues on the underlying forces of the Milky Way and the processes that shape their evolution \citep{BinneyTremaine:2008}. In our Galaxy, OCs are among the most robust tracers, thanks to the great precision of their estimated distances, kinematics, ages, and chemical abundances. Most of the stars in the Galaxy are thought to originate in clusters \citep[e.g.][]{Elmegreen:2000,Lada:2003} and later disperse into the field \citep[e.g.][]{Portegies:2001,DeLaFuenteMarcos:2008,Viscasillas:2023}, and therefore it is very interesting to compare the large-scale kinematics of clusters and field stars, and investigate how they respond to the various perturbations acting on the Galactic disc. For the kinematical analysis, we retained only OCs with at least five members with available 6D phase-space information, adopting the cluster RVs of Sect.~\ref{sec:cluster_params}, leaving a sample of $4\,119$ clusters. The 3D position of each cluster is taken as the median of its members.

Taking advantage of this 6D information, we first examined the distribution of Galactic azimuthal velocity $V_\phi$ as a function of Galactocentric radius $R$ for the clusters in our sample. This space is known to host diagonal ridges in the distribution of field stars \citep{Antoja:2018, Kawata:2018}, which may originate from phase-mixing triggered by a perturbative event, such as the impact of the Sagittarius dwarf galaxy, or from resonances with the Milky Way's bar and spiral arms \citep[e.g.][]{Hunt:2018, Hunt:2019, Khanna:2019, Fragkoudi:2019, Laporte:2019, Antoja:2022}. A comprehensive review of our current knowledge of the $V_\phi$ versus $R$ ridges, covering both the observational results and the possible mechanisms behind their formation, can be found in \citet{Hunt:2025}.

Mapping the 6D phase space with OCs has traditionally been challenging compared to field stars, given their poorer statistics. On the other hand, since OC positions and velocities are based on multiple, independent observations of individual member stars, they are expected to be measured with extremely high accuracy and precision. Using OCs in \textit{Gaia} DR2, \citet{Tarricq:2021} found signatures of the $V_\phi$ versus $R$ ridges that qualitatively follow the diagonal overdensities mapped with field stars, a result confirmed in \textit{Gaia} DR3 by \citet{GaiaCollRecioBlanco:2023}.

\begin{figure}
        \centering
    \includegraphics[width=\columnwidth]{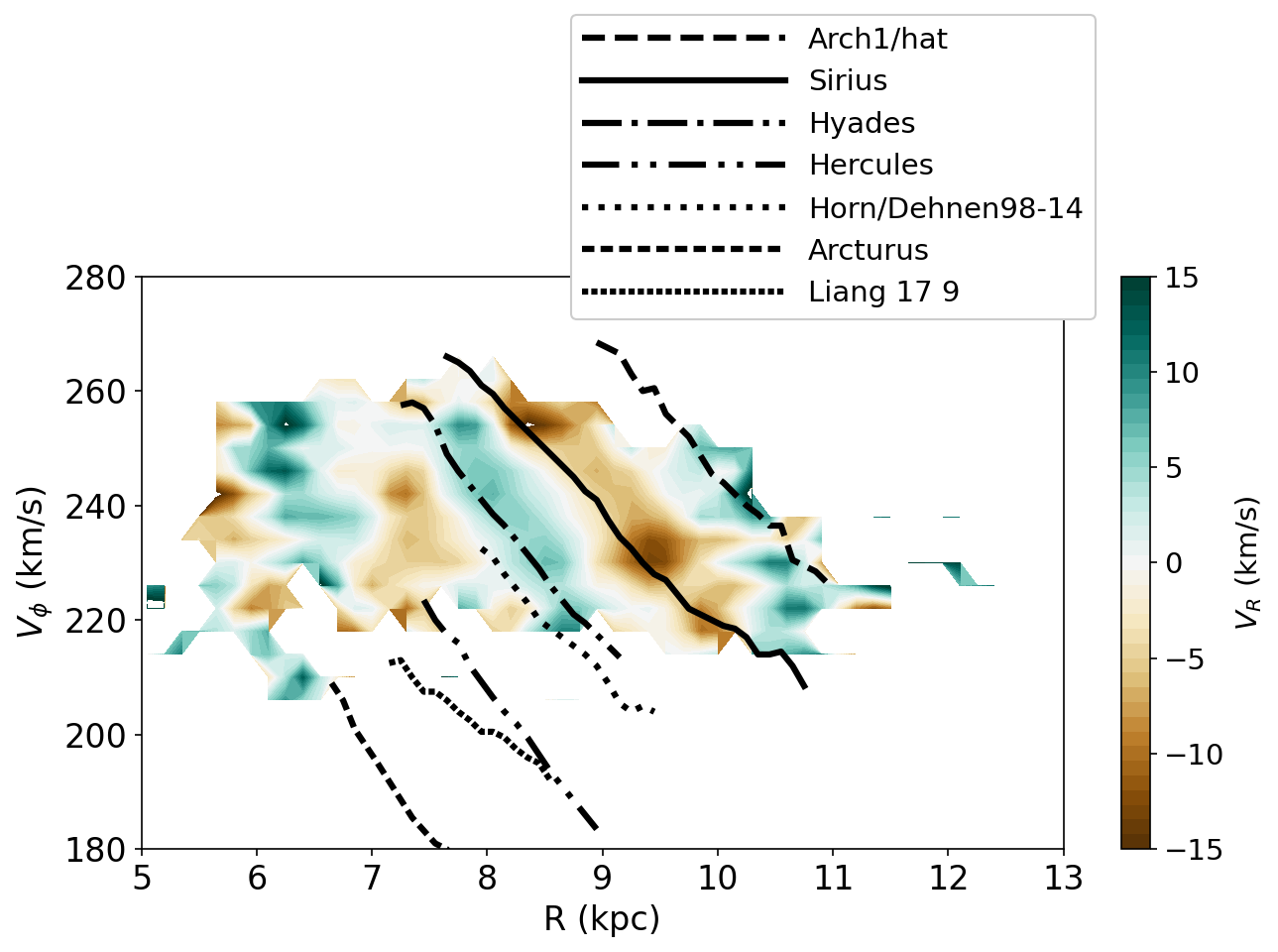}
        \caption{Map of the mean RV ($V_R$) of the OCs in the $V_{\phi}$ vs R space, where $V_{\phi}$ is the Galactic azimuthal velocity, and R is the Galactocentric radius of each cluster. Black lines show diagonal ridges from \citet{Ramos:2018}, based on field stars.}
        \label{fig:ridges_Vphi_vs_R_colVR}
\end{figure}

Figure~\ref{fig:ridges_Vphi_vs_R_colVR} shows a smoothed map of the $V_\phi$ versus $R$ space of our sample, colour-coded by $V_R$, the velocity of each cluster along the Galactocentric radius, positive (negative) for clusters moving towards the outer (inner) disc. The smoothing procedure is described in Appendix~\ref{app:bivariate_smoothing}. A clear alternating pattern is apparent in $V_R$. A similar behaviour has already been reported for field stars \citep[e.g.][]{Antoja:2018, Laporte:2019, Khanna:2019}, but, to our knowledge, this is the first time it is reported for OCs. Its detection here is presumably enabled by the substantial increase in RV data in DR4. Figure~\ref{fig:ridges_Vphi_vs_R_colVR} also compares this pattern with the ridges of \citet{Ramos:2018} (black lines), based on field stars. The $V_R$ pattern mapped with our OC sample aligns with several of these known ridges. In particular, the Hyades coincide with a diagonal feature of systematically positive $V_R$, Sirius with a region of systematically negative $V_R$, and, where our data overlap, Arcturus shows systematically positive $V_R$.

\begin{figure}
        \centering
    \includegraphics[width=\columnwidth]{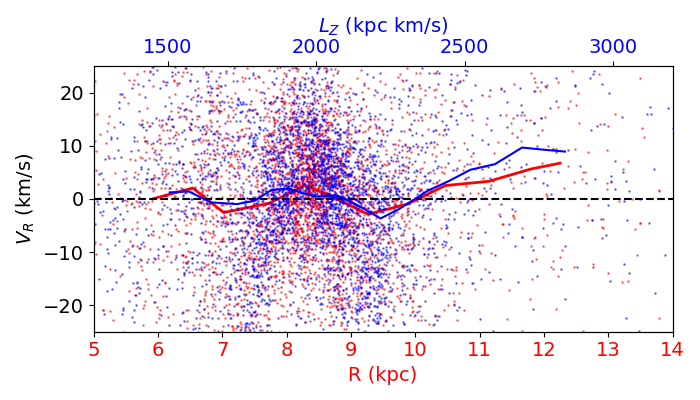}
        \caption{Distribution of $V_R$ as a function of Galactocentric radius ($R$; red points) or angular momentum ($L_Z$; blue points). The corresponding running medians are shown as solid red and blue lines, respectively.}
        \label{fig:VR_wave}
\end{figure}

Figure~\ref{fig:VR_wave} shows the $V_R$ motions of our OCs as a function of Galactocentric radius $R$ (red points, lower x-axis) and angular momentum $L_Z = R\,V_\phi$ (blue points, upper x-axis), together with their running medians (smoothing windows of $1$\,kpc in $R$ and $450$\,kpc\,km\,s$^{-1}$ in $L_Z$). The $V_R$ motions show systematic undulations as a function of both $R$ and $L_Z$, a behaviour also reported from field stars. Using \textit{Gaia} DR2, \citet{GaiaCollKatz:2018} mapped an alternating $V_R$ pattern in the disc out to about $2$\,kpc in heliocentric distance (their Fig.~10, upper left panel). \citet{Friske:2019} found a wave-like pattern in $V_R$ as a function of guiding radius $R_g$ or $L_Z$, approximately within $1400 < L_Z < 2400$\,kpc\,km\,s$^{-1}$ (and $2$ to $2.5$\,kpc in heliocentric distance). Using giant stars in \textit{Gaia} DR3, \citet{GaiaCollDrimmel:2023} showed streaming motions in $V_R$ over an unprecedentedly large portion of the disc, and \citet{Poggio:2025}, using young giants and Cepheids, mapped a large-scale vertical corrugation in $Z$, $V_Z$, and $V_R$, with a peak of systematically positive $V_R$ between approximately $10$ and $14$\,kpc. Our OC sample is in qualitative agreement with these field-star results.

\subsection{Radial metallicity gradient}
\label{subsec:metallicity-gradient}

For the metallicities of the OC population, we considered the calibrated [M/H] values from GSP-Spec (\texttt{mh\_gspspec\_calib}, in the \texttt{ap\_rvs} table) for the members of OCs and moving groups, applying the criteria that define a high-quality GSP-Spec sample (see the online documentation; Sect.~16.3.4.7\footnote{URL to be added}). We adopted the median [M/H] per cluster after a $3\sigma$ iterative rejection of outliers, obtaining a metallicity for $2199$ clusters. A sample of these metallicities is shown in Table~\ref{tab:median_cluster_metallicity}.

\begin{figure}
        \centering
    \includegraphics[width=\columnwidth]{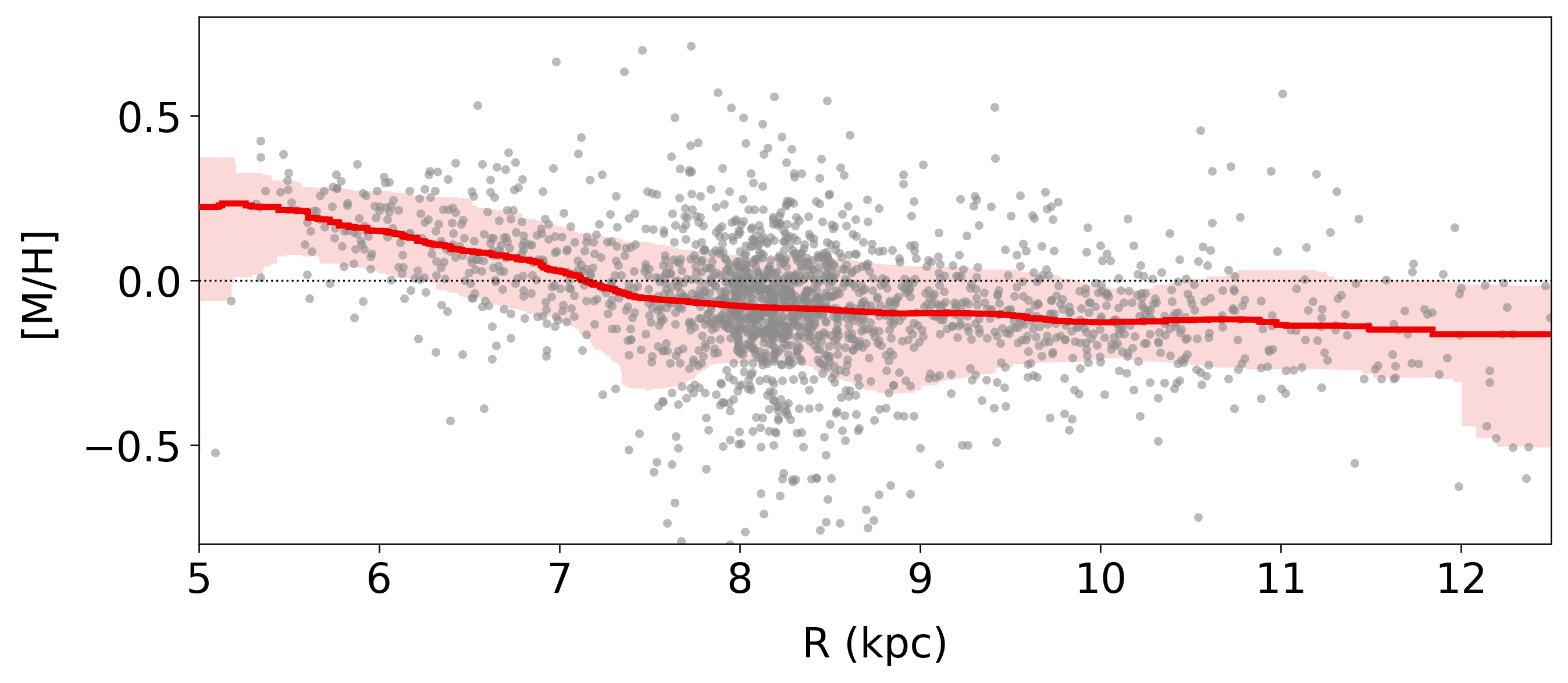}
        \caption{[M/H] distribution of the OC population vs Galactic radius, with median values and $16$th--$84$th percentiles in bins of $0.25$\,kpc, smoothed by a Gaussian kernel.}
        \label{fig:mh_gradient}
\end{figure}

The sample defines a clear Galactic radial gradient, shown in Fig.~\ref{fig:mh_gradient} together with the running median and $16$th--$84$th percentiles. The low intrinsic scatter demonstrates the quality of the new spectroscopic metallicities in DR4. The number of OCs defining the gradient, and their particularly large number around the solar position, reflect the unprecedented size of the DR4 RVS catalogue compared to similar studies based on DR3 photometric \citep[e.g.][]{2024AJ....167...12C}, spectrophotometric \citep[e.g.][]{2025A&A...699A.246H}, or spectroscopic \citep[e.g.][]{GaiaCollRecioBlanco:2023} metallicities. The gradient shows two regimes with a change close to the solar neighbourhood, steeper in the inner disc and shallower in the outer part, a change in slope that previous OC-based studies have already reported and that is well established \citep[see e.g.][]{GaiaCollRecioBlanco:2023, 2024A&A...687A.239C, 2025A&A...699A.246H}. However, the exact shape of the gradient and the position of the break remain controversial due to low-number statistics. Modelling the gradient is beyond the scope of this paper, but the size and precision of the new DR4 OC sample will allow an in-depth investigation of this important property of the Galactic disc.

\section{Open cluster ages and fundamental parameters}
\label{sec:ages}

We derived fundamental cluster parameters, for example the extinction, distance, age, and metallicity, for two samples: the OCs not reported by \citet{2024A&A...686A..42H} for which such estimations are not available (presented in Sect.~\ref{subsec:new-clusters}) and the known OCs that host WDs. For the latter, \textit{Gaia} DR4 and the memberships derived in this work provide an opportunity for a completely independent selection of cluster WDs with the most robust criteria, which we used both to characterise this population and to cross-check the isochrone-based ages derived here against an age estimate from the WD cooling sequence.

\subsection{The method}
\label{sec:ages-method}

To redetermine the fundamental parameters for the OCs, we applied the approximate Bayesian method described in \citet{2026A&A...Kallimanis}. We estimated these parameters simultaneously using the CMDs in various passbands, namely \textit{Gaia}'s $G$, $G_\text{BP}$, and $G_\text{RP}$ and the synthetic SDSS $(i, g-z)$ obtained through \textit{Gaia} DR4 XP spectra \citep{DR4-DPACP-286}. This multi-band approach alleviates degeneracies between metallicity, extinction, age, and distance, because different passbands have different sensitivities to these parameters. Extinction is treated in terms of the parameter $A_0$ of the \citet{fitzpatrick19} extinction law with the colour-dependent extinction approximation of \citet{danielski18}. We then fitted the data to a set of PARSEC 1.2S isochrones \citep{bressan_parsec, chen14}. Due to the stochasticity of synthetic cluster CMD generation, the final posterior distribution is obtained through a Bayesian surrogate model of the likelihood, as elaborated in \citet{2026A&A...Kallimanis}. Best-fit values and uncertainties for each parameter are obtained from the full joint posterior distribution.

\begin{figure}
    \centering
    \includegraphics[width=\columnwidth]
    {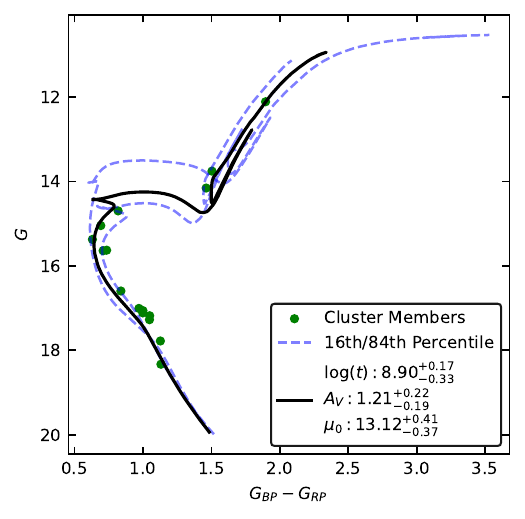}
    \caption{Best-fit isochrone and uncertainties for the newly discovered \texttt{GaiaDR4\_OC\_4}. Uncertainties are derived from the 16th and 84th quantiles of the joint posterior probability distribution of parameters. Isochrones in dashed lines correspond to the 1$\sigma$ boundaries of the age fit, which also account for correlations with the distance modulus $\mu$ and extinction $A_V$. Uncertainties are inherently large due to the low membership count, but the red clump and main-sequence turnoff are well fitted.}
    \label{fig:age_fit_new_cluster}
\end{figure}

We applied this method with different priors depending on the sample. For the OCs hosting WDs (Sect.~\ref{sec:whitedwarfs}), we imposed a distance prior from the \textit{Gaia} parallaxes and a metallicity prior derived from GSP-Spec metallicities ([M/H]; \citealt{DR4-DPACP-265}) for cluster members. The large number of members with available GSP-Spec metallicities in DR4 allows this Bayesian approach to converge reliably. For the $50$ OCs in Sect.~\ref{subsec:new-clusters}, whose CMDs are typically much sparser, we instead imposed a distance modulus prior from the parallaxes, a broad, sub-solar metallicity prior ([M/H] $< 0$) as appropriate to this region of the Milky Way disc \citep[e.g.][]{2024A&A...687A.239C}, and a prior on the extinction parameter $A_V$ derived from the extinction map of \citet{wang25_extinction}, which has broad distance coverage and has been shown to agree well with OC isochrone fits \citep{2026A&A...Kallimanis}. The resulting parameters carry substantially larger uncertainties than for the WD-hosting sample, owing to the low membership counts and CMD sparsity typical of these distant OCs. The resulting age and distance trends for this sample are discussed in Sect.~\ref{subsec:new-clusters}. Results are given in Table~\ref{tab:cluster_ages_new_clusters}, and an example fit is shown in Fig.~\ref{fig:age_fit_new_cluster}.

\subsection{White dwarf population in known OCs}
\label{sec:whitedwarfs}

As the endpoints of evolution for stars up to $\approx8\,M_\odot$, most cluster members eventually become WDs, cooling exponentially over billions of years along tracks set primarily by their composition and mass. The precision of \textit{Gaia} astrometry has revealed this cooling physics directly in the field WD population, through the discovery of the `Q-branch' \citep{GaiaCollaboration2018B} and its explanation as the result of crystallisation and Ne distillation in the cores of massive WDs \citep{2019ApJ...886..100C}. Because a WD's cooling age, added to the age of its progenitor, yields the total age of the system, cluster WD populations offer an age estimate independent of the isochrone fit to the surviving main-sequence stars (Sect.~\ref{sec:ages-method}). Cluster WDs also constrain the initial-final mass relation (IFMR), the relation between a star's initial and remnant mass, since the progenitor mass can be inferred from the cluster age and the WD's current temperature: the empirical IFMR compiles many such measurements, from clusters as well as wide binaries \citep{Cummings_2018,2018ApJ...860L..17E}. \citet{Miller2026} recently analysed cluster WDs drawn from \textit{Gaia} DR3, combining the cluster catalogue of \citet{2023A&A...673A.114H} with the \textit{Gaia} photometric WD catalogue of \citet{2019MNRAS.482.4570G} to identify $144$ candidates, of which many proved to be interlopers.

We selected stars satisfying the recommended membership criteria for complete photometry (Sect.~\ref{subsec:recommenadations}; i.e. \texttt{probs\_final\_1} $> 0.5$ and \texttt{is\_removed\_lowess} = \texttt{False}) from the WD region of the Hertzsprung-Russell diagram, as outlined in \citet{Vincent24}. This yields a candidate list of $53$ WDs with high-probability cluster membership, in $22$ clusters. If the photometric LOWESS criterion is not applied, we obtain a more permissive selection of $71$ WDs in $28$ OCs. Both selections are smaller than the $88$ known cluster WDs studied by \citet{Cummings_2018} before \textit{Gaia}, but similar to the $60$ objects selected by \citet{Miller2026}. There is a balance to be struck between completeness and reliability: we recover all $11$ reported WDs in Praesepe (\texttt{NGC\_2632}), but only $7$ of the expected $10$ core members in the Hyades (\texttt{Melotte\_25}). Part of this incompleteness is likely attributable to the faintness of WDs in the \textit{Gaia} band, since the observed space density in the $100$\,pc sample already declines beyond $40$\,pc \citep{GaiaCollaboration2021S}. 

\begin{figure*}
    \centering
    \includegraphics[width=\textwidth]
    {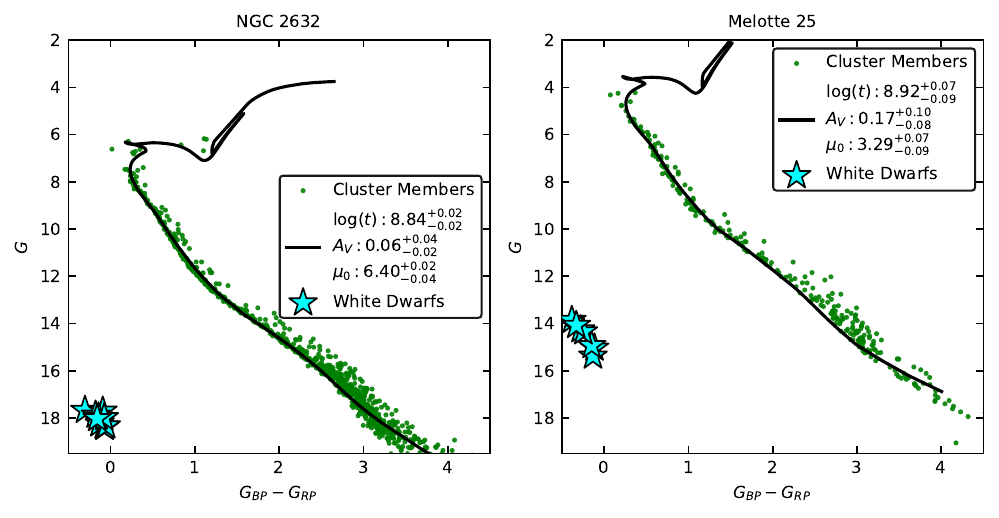}
    \caption{Best-fit isochrones for the clusters richest in WDs: Praesepe and Hyades. Uncertainties are derived from the 16th and 84th quantiles of the joint posterior probability distribution of parameters. Due to the high statistics of these clusters, the parameters are well constrained.}
    \label{fig:age_fits_wd}
\end{figure*}

We first derived isochrone ages for the $28$ OCs that possibly contain WDs, according to our updated DR4 memberships (Sect.~\ref{sec:membership}), using the method and priors described in Sect.~\ref{sec:ages-method}. Results for these clusters are given in Table~\ref{tab:cluster_ages}, and example fits are shown in Fig.~\ref{fig:age_fits_wd} for the two clusters richest in WDs, Praesepe and the Hyades.

We then independently derived an age for each WD from its cooling sequence. The total age is the sum of the time spent cooling and the age of the progenitor star, the latter inferred from the WD's mass via the IFMR. We used the code \textsc{wdwarfdate} \citep{wdwarfdate_kiman22}, which fits WD ages with Bayesian statistics assuming a uniform C/O mixture and single-star evolution, using the Montreal cooling tracks \citep{montreal_tracks20} and the IFMR of \citet{Cummings_2018}, consistent with the PARSEC 1.2S isochrones adopted in Sect.~\ref{sec:ages-method}. We supplied $T_{\rm eff}$ and $\log g$ from \textit{Gaia} DR3 XP spectra \citep{Vincent24}, restricting the analysis to WDs with $M>0.45\,M_\odot$, which are likely products of single-star evolution: $8$ of the $28$ OCs contain such WDs, and we derived their ages individually (Table~\ref{tab:individual_wd_ages}).

Table~\ref{tab:age_comparison_wd} compares the isochrone and WD-cooling ages. Despite deriving the WD ages one by one, without a co-evolution prior, we obtain agreement within $3\sigma$ for the majority of OCs. Only two, \texttt{RSG\_5} and \texttt{Theia\_517}, show significant tension, though in both cases the comparison rests on the fit of a single WD. The internal spread of WD ages within Praesepe, the most populated cluster in our sample, indicates that the true $\log$ age uncertainty exceeds the nominal uncertainty from a single-WD fit, suggesting the tensions reported here are overestimated rather than indicating a genuine discrepancy between the two methods.

\section{Stellar variability in OCs}
\label{sec:stellarvariability}

\textit{Gaia} DR4 delivers a substantially expanded set of variability, binarity, and multi-epoch data products for the stars in our OC sample. This section presents two applications, from different angles, of this expanded information: as a data-quality tool for cluster membership analysis, and as a science target itself. In Sect.~\ref{sec:RVvariability}, we use the variability and non-single-star (NSS) classifications to remove variable-RV stars before determining a cluster mean RV, improving its reliability as a membership diagnostic. In Sect.~\ref{sec:Halphavariability}, we instead exploit the new low-resolution epoch spectra (De Angeli et al., in prep.), a data product not available in previous \textit{Gaia} releases, to detect variability in the H$\alpha$ line and identify candidate emission-line activity among cluster members.

\subsection{Radial velocity cleaning using variability and binarity information}
\label{sec:RVvariability}

The cluster RVs derived in Sect.~\ref{sec:cluster_params} can be further refined using the variability and binarity information available in the \textit{Gaia} DR4 archive. Intrinsic variability information is found in tables with names starting with \texttt{vari}, and binarity information in tables with names starting with \texttt{nss} (non-single stars), as well as in the \texttt{rvs\_two\_body\_orbit} table. For this purpose, we are interested in obtaining a sample of stars with a RV that is `constant', i.e. not significantly variable, so that they can serve as a verification of cluster membership. All constant-RV stars in a given cluster should have a RV consistent with the cluster RV.

We determined the cluster RV and its uncertainty following the procedure described in Sect.~\ref{sec:cluster_params}, with one difference: before applying it, we removed variable stars identified in the following tables: 
\texttt{nss\-\_acceleration\-\_astro},
\texttt{nss\-\_masses},
\texttt{nss\-\_multiple\-\_orbits},
\texttt{nss\-\_non\-\_\-linear\_\-spectro},
\texttt{nss\_two\_body\_orbit} (solution types containing spectroscopic binaries, SB),
\texttt{rvs\-\_two\-\_body\-\_orbit},
\texttt{vari\_cepheid},
\texttt{vari\-\_eclipsing\-\_binary} (positive \texttt{frequency\-\_rv\-\_consistency\-\_flag}),
\texttt{vari\-\_long\-\_period\-\_variable} (where \texttt{frequency\-\_rv\-\_consistency\-\_flag} was determined),
\texttt{vari\-\_rotation\-\_modulation} (where an \texttt{rv\-\_period} was determined), and
\texttt{vari\-\_rrlyrae}, 
together with their supplementary tables where available (suffix \texttt{\_suppl}). Further binarity/variability tables are available in the archive, but we focus here on those that include RV information.

\begin{figure}
        \centering
        \includegraphics[width=\columnwidth]{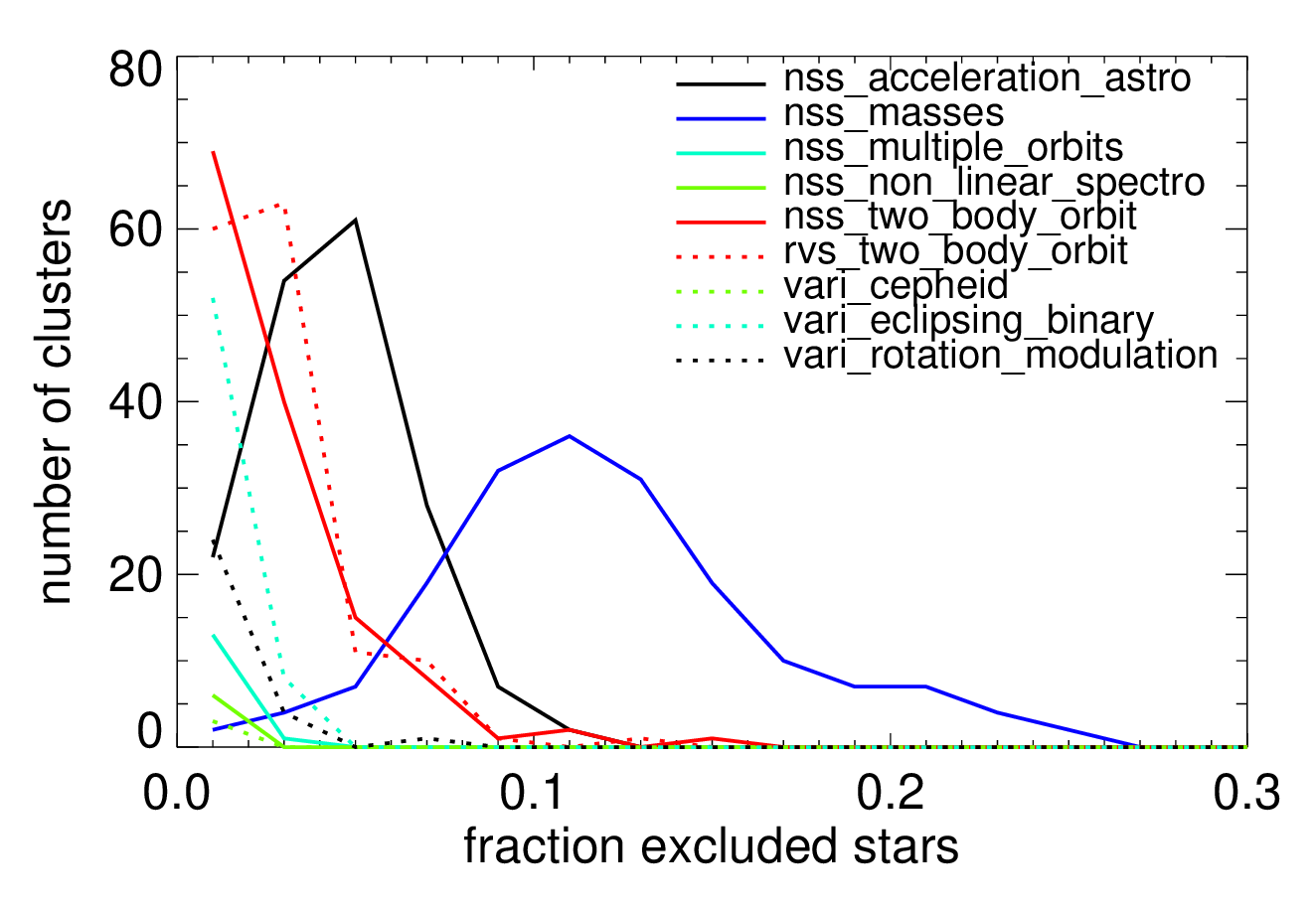}
        \caption{Histogram of the fraction of stars in a given cluster that are excluded from the cluster RV determination on the basis of variability/binarity. The different lines indicate the various criteria. The number for fraction $=0$ is not plotted.}
        \label{fig:rv_excluded_histogram}
\end{figure}

Figure~\ref{fig:rv_excluded_histogram} shows the importance of the different variability/binarity exclusion criteria. Most exclude $10\%$ or less of the stars in a given cluster, with the exception of \texttt{nss\_masses}, which can exclude a higher fraction for some clusters. \texttt{nss\_two\_body\_orbit} and \texttt{rvs\_two\_body\_orbit} are also important contributors; their histograms are very similar, and since the two are derived through independent methods (see the Data Model Documentation in the archive), this similarity gives confidence in the results. \texttt{nss\_acceleration\_astro} is another important contributor: these are stars with a non-linear proper motion, which could indicate long-period binaries. \texttt{vari\_long\_period\_variable} and \texttt{vari\_rrlyrae} are not shown, as no such stars were found in our cluster selection.

Once the cluster RV is determined, we checked for each member whether its RV is consistent with the cluster RV, using a $z$-score defined as the RV offset divided by its uncertainty, combined in quadrature with the cluster RV uncertainty. We adopted $|z| > 3$ to flag a significant offset, and could apply this criterion either to the stars not already excluded or after re-including them.

\begin{figure}
        \centering
        \includegraphics[width=\columnwidth]{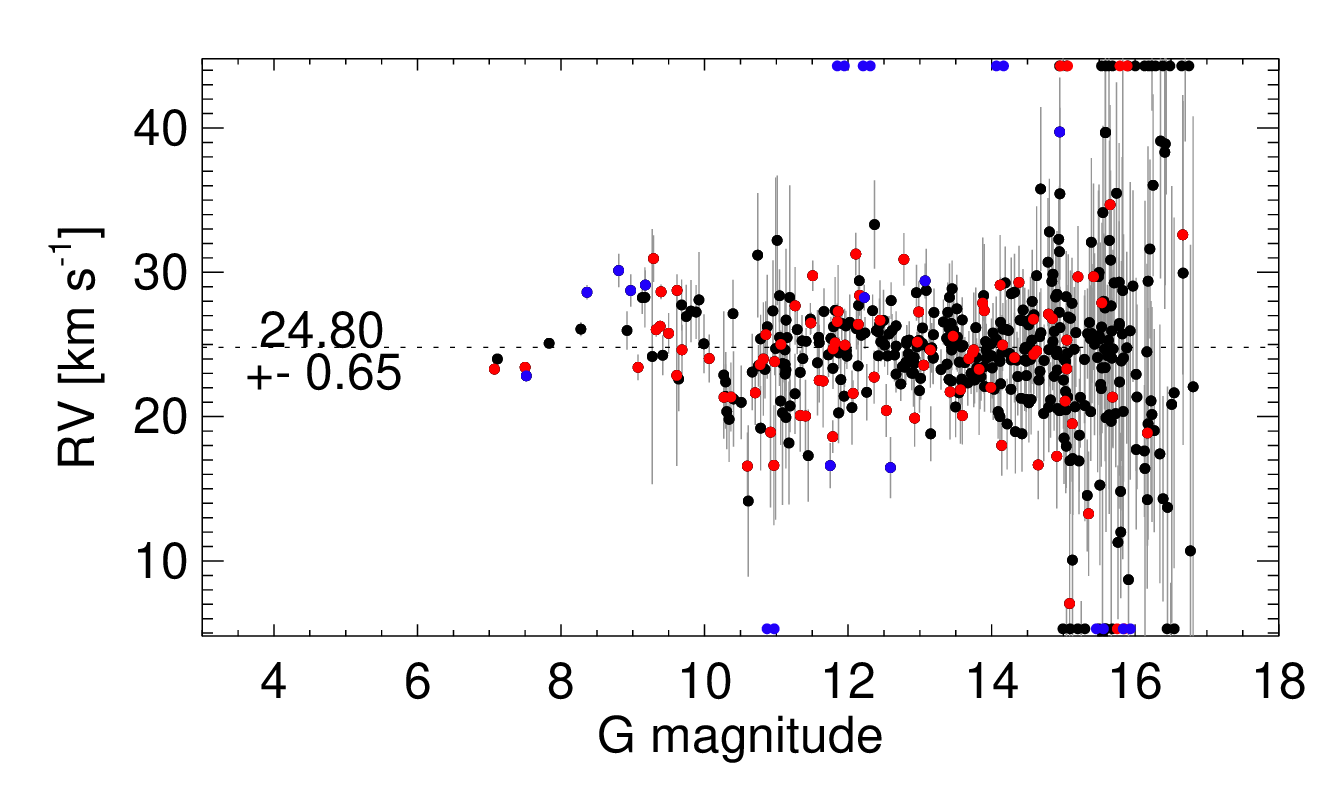}
        \caption{RVs as a function of $G$ magnitude for high-confidence members of the \texttt{NGC\_2287} cluster. The cluster RV is shown with the dashed line, and its value is listed in the figure. The stars' RVs are plotted in black, with their corresponding error bar in grey. Red symbols are stars excluded from the RV cluster determination on the basis of variability/binarity. Blue symbols are stars with an RV significantly different from the cluster RV. Stars with RVs outside the scale have their symbols touching the upper and lower boundaries of the plot.}
        \label{fig:rv_ngc2287}
\end{figure}

\begin{figure}
        \centering
        \includegraphics[width=\columnwidth]{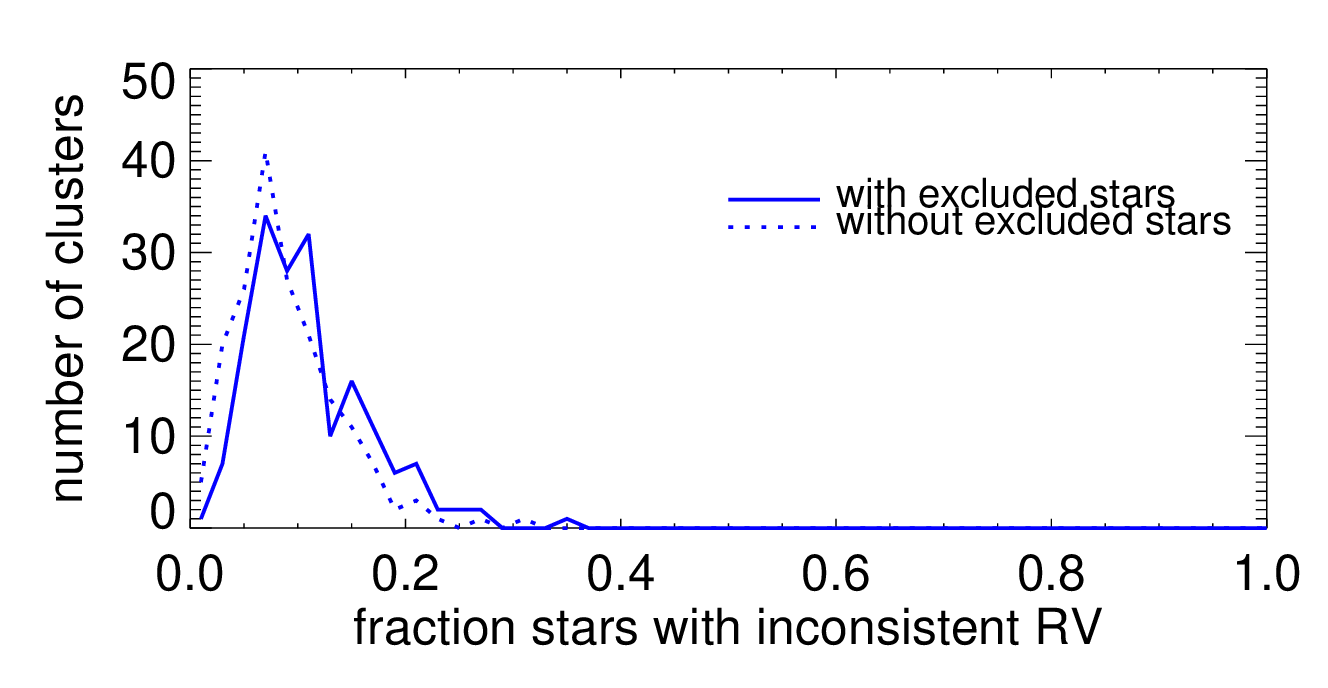}
        \caption{Histogram of the fraction of stars in a given cluster with an RV that is inconsistent with the cluster RV, according to the $|z| > 3$ criterion. We plot the result without the stars excluded on the basis of variability/binarity (dashed line), as well as when we re-include those stars (full line).}
        \label{fig:rv_inconsistent_histogram}
\end{figure}

We applied this procedure to a selection of the clusters from Sect.~\ref{sec:membership}, restricted to those where at least half of the high-confidence members (\texttt{probs\_final\_1} $> 0.5$ and \texttt{is\_removed\_lowess} $\neq$ \texttt{True}) have an RV determination, with a minimum of $50$ members, which leaves $180$ clusters. For each cluster, Table~\ref{table:rv_cluster} lists the RV and its uncertainty, and the number of stars excluded under each criterion. For each star in each cluster, Table~\ref{table:rv_cluster_stars} lists its RV and uncertainty, the exclusion criteria that apply, and its $z$-score. An example cluster is shown in Fig.~\ref{fig:rv_ngc2287}. Figure~\ref{fig:rv_inconsistent_histogram} shows the fraction of stars per cluster with an RV inconsistent with the cluster RV, which peaks around $10\%$; excluding variable/binary stars leads to a small improvement in that fraction.

\subsection{H$\alpha$ variability from epoch spectra}
\label{sec:Halphavariability}

To test the potential of the low resolution epoch spectra, a new product in \textit{Gaia}~DR4 (De Angeli et al., in prep.), we studied the temporal variability of the H$\alpha$ line. H$\alpha$ is a strong line in the spectra of hot stars, and can be observed either in absorption or in emission. While the low resolution of the spectra does not allow for an analysis of the line shapes, changes in the strength of the line are detectable, and a decrease in the H$\alpha$ absorption, or the formation of an emission, can serve as an indicator for stellar activity, such as disc decretion events. For this purpose, we used the low-resolution RP epoch spectra, which cover the H$\alpha$ line, for all stars in the OCs included in this work. Each DR4 RP epoch spectrum consists of 60 flux samples, of which only about three cover the H$\alpha$ line region. Furthermore, the epoch spectra are obtained with different response curves and line-spread functions, which vary across \textit{Gaia}'s focal plane, and with time. The analysis of the H$\alpha$ line therefore has to rely on few data points per epoch spectrum, and the epoch spectra cannot be directly compared with each other (because they have been observed at different times, and may fall on different positions within the focal plane). In the following, we present a simple approach to estimating the strength of the H$\alpha$ absorption or emission, and the detection of changes over the observing period covered by \textit{Gaia} DR4.

\subsubsection{Procedure}
\label{sec:procedure}

The epoch spectra first need to be aligned with respect to each other. We applied the corrections provided by (De Angeli et al., in prep.), depending on field of view (fov), CCD row, and activated gate. These corrections align the epoch spectra with respect to the reference of fov~1, row~4, and no gate activation. This relative alignment is not coinciding with the mean spectra \citep{DR4-DPACP-215}, so we estimated the position of the H$\alpha$ line in pseudo-wavelength (pwl) from a set of known strong H$\alpha$ emitters selected from the recent H$\alpha$ emission catalogue by \citet{Malhotra2026b}. We find the H$\alpha$ line in the epoch spectra to be centred at a pwl of $15.74 \pm 0.05$. This value is slightly smaller than the position resulting from the wavelength calibration of the mean spectra, which is $15.89$ \citep{DR4-DPACP-287}.

We then selected the four data points, i.e. flux measurements and the corresponding pwls, in each epoch spectrum closest to the estimated pwl position of the H$\alpha$ line. If one of the data points was very close to the estimated H$\alpha$ position, we added another point, to avoid a strong asymmetry of the selected points around the H$\alpha$ position. Then a polynomial of degree two is fitted to these data points. We used the ratio $\varrho$ of the coefficient of the quadratic term and the constant term as a measure for the strength of the H$\alpha$ line. The quadratic term is a measure for how much curvature the epoch spectrum has at the position of H$\alpha$, which is then normalised to the constant term as a proxy for the underlying continuum. A positive value of $\varrho$ thus indicates concavity of the epoch spectrum, which might result from an absorption, and a negative value convexity, and thus a possible emission line.

When applying the fit to all epoch spectra, a time series of ratios $\varrho$ is obtained for each star. From these time series, the Stetson variability index is computed \citep{1996PASP..108..851S}. The Stetson variability index requires the error of the individual data points in the time series, which in our case cannot be meaningfully determined from the polynomial fit, as the fit has only one or at most two degrees of freedom. Therefore, we estimated the uncertainty from the scatter of the first $20$ points of the time series, and required a minimum length of the time series of $40$ observations. To find the most H$\alpha$-variable candidates, we then selected stars with a variability index that falls outside the distribution of this index for the bulk of the stars, with an absolute value of the Stetson variability index larger than $0.3$.

The majority of outliers with unusually high variability indexes are caused by poor fits, which might result from charge injections within the epoch spectra, the misidentification or misalignment of individual transits, or blending with nearby sources. We used a basic automatic outlier rejection, which rejects single points in the time series with a strong deviation of more than $10$ times the time series MAD, or two points of the time series if they fall out strongly with respect to the other points and are separated in time by more than $10$ observations. We preferred not to apply stronger automatic filtering and instead inspected all time series with large variability index visually, in order to not accidentally reject a variable H$\alpha$ source.

For sources with an absolute value of the Stetson variability index larger than $0.3$ that are not resulting from obvious outliers in the RP spectra time series, we compared the variability in $\varrho$ with the photometric times series in the $G$, $BP$, and $RP$ band (Evans et al., in prep.). To reduce the number of spurious H$\alpha$ variable sources, only sources with a correlation between $\varrho$ and the photometric light curves are manually selected as H$\alpha$ variable sources in the following.

As an additional test, we computed the same polynomial fit at a position shifted by three pwl units from the position of the H$\alpha$ line towards longer wavelengths, and produced the corresponding time series of the ratio $\varrho$. None of the sources with H$\alpha$ variability showed the same behaviour in the $\varrho$ time series next to the H$\alpha$ line, thus making it unlikely that the observed spectral changes at the position of H$\alpha$ are resulting from a wavelength-dependent change in overall brightness of the sources.

\subsubsection{Sources with H$\alpha$ variability}
\label{sec:variable-sources}

In total, we have identified $89$ sources with variations in the H$\alpha$ absorption or emission line. These sources are flagged in Table~\ref{tab:membership_catalogue}. The observed changes in the H$\alpha$ line differ strongly between the sources. In some cases, a period of increased emission, or decreased absorption, is observed. A decreased absorption might be explained by an additional emission of H$\alpha$ added to the absorption, which cannot be resolved with the low resolving power of the RP instrument. In other cases, trends of decreasing absorption or increasing emission are observed, but the time interval covered by the epoch spectra does not include the beginning or end of this behaviour.

\begin{figure}
        \includegraphics[width=0.5\textwidth]{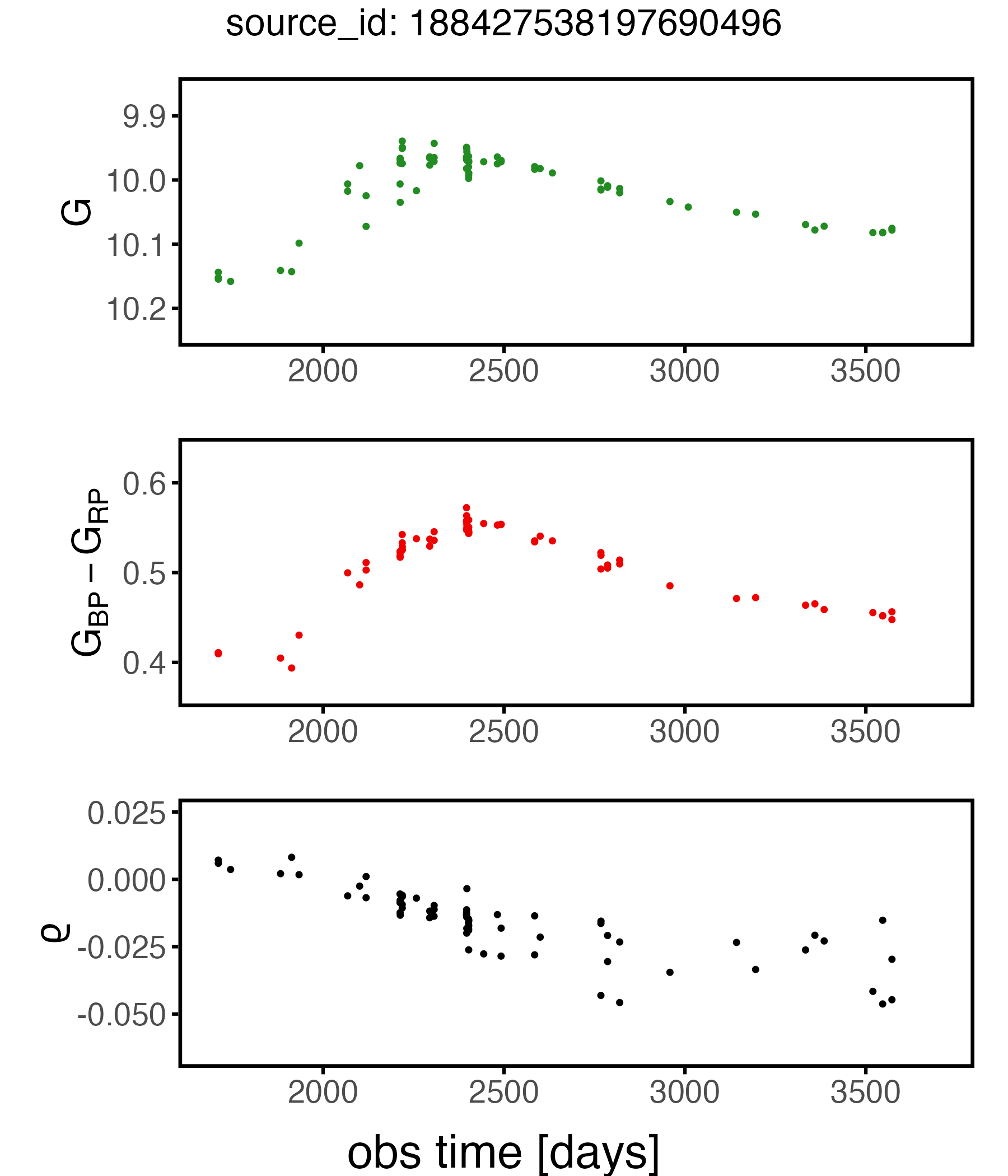}
        \caption{Top to bottom: the $G$-band light curve, the $G_{BP} - G_{RP}$ colour, and the ratio ($\varrho$) characterising the strength of the H$\alpha$ line, for source \textit{Gaia} DR4 \texttt{188427538197690496} in OC CWNU~1145. The observing time is given in Julian days with respect to the reference epoch 2010-01-01, 00:00:00.}
        \label{fig:HalphaVariability}
\end{figure}

Figure~\ref{fig:HalphaVariability} shows one example for a source with a clear time evolution in H$\alpha$, \textit{Gaia} DR4 \texttt{188427538197690496} (HD~277593), a member of the $\sim$10 -- $31$\,Myr young OC \texttt{CWNU\_1145} situated at $d\approx 1$\,kpc \citep{He2022, 2024A&A...686A..42H, 2024AJ....167...12C}. Around $t\sim2000$\,d (with respect to the reference epoch 2010-01-01, 00:00:00, i.e. June 2015), we observe an increase in brightness and a reddening of the star that coincide with a decrease in the initially very weak H$\alpha$ absorption feature, and the formation of an H$\alpha$ emission line.\par
\begin{figure}
        \includegraphics[width=0.5\textwidth]{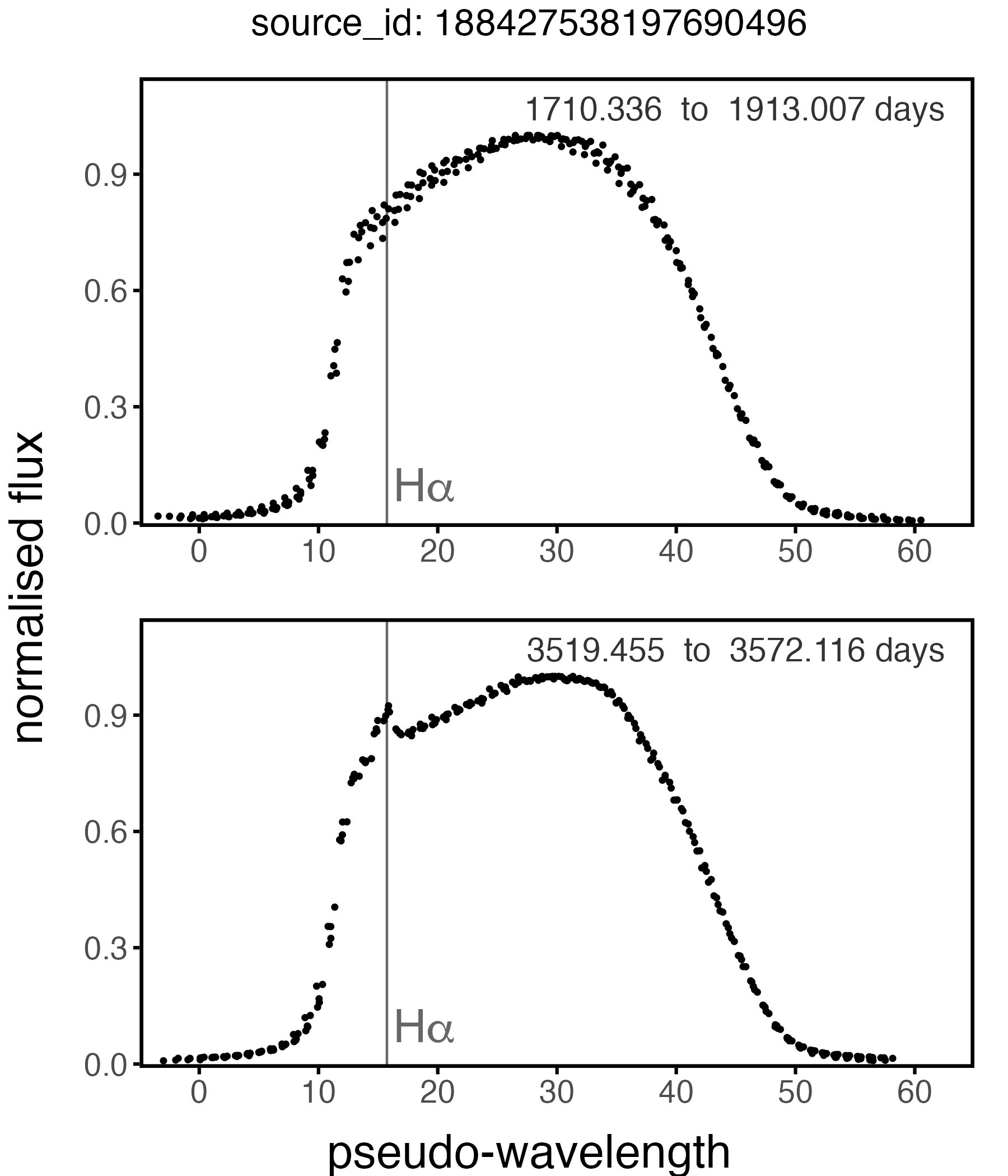}
        \caption{Top: First five RP observations of source \textit{Gaia} DR4 \texttt{188427538197690496} in CWNU~1145. Bottom: Last five RP observations of the same source. The position of the H$\alpha$ line is indicated by the vertical line. The flux has been normalised to the highest flux in each individual epoch spectrum.}
        \label{fig:HalphaVariability2}
\end{figure}

Figure~\ref{fig:HalphaVariability2} illustrates the change in the epoch spectra of this source. The top panel of this figure shows the first five RP epoch spectra, obtained before the increase in brightness. The bottom panel shows the last five RP epoch spectra. Before the increase in brightness, no emission line is present, while at the end of the observed time window a clear H$\alpha$ emission line is present.\par
The star \textit{Gaia} DR4 \texttt{188427538197690496} has been classified as an eruptive variable of Gamma Cassiopeiae type using \textit{Gaia}~DR4 photometry (Eyer et al., in prep.; Chornay et al., in prep.), and it is included as a Be star candidate in the H$\alpha$ emitter catalogue of \citet{Malhotra2026b}, based on \textit{Gaia} DR3 BP/RP mean spectra.  We tentatively interpret the detected outburst as a Be star disc decretion event, since the H$\alpha$ feature is mostly produced in the self-ejected gas disc, while the total luminosity is dominated by the light from the central star \citep[e.g.][]{Rivinius2026}.

\section{Globular clusters}
\label{sec:GC}

Although the main focus of this work is on OCs, it is worth exploring also some of the improvements in {\it Gaia} DR4 compared to DR3 in the case of GCs. The membership selection for GCs was prepared using the same method employed for OCs and described in Sect.~\ref{sec:membership}. We relied on the list of known GCs by \citet{Vasiliev2021} as a starting point, and computed astrometric membership probabilities for almost two million stars in $131$ GCs. In the following, we consider as members all stars with probability higher than $70\%$, which results in almost $400\,000$ stars. Our selection is built for demonstration purposes and is more restrictive than the membership analysis by, for example, \citet{Vasiliev2021} or \citet{2024A&A...686A..42H}. These are based on \textit{Gaia} DR3, employ different algorithms, and contain, in general, more members per cluster and more clusters in total. 

\begin{figure*}[t!]
        \includegraphics[width=\textwidth]{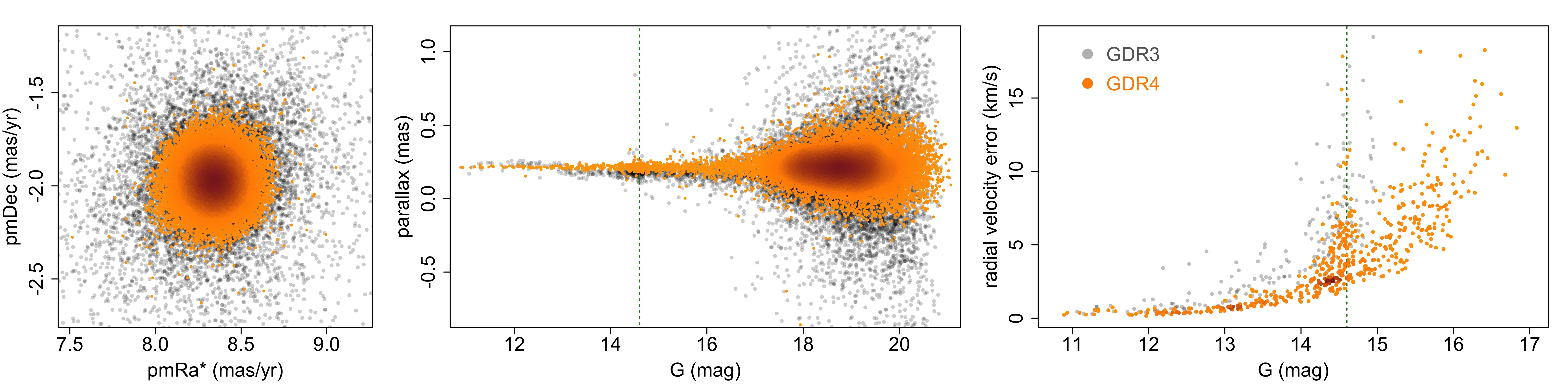}
        \caption{Example of the improvements of \textit{Gaia} DR4 compared to DR3 for the GC \texttt{NGC\_3201}. In each panel, \textit{Gaia} DR3 results are plotted in the background as grey points and \textit{Gaia} DR4 ones in orange, for the same member stars (probability $> 0.7$). The vertical green line marks the approximate $G$ magnitude of the horizontal branch, where stars are hotter and the RV errors are larger.} 
        \label{fig:gc}
\end{figure*}

\begin{figure}
        \includegraphics[width=\columnwidth]{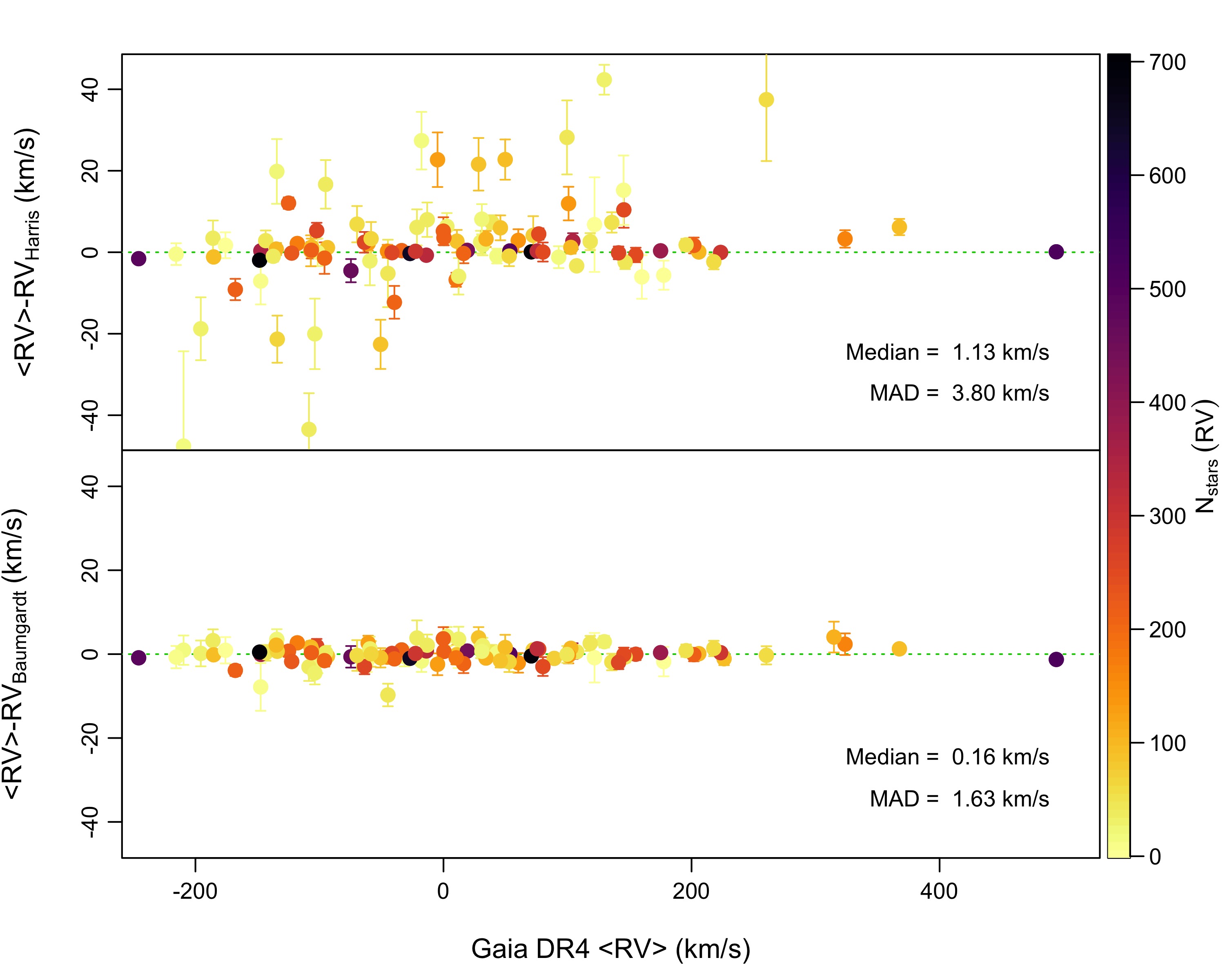}
        \caption{Comparison of the \textit{Gaia} DR4 mean RV for GCs with literature values from \citet[][2010 update]{1996AJ....112.1487H} (top) and \citet[][fourth revision]{2018MNRAS.478.1520B} (bottom). Clusters are coloured based on the number of stars in \textit{Gaia} DR4 used to compute the mean velocity.} 
        \label{fig:rv_gc}
\end{figure}

We show in Fig.~\ref{fig:gc} a visual comparison of the astrometry and RVs from \textit{Gaia} DR3 and \textit{Gaia} DR4, in the case of \texttt{NGC\_3201}. As expected, a striking reduction of the spread in proper motions and parallaxes is observed in \textit{Gaia} DR4 \citep{DR4-DPACP-208}. Not only is the precision improved, but also the self-consistency, as can be observed, for example, in the parallax of the bright stars ($G \lesssim 15$ mag, middle panel), which in DR3 showed some inconsistency as a function of $G$. Another impressive improvement is in the RVs, which reach almost two magnitudes fainter ($G \lesssim 17$ mag) in \textit{Gaia} DR4 when compared to DR3 ($G \lesssim 15$\,mag). The number of members with RV information is more than doubled ($6069$ vs $16812$). Additionally, the errors on the RVs themselves are significantly smaller at any given magnitude, as shown in the rightmost panel of Fig.~\ref{fig:gc} \citep[see also][]{DR4-DPACP-249}. A comparison with the largest database of measured RVs for GCs from archival spectra \citep[][fourth revision]{2018MNRAS.478.1520B}\footnote{\url{https://people.smp.uq.edu.au/HolgerBaumgardt/globular/}}, shows a star-by-star agreement with a median difference of $0.12$\,km\,s$^{-1}$, albeit with a large spread of more than $10$\,km\,s$^{-1}$ if faint stars are included. The comparison of mean cluster RVs with literature catalogues is shown in Fig.~\ref{fig:rv_gc}. The agreement is excellent: $1.13 \pm 3.80$\,km\,s$^{-1}$ in the case of the \citet{1996AJ....112.1487H} database and $0.16 \pm 1.63$\,km\,s$^{-1}$ in the case of the \citet{2018MNRAS.478.1520B} collection. The photometric calibration was also improved in \textit{Gaia} DR4, resulting in colour-dependent changes for GC members of $\simeq 0.02$\,mag on average in $G$ and $G_{BP}$ and $\simeq 0.09$\,mag in $G_{BP}$ (Evans et al., in prep.). However, for these distant stars, there does not appear to be any perceptible improvement in the photometric precision as judged by the tightness of sequences in the CMD, if not for the faintest stars.

\begin{figure}
        \includegraphics[width=\columnwidth]{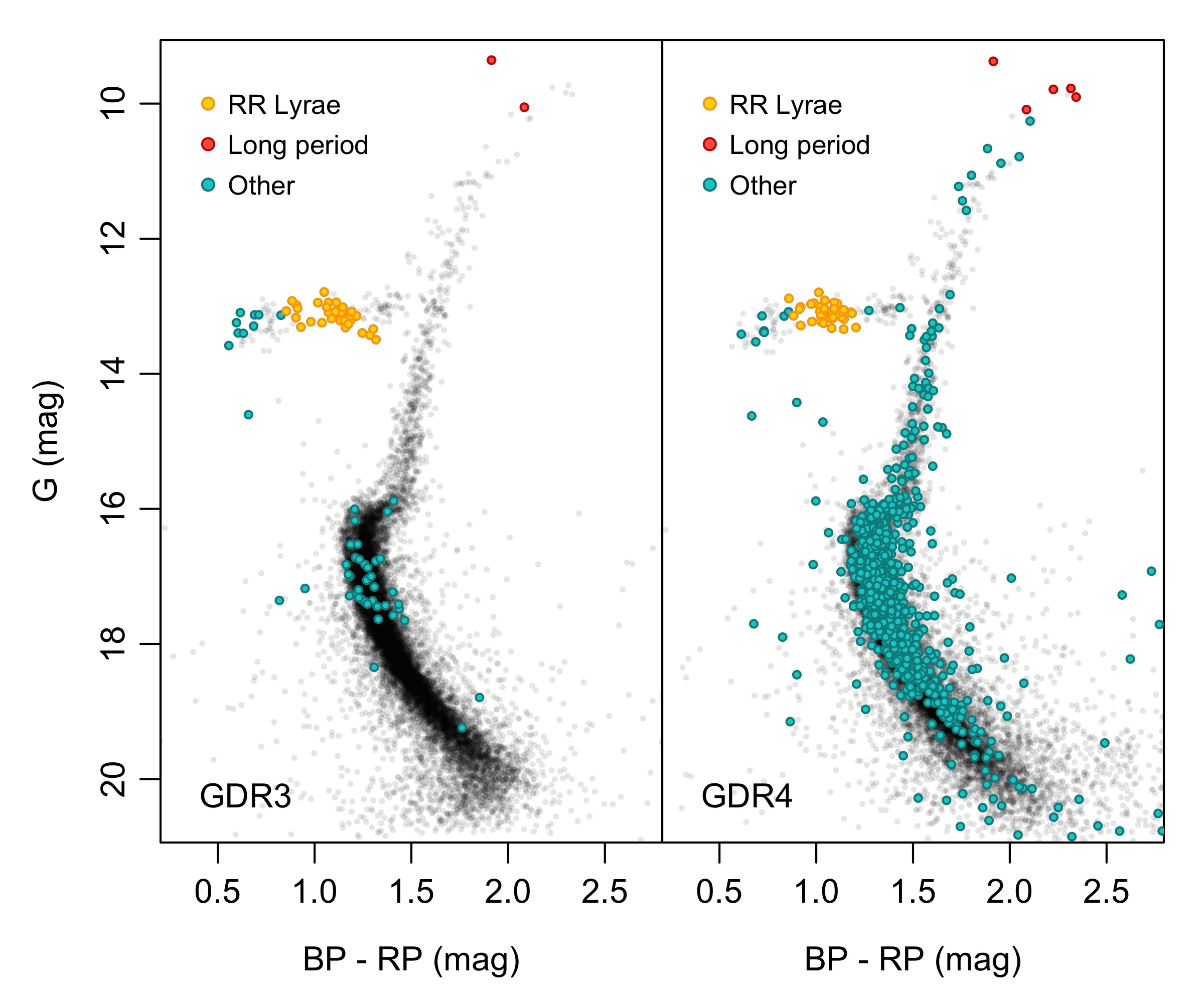}
        \caption{Comparison of the variable stars (cyan symbols) identified in \textit{Gaia} DR3 (left) and in \textit{Gaia} DR4 (right), in the case of \texttt{NGC\_6121} (\texttt{M\_4}). For details on the variable stars identification, see Sect.~\ref{sec:GC}.} 
        \label{fig:cmd_gc}
\end{figure}

Concerning variable stars, there is a substantial increase in the amount and quality of information available in \textit{Gaia} DR4 (Chornay et al., in prep.). To select these stars, we started by keeping all stars with \mbox{$\texttt{ipd\_frac\_multi\_peak} \leq 10$}, to remove blends. We further selected all stars with \mbox{$\texttt{phot\_variable\_flag} = \texttt{VARIABLE}$} in the \texttt{gaia\_source} table. We did not additionally filter on \texttt{RUWE} to avoid penalising on binary stars: the \texttt{RUWE} thresholds used to flag binarity in \textit{Gaia} DR2 and DR3 are calibrated to those releases \citep{2024A&A...688A...1C}, and an equivalent for DR4 will depend on its own observation timeline and has not yet been characterised. For \textit{Gaia} DR3, we obtained the classification using the \texttt{vari\_summary} table, while for DR4 we used the \texttt{phot\_variable\_best\_class} field. We found almost $3\,000$ confirmed variable stars in our GC members' list in DR3 and almost $70\,000$ in DR4. Among these, about $50\,000$ are not classified, more than $10\,000$ are short-timescale pulsators, $3\,000$ are long-period variables, about $1\,700$ are RR\,Lyrae, and the rest are various other types. Figure~\ref{fig:cmd_gc} compares the DR3 and DR4 variable star census for the case of \texttt{NGC\_6121} (or \texttt{M\_4}), where $91$ member stars were classified as variable in DR3 and more than $1\,000$ in DR4. We can also observe how the average magnitudes of RR\,Lyrae appear more consistent in DR4 than in DR3.

An additional DR4 improvement is the integration of the crowded-field detailed analysis pipeline results \citep{DR4-DPACP-204}. Nine fields were observed with full SkyMapper 2D imaging and analysed with a dedicated pipeline that takes full advantage of these 2D images \citep{2023A&A...680A..35G}. These observations were targeted at selected crowded fields, which suffer the most from the adopted observing strategy and technical design of {\it Gaia}, including five GCs (namely, $\omega$\,Cen, 47\,Tuc, M\,4, M\,22, and NGC\,4372). Besides the crowded-field pipeline, the source-environment-analysis pipeline (SEAPipe) and the four NSS pipelines also contribute astrometric solutions to \texttt{gaia\_source} in addition to AGIS, and the resulting improvements are presented in \citet{DR4-DPACP-215}.

\begin{figure}
        \includegraphics[width=\columnwidth]{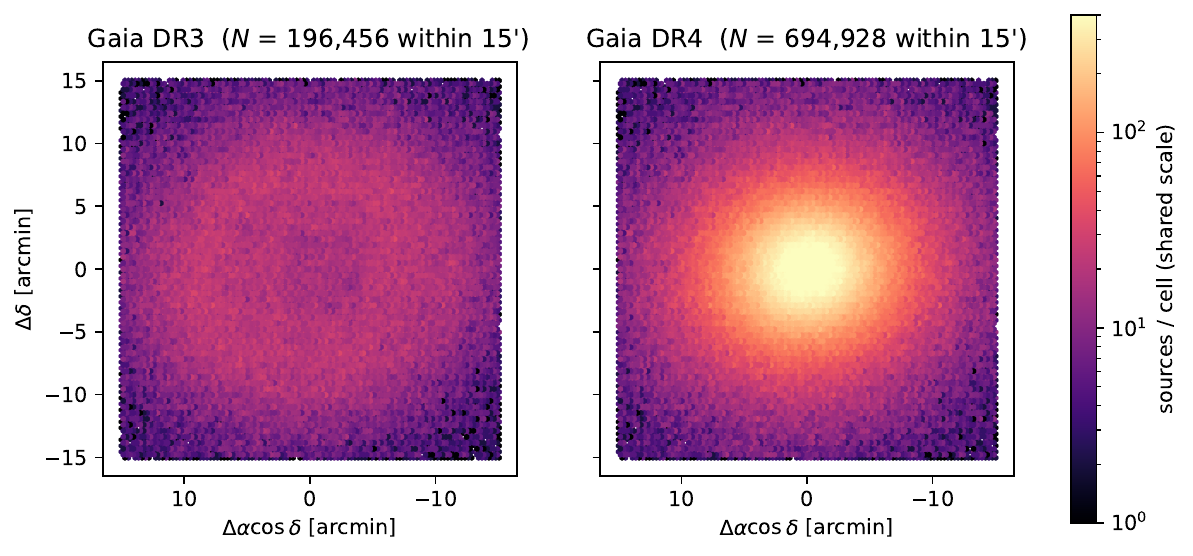}
        \caption{Comparison of the number density of stars in the core of $\omega$\,Cen in DR3 (left) and DR4 (right).}
        \label{fig:map_omega}
\end{figure}

\begin{figure}
        \includegraphics[width=\columnwidth]{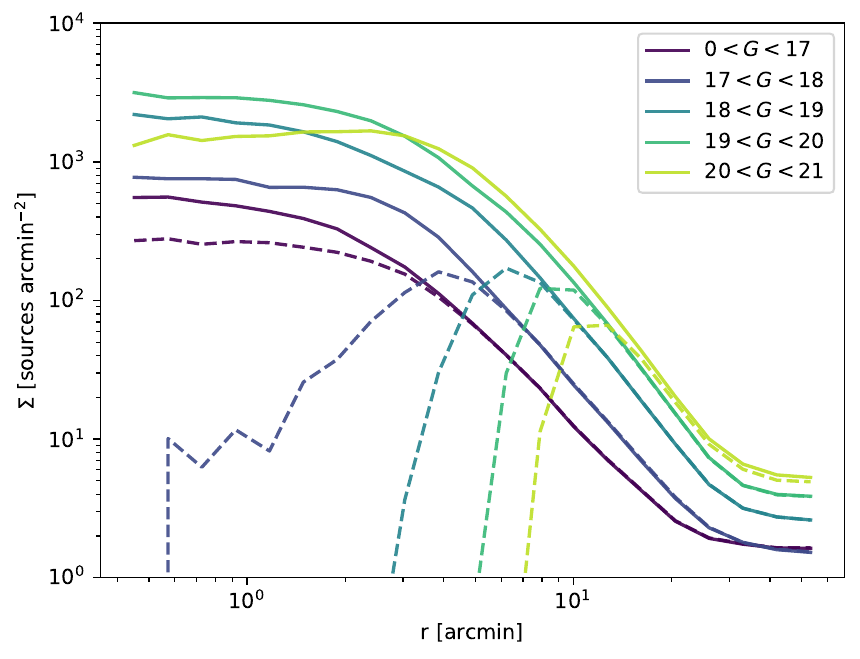}
        \caption{Comparison of the density of sources in $\omega$\,Cen, as a function of radius, in DR3 (dashed lines) and DR4 (solid lines), in different magnitude bins, as labelled.}
        \label{fig:rad_omega}
\end{figure}

A deep analysis of the completeness of the {\it Gaia} catalogue in the fields surrounding these $5$ GCs is beyond the scope of the present paper. However, we report here the density of sources, contrasting DR3 and DR4 to illustrate how the situation changes when including the additional sources. We selected all stars in one square degree around the clusters' centres, irrespective of membership probability. We first observe that the total number of sources we obtain in $\omega$\,Cen in DR4 is more than twice that in DR3 (921\,767 vs 401\,659 sources). A visual comparison of the sky density of sources in DR3 and DR4 is presented in Fig.~\ref{fig:map_omega} for the case of $\omega$\,Cen, where it appears very clear that the majority of the recovered sources lie in the centre of the cluster. Figure~\ref{fig:rad_omega} shows the corresponding radial density profile in different magnitude bins, where the incompleteness of DR3 with respect to DR4 increases for fainter sources. This is particularly relevant for $\omega$\,Cen since its main sequence starts precisely at $G \sim 17.5$, and DR3 recovers essentially no sources fainter than that within the inner few arcminutes. We refer the reader to \citet{DR4-DPACP-215} for details on the different astrometric solutions contributing to these fields. The corresponding figures for the other four clusters are shown in Appendix~\ref{app:crowd}.

In conclusion, the \textit{Gaia} DR4 data for GCs constitute a substantial improvement in quantity and quality of the released parameters over what was available in DR3. This is especially striking considering the quality of astrometry, the number and quality of RV measurements, and the variable stars. Additionally, time series are now available in \textit{Gaia} DR4 as well as dedicated crowded-field observations \citep{DR4-DPACP-204}, which will surely enable many more scientific investigations and discovery opportunities. 

\section{Summary and conclusions} 
\label{sec:conclusions}

We have used star clusters as a benchmark population to showcase \textit{Gaia} DR4 across a deliberately wide range of applications, from cluster detection and membership determination to internal and population kinematics, chemistry, stellar ages, WD populations, time-domain spectroscopy, and GC characterisation.

A search of the Galactic anti-centre using \textit{Gaia} DR4 astrometry (see Sect.~\ref{sec:discoveries}) identified $50$ OC candidates missed by the DR3-based census of \citet{2024A&A...686A..42H}. Proper motions and parallaxes of the member stars are, on average, $3$ and $2.5$ times more concentrated than in DR3 for the same sources, which is what makes these overdensities detectable. The age and distance distribution of these OCs is qualitatively consistent with the old-cluster excess predicted by \citet{2025A&A...699A.273H} near $R_{\mathrm{GC}}\sim13$\,kpc, although the detectability decrease above $\log t = 9$ persists despite the astrometric gains. Given the sparse memberships involved, these trends should be read as indicative rather than as a quantitative test of completeness.

We redetermined memberships for $3\,336$ known OCs, $131$ GCs, and the $50$ new (re-)detections of OCs (Sect.~\ref{sec:membership}). We used a two-phase refinement of \texttt{pyUPMASK} with a LOWESS-based photometric cleaning step. The result is a homogeneous membership catalogue that was used in every subsequent analysis in this study. We extensively tested the method and the memberships lists. The reported caveats and limitations should be kept in mind; for example, the photometric cleaning can misclassify genuine members in the most crowded clusters (Sect.~\ref{sec:caveats}).

We compared internal velocity-field reconstructions from DR3 and DR4 memberships and astrometry in Sect.~\ref{sec:internalKinematics}, and show the results for two example clusters. The rotation in \texttt{NGC\_7654} and the expansion in \texttt{NGC\_6811}, only tentatively suggested by DR3, are unambiguous in DR4. In addition to describing the improvements purely due to the new DR4, we tested the contribution of the new memberships to the improved kinematic patterns and show how both signals weaken substantially or disappear with DR3-based memberships. Therefore, both the astrometric precision gain and the improved memberships contribute, extending internal kinematics studies to a wider range of OCs. 

The population-level kinematics and chemistry of $3\,650$ OCs with full 6D phase-space information reveal, to our knowledge for the first time using OCs rather than field stars, the sign-alternating $V_R$ pattern across the $V_\phi$-$R$ ridges (see Sect.~\ref{sec:OCkinematics}). This is presumably enabled by the substantial increase in RV coverage in \textit{Gaia} DR4. The radial metallicity gradient traced by GSP-Spec [M/H] for $2\,199$ clusters shows markedly lower intrinsic scatter than earlier DR3-based studies, at a substantially larger sample size. We did not model its shape or break here. However, this is a question this sample's size and precision now make tractable. 

We applied a new Bayesian isochrone-fitting method to derive ages, distances, extinctions, and metallicities for the new OCs and for those found to host WDs (see Sect.~\ref{sec:ages}). The method exploits \textit{Gaia} DR4's multi-band photometry, with the WD-hosting sample additionally benefiting from the large GSP-Spec membership samples to build reliable metallicity priors. Isochrone ages agree with independent ages from the WDs' cooling sequences within $3\sigma$ for the large majority of OCs. The resulting sample of WD hosted by OCs remains modest, and its fuller characterisation is left to future work.

Section~\ref{sec:stellarvariability} shows how to include the information on stellar variability and binarity for two specific applications. Section~\ref{sec:RVvariability} demonstrates how a dedicated cleaning step uses \textit{Gaia} DR4's expanded variability and binarity tables to isolate constant-RV members, typically removing $10\%$ or fewer of stars per cluster. This results in a modest but measurable improvement in RV consistency and illustrates how the same DR4 tables that enable dedicated variability and multiplicity studies also refine the cluster parameters derived from them. Section~\ref{sec:Halphavariability} showcases the use of the \textit{Gaia} DR4 BP/RP epoch spectra for line variability studies. With a simple search of OC sources with high Stetson variability indices computed for the H$\alpha$ line, we find many clear candidates of stars with variable H$\alpha$ emitters, especially in very young OCs. We expect future systematic searches of reprocessed BP/RP epoch spectra to enable, for the first time, large-scale statistical studies of line variability among different stellar populations.

Section~\ref{sec:GC} shows the sharpest quantitative contrast in this paper. For \texttt{NGC\_3201}, \textit{Gaia} DR4 astrometry is markedly more precise and self-consistent than DR3. Radial velocities reach almost two magnitudes fainter, with members with a measured RV more than doubling, in good agreement with independent literature RV catalogues. Across our full sample of $131$ GCs, confirmed variable stars increase from about $3\,000$ in DR3 to nearly $70\,000$ in DR4, i.e. by more than an order of magnitude. A GC multiplicity analysis that uses the new NSS tables is the next natural application of the data explored here.

Together, these results show the gains delivered by \textit{Gaia} DR4 in astrometric precision, RV depth, spectroscopic characterisation, and genuinely new time-domain products. They follow directly from the near doubling of the observing baseline over \textit{Gaia} DR3 and should extend broadly across OC and GC science.

\begin{acknowledgements} 
 This work presents results from the European Space Agency (ESA) space mission {\it Gaia}. {\it Gaia} data are being processed by the {\it Gaia} Data Processing and Analysis Consortium (DPAC). Funding for the DPAC is provided by national institutions, in particular the institutions participating in the {\it Gaia} Multilateral Agreement (MLA). The {\it Gaia} mission website is \url{https://www.cosmos.esa.int/gaia}. The {\it Gaia} archive website is \url{https://archives.esac.esa.int/gaia}. The detailed list of acknowledgements for the {\it Gaia} mission and data processing can be found in \citet{DR4-DPACP-297} and at \url{https://gea.esac.esa.int/archive/documentation/GDR4/Miscellaneous/sec_acknowl}. Instructions for how to acknowledge the use of {\it Gaia} data are given at \url{https://www.cosmos.esa.int/web/gaia-users/credits}.
 This research was partially funded by the Horizon Europe HORIZON-CL4-2023-SPACE-01-71 SPACIOUS project funded under Grant Agreement no. 101135205. 
 This work was partially funded by the Spanish MICIN/AEI/10.13039/501100011033 and by the "ERDF A way of making Europe" funds by the European Union through grants PID2021-122842OB-C21 and PID2024-157964OB-C21, and the Institute of Cosmos Sciences University of Barcelona (ICCUB, Unidad de Excelencia ’Mar\'{\i}a de Maeztu’) through grant CEX2024-001451-M. 
 FA acknowledges financial support from MCIN/AEI/10.13039/501100011033 and European Union NextGenerationEU/PRTR through grant RYC2021-031638-I. 
 DA acknowledges financial support from UI/BD/154465/2022 for CENTRA. 
 DA, SM and AM acknowledge financial support by the Portuguese Fundação para a Ciência e a Tecnologia (FCT) through the Strategic Programme from UID/50007/2023 and LA/P/0016/2020 for LIP. 
 EP acknowledges support by the ERC through grant ERC-2022-AdG, {\it "StarDance: the non-canonical evolution of stars in clusters"} (GA 101093572, PI E.~Pancino).
\end{acknowledgements}

\bibliographystyle{aa}
\bibliography{references.bib}

\onecolumn
\begin{appendix}

\section{Tables for the cluster members and mean values} 
\label{app:figures}

\begin{table*}[ht!]
  \caption{Cluster membership catalogue, described in Sect.~\ref{sec:membership} (extract).}
  \label{tab:membership_catalogue}
  \centering
  \begin{tabular}{@{}llrrrrrrrc@{}}
  \toprule\toprule
  \multicolumn{1}{c}{\texttt{source\_id}} &
  \multicolumn{1}{c}{cluster} &
  \multicolumn{1}{c}{RA} &
  \multicolumn{1}{c}{Dec} &
  \multicolumn{1}{c}{$\varpi$} &
  \multicolumn{1}{c}{$\mu_{\alpha *}$} &
  \multicolumn{1}{c}{$\mu_\delta$} &
  \multicolumn{1}{c}{prob$_0$} &
  \multicolumn{1}{c}{prob$_1$} &
  \multicolumn{1}{c}{LOWESS} \\
  \multicolumn{1}{c}{(1)} &
  \multicolumn{1}{c}{(2)} &
  \multicolumn{1}{c}{(3)} &
  \multicolumn{1}{c}{(4)} &
  \multicolumn{1}{c}{(5)} &
  \multicolumn{1}{c}{(6)} &
  \multicolumn{1}{c}{(7)} &
  \multicolumn{1}{c}{(8)} &
  \multicolumn{1}{c}{(9)} &
  \multicolumn{1}{c}{(10)} \\
  \midrule
  5338318897825980672 & IC\_2602    & 163.96856 & -60.25978 & 6.38736 & -18.68013 &  7.19274 & 0.80 & 0.12 & False \\
  5338029348326037248 & IC\_2602    & 164.20136 & -60.59916 & 6.13550 & -17.61064 &  6.79036 & 0.52 & 0.00 & False \\
  5241001089277942656 & IC\_2602    & 166.21149 & -62.78112 & 6.63986 & -19.85727 &  8.52127 & 1.00 & 0.52 & True  \\
  \multicolumn{10}{c}{\dots} \\
  153453550785049984  & Melotte\_25 &  72.82897 &  25.94225 & 20.86808 &  85.72750 & -57.63503 & 0.68 & 0.64 & False \\
  3305860933598991104 & Melotte\_25 &  67.81554 &  10.70333 & 21.82532 & 104.90765 &  -9.91268 & 1.00 & 1.00 & True  \\
  \bottomrule
  \end{tabular}
  \tablefoot{
  Column (1): \textit{Gaia} DR4 \texttt{source\_id};
  Col. (2): cluster identifier;
  Cols. (3) and (4): right ascension and declination in degrees;
  Col. (5): parallax $\varpi$ in mas;
  Cols. (6) and (7): proper motions in mas\,yr$^{-1}$;
  Col. (8): phase~0 membership probability, \texttt{probs\_final\_0};
  Col. (9): phase~1 membership probability, \texttt{probs\_final\_1};
  Col. (10): flag indicating whether the source was rejected by the CCD LOWESS filtering procedure.

  The complete table additionally includes the astrometric measurements, their uncertainties and correlations, the  source of the astrometric
  measurements, and the available photometric quantities. \\
  The full table is available at the CDS.
  }
\end{table*}

\begin{table*}[ht!]
  \caption{Mean astrometric and RV parameters of the clusters, described in Sect.~\ref{sec:cluster_params} (extract).}
  \label{tab:mean_cluster_params}
  \centering
  \begin{tabular}{@{}lrrrrrrrrrr@{}}
  \toprule\toprule
  \multicolumn{1}{c}{cluster} &
  \multicolumn{1}{c}{RA$_{\rm med}$} &
  \multicolumn{1}{c}{Dec$_{\rm med}$} &
  \multicolumn{1}{c}{$\varpi$} &
  \multicolumn{1}{c}{$\sigma_{\varpi}$} &
  \multicolumn{1}{c}{$\mu_{\alpha *}$} &
  \multicolumn{1}{c}{$\sigma_{\mu_{\alpha *}}$} &
  \multicolumn{1}{c}{$\mu_\delta$} &
  \multicolumn{1}{c}{$\sigma_{\mu_\delta}$} &
  \multicolumn{1}{c}{RV$_{\rm KDE}$} &
  \multicolumn{1}{c}{$\sigma_{\rm RV}$} \\
  \multicolumn{1}{c}{(1)} &
  \multicolumn{1}{c}{(2)} &
  \multicolumn{1}{c}{(3)} &
  \multicolumn{1}{c}{(4)} &
  \multicolumn{1}{c}{(5)} &
  \multicolumn{1}{c}{(6)} &
  \multicolumn{1}{c}{(7)} &
  \multicolumn{1}{c}{(8)} &
  \multicolumn{1}{c}{(9)} &
  \multicolumn{1}{c}{(10)} &
  \multicolumn{1}{c}{(11)} \\
  \midrule
  ASCC\_101        & 288.35781 &  36.36012 & 2.54745 & 0.10298 &  1.01070 & 0.21841 &  1.21536 & 0.28476 & -18.99 &  1.90  \\
  ASCC\_105        & 295.47208 &  27.37891 & 1.81711 & 0.09481 &  1.39718 & 0.14179 & -1.61800 & 0.15964 & -13.95 &  1.58  \\
  \multicolumn{11}{c}{\dots} \\
  vdBergh\_83       & 100.01598 & -27.18596 & 1.11618 & 0.08925 & -2.83205 & 0.11176 &  3.32331 & 0.13068 &  37.27 &  6.52  \\
  vdBergh\_92       & 106.04495 & -11.49041 & 0.90003 & 0.11986 & -4.43417 & 0.17040 &  1.63251 & 0.14166 &  28.40 & 26.67  \\
  \bottomrule
  \end{tabular}
  \tablefoot{
  Column (1): cluster identifier;
  Cols. (2) and (3): median right ascension and declination of the adopted members, in degrees;
  Col. (4): cluster parallax in mas;
  Col. (5): standard deviation of the member-star parallaxes after the astrometric selection and clipping, in mas;
  Cols. (6) and (8): cluster proper motions $\mu_{\alpha *}$ and $\mu_\delta$ in mas\,yr$^{-1}$;
  Cols. (7) and (9): standard deviations of the member-star proper motions in mas\,yr$^{-1}$;
  Col. (10): cluster RV estimated from the KDE-based procedure, in km\,s$^{-1}$;
  Col. (11): standard deviation of the RV sample after clipping, in km\,s$^{-1}$. The complete table also includes the formal uncertainties of the mean parallax and
  mean proper motions, as well as the uncertainty of the KDE-based RV. \\ 
  The full table is available at the CDS.
  }
\end{table*}

\begin{table*}[ht!]
  \caption{Median metallicity from GSP-Spec for the clusters in Sect.~\ref{subsec:metallicity-gradient} (extract).}
  \label{tab:median_cluster_metallicity}
  \centering
  \begin{tabular}{@{}lrrrr@{}}
  \toprule\toprule
  \multicolumn{1}{c}{cluster} &
  \multicolumn{1}{c}{$[M/H]_{\text{Ngood}}$} &
  \multicolumn{1}{c}{$[M/H]_{\text{Nout}}$} &
  \multicolumn{1}{c}{$[M/H]_{\text{median}}$} &
  \multicolumn{1}{c}{$[M/H]_{\text{MAD}}$} \\
  \multicolumn{1}{c}{(1)} &
  \multicolumn{1}{c}{(2)} &
  \multicolumn{1}{c}{(3)} &
  \multicolumn{1}{c}{(4)} &
  \multicolumn{1}{c}{(5)} \\
  \midrule
  ADS\_16795       & 4  &  0 & -0.157 & 0.366  \\
  ASCC\_100         & 8  &  0 & -0.082 & 0.114  \\
  ASCC\_101        & 23 &  0 & -0.098 & 0.146  \\
  ASCC\_104        & 6  &  0 & -0.116 & 0.203  \\
  ASCC\_105        & 7  &  0 & 0.134  & 0.155  \\
  \multicolumn{5}{c}{\dots} \\
  \bottomrule
  \end{tabular}
  \tablefoot{
  Column (1): cluster identifier;
  Col. (2): number of member stars retained after metallicity filtering and sigma clipping for the $[M/H]$ median;
  Col. (3): number of member stars rejected by sigma clipping for the $[M/H]$ median;
  Col. (4): median of calibrated $[M/H]$ from GSP-Spec, using high-quality values and an iterative sigma clipping;
  Col. (5): MAD of the high-quality, sigma-clipped metallicities used for the $[M/H]$ median. \\
  This table is released as part of Table~\ref{tab:mean_cluster_params}. \\
  The full table is available at the CDS.
  }
\end{table*}

\begin{table*}[ht!]
  \caption{Results of our Bayesian isochrone fits for the fundamental OC parameters log age, $A_V$, distance modulus $\mu$, and metallicity [M/H] for the clusters with WDs. }
  \label{tab:cluster_ages}
  \centering
  \begin{tabular}{@{}lrrrrr@{}}
  \toprule\toprule
  \multicolumn{1}{c}{cluster} &
  \multicolumn{1}{c}{$\log age$} &
  \multicolumn{1}{c}{$A_V$} &
  \multicolumn{1}{c}{$\mu$} &
  \multicolumn{1}{c}{$[M/H]_{\text{post}}$} &
  \multicolumn{1}{c}{$[M/H]_{\text{RVS}}$} \\
  \multicolumn{1}{c}{(1)} &
  \multicolumn{1}{c}{(2)} &
  \multicolumn{1}{c}{(3)} &
  \multicolumn{1}{c}{(4)} &
  \multicolumn{1}{c}{(5)} &
  \multicolumn{1}{c}{(6)} \\
  \midrule
  ASCC\_58      & $7.67_{-0.05}^{+0.04}$ & $0.51_{-0.13}^{+0.12}$ & $8.43_{-0.05}^{+0.05}$  & $-0.07_{-0.05}^{+0.05}$ & $-0.10 \pm 0.05$ \\
  Alessi\_62    & $8.82_{-0.15}^{+0.09}$ & $0.95_{-0.13}^{+0.13}$ & $8.97_{-0.07}^{+0.07}$  & $0.04_{-0.06}^{+0.05}$  & $0.00 \pm 0.05$  \\
  BH\_99        & $7.64_{-0.03}^{+0.02}$ & $0.40_{-0.07}^{+0.06}$ & $8.32_{-0.04}^{+0.04}$  & $0.03_{-0.04}^{+0.02}$  & $-0.04 \pm 0.05$ \\
  IC\_2602      & $7.69_{-0.08}^{+0.10}$ & $0.21_{-0.08}^{+0.07}$ & $5.92_{-0.06}^{+0.03}$  & $-0.05_{-0.06}^{+0.02}$ & $-0.14 \pm 0.05$ \\
  IC\_4756      & $9.02_{-0.04}^{+0.04}$ & $0.54_{-0.05}^{+0.07}$ & $8.32_{-0.07}^{+0.04}$  & $-0.06_{-0.04}^{+0.04}$ & $-0.13 \pm 0.05$ \\
  Melotte\_111  & $8.61_{-0.27}^{+0.27}$ & $0.34_{-0.18}^{+0.18}$ & $4.67_{-0.07}^{+0.06}$  & $-0.18_{-0.05}^{+0.05}$ & $-0.19 \pm 0.05$ \\
  Melotte\_22   & $8.08_{-0.01}^{+0.00}$ & $0.32_{-0.01}^{+0.01}$ & $5.81_{-0.00}^{+0.01}$  & $0.07_{-0.00}^{+0.00}$  & $-0.01 \pm 0.05$ \\
  Melotte\_25   & $8.92_{-0.09}^{+0.07}$ & $0.17_{-0.08}^{+0.10}$ & $3.29_{-0.09}^{+0.07}$  & $0.02_{-0.04}^{+0.04}$  & $0.01 \pm 0.05$  \\
  NGC\_1039     & $7.93_{-0.02}^{+0.02}$ & $0.34_{-0.04}^{+0.09}$ & $8.46_{-0.03}^{+0.05}$  & $-0.04_{-0.07}^{+0.04}$ & $-0.05 \pm 0.05$ \\
  NGC\_2099     & $8.82_{-0.00}^{+0.00}$ & $0.84_{-0.01}^{+0.01}$ & $10.67_{-0.02}^{+0.01}$ & $-0.06_{-0.00}^{+0.00}$ & $-0.05 \pm 0.05$ \\
  NGC\_2358     & $8.86_{-0.14}^{+0.11}$ & $0.41_{-0.13}^{+0.15}$ & $9.85_{-0.06}^{+0.07}$  & $-0.12_{-0.01}^{+0.01}$ & $-0.12 \pm 0.02$ \\
  NGC\_2548     & $8.69_{-0.05}^{+0.04}$ & $0.17_{-0.03}^{+0.06}$ & $9.35_{-0.02}^{+0.05}$  & $-0.03_{-0.05}^{+0.03}$ & $-0.12 \pm 0.05$ \\
  NGC\_2632     & $8.84_{-0.02}^{+0.02}$ & $0.06_{-0.02}^{+0.04}$ & $6.40_{-0.04}^{+0.02}$  & $0.26_{-0.02}^{+0.02}$  & $0.17 \pm 0.05$  \\
  NGC\_3532     & $8.55_{-0.01}^{+0.01}$ & $0.20_{-0.02}^{+0.02}$ & $8.44_{-0.00}^{+0.00}$  & $0.03_{-0.01}^{+0.01}$  & $-0.13 \pm 0.05$ \\
  NGC\_6633     & $8.76_{-0.06}^{+0.08}$ & $0.72_{-0.14}^{+0.09}$ & $7.97_{-0.05}^{+0.06}$  & $-0.09_{-0.05}^{+0.06}$ & $-0.12 \pm 0.05$ \\
  NGC\_6991     & $9.12_{-0.03}^{+0.04}$ & $0.44_{-0.07}^{+0.05}$ & $8.76_{-0.04}^{+0.04}$  & $-0.03_{-0.04}^{+0.04}$ & $-0.10 \pm 0.05$ \\
  Platais\_8    & $7.60_{-0.08}^{+0.08}$ & $0.27_{-0.15}^{+0.17}$ & $5.66_{-0.06}^{+0.06}$  & $-0.08_{-0.06}^{+0.05}$ & $-0.10 \pm 0.05$ \\
  RSG\_5        & $7.47_{-0.05}^{+0.08}$ & $0.57_{-0.16}^{+0.13}$ & $7.67_{-0.05}^{+0.06}$  & $-0.19_{-0.05}^{+0.04}$ & $-0.25 \pm 0.05$ \\
  Ruprecht\_147 & $9.31_{-0.07}^{+0.06}$ & $0.42_{-0.08}^{+0.11}$ & $7.44_{-0.04}^{+0.04}$  & $0.12_{-0.06}^{+0.04}$  & $0.07 \pm 0.05$  \\
  Stock\_2      & $8.73_{-0.01}^{+0.01}$ & $1.02_{-0.03}^{+0.01}$ & $7.85_{-0.01}^{+0.02}$  & $0.03_{-0.01}^{+0.01}$  & $-0.11 \pm 0.05$ \\
  Theia\_172    & $7.99_{-0.05}^{+0.11}$ & $0.29_{-0.15}^{+0.14}$ & $8.46_{-0.07}^{+0.07}$  & $-0.04_{-0.05}^{+0.05}$ & $-0.04 \pm 0.05$ \\
  Theia\_517    & $8.02_{-0.05}^{+0.08}$ & $0.32_{-0.07}^{+0.08}$ & $7.38_{-0.05}^{+0.05}$  & $-0.16_{-0.04}^{+0.05}$ & $-0.16 \pm 0.05$ \\
  UBC\_26       & $7.57_{-0.03}^{+0.05}$ & $1.07_{-0.07}^{+0.07}$ & $8.71_{-0.07}^{+0.09}$  & $0.01_{-0.05}^{+0.04}$  & $0.01 \pm 0.05$  \\
  NGC\_2682     & $9.55_{-0.03}^{+0.01}$ & $0.03_{-0.01}^{+0.05}$ & $9.76_{-0.03}^{+0.00}$  & $0.18_{-0.04}^{+0.01}$  & $0.04 \pm 0.05$  \\
  NGC\_752      & $9.19_{-0.03}^{+0.02}$ & $0.16_{-0.03}^{+0.09}$ & $8.26_{-0.04}^{+0.04}$  & $0.00_{-0.03}^{+0.00}$  & $-0.10 \pm 0.05$ \\
  NGC\_2281     & $8.81_{-0.04}^{+0.06}$ & $0.31_{-0.05}^{+0.05}$ & $8.50_{-0.04}^{+0.05}$  & $-0.03_{-0.03}^{+0.06}$ & $-0.07 \pm 0.05$ \\
  NGC\_6475     & $8.17_{-0.08}^{+0.21}$ & $0.41_{-0.08}^{+0.04}$ & $7.29_{-0.07}^{+0.02}$  & $0.11_{-0.06}^{+0.01}$  & $-0.00 \pm 0.05$ \\
  \bottomrule
  \end{tabular}
  \tablefoot{
  See the sample description in Sect.~\ref{sec:whitedwarfs}. Column (1): cluster identifier;
  Col. (2): estimated cluster age;
  Col. (3): estimated cluster extinction in the V-band;
  Col. (4): estimated cluster distance modulus;
  Col. (5): metallicity of best-fit isochrone;
  Col. (6): cluster metallicity from the RVS, used as a prior.\\
  }
\end{table*}

\begin{table*}[ht!]
  \caption{Spectral types, assumed metallicity priors, and total ages for individual cluster WDs.}
  \label{tab:individual_wd_ages}
  \centering
  \begin{tabular}{@{}lrcrc@{}}
  \toprule\toprule
  \multicolumn{1}{c}{cluster} &
  \multicolumn{1}{c}{\texttt{source\_id}} &
  \multicolumn{1}{c}{Sp. type} &
  \multicolumn{1}{c}{$[M/H]_{\text{grid}}$} &
  \multicolumn{1}{c}{$\log age$} \\
  \multicolumn{1}{c}{(1)} &
  \multicolumn{1}{c}{(2)} &
  \multicolumn{1}{c}{(3)} &
  \multicolumn{1}{c}{(4)} &
  \multicolumn{1}{c}{(5)} \\
  \midrule
  Melotte\_111  & 4008511467191955840 & DA & $-0.18$ & $8.75_{-0.04}^{+0.04}$ \\
  Melotte\_22   & 66697547870378368   & DA & $0.07$  & $8.15_{-0.04}^{+0.05}$ \\
  Melotte\_25   & 39305036729495936   & DA & $0.02$  & $8.82_{-0.03}^{+0.03}$ \\
  Melotte\_25   & 45980377978968064   & DA & $0.02$  & $8.75_{-0.04}^{+0.03}$ \\
  Melotte\_25   & 3294248609046258048 & DA & $0.02$  & $8.61_{-0.06}^{+0.07}$ \\
  Melotte\_25   & 3306722607119077120 & DA & $0.02$  & $8.84_{-0.10}^{+0.14}$ \\
  Melotte\_25   & 3308403897837092992 & DB & $0.02$  & $8.98_{-0.08}^{+0.11}$ \\
  Melotte\_25   & 3313606340183243136 & DA & $0.02$  & $9.12_{-0.16}^{+0.14}$ \\
  Melotte\_25   & 3313714023603261568 & DA & $0.02$  & $8.76_{-0.09}^{+0.13}$ \\
  NGC\_2632     & 659494049367276544  & DA & $0.26$  & $8.98_{-0.08}^{+0.15}$ \\
  NGC\_2632     & 660178942032517760  & DA & $0.26$  & $8.81_{-0.05}^{+0.05}$ \\
  NGC\_2632     & 661010005319096192  & DA & $0.26$  & $8.82_{-0.05}^{+0.04}$ \\
  NGC\_2632     & 661270898815358720  & DA & $0.26$  & $8.44_{-0.06}^{+0.07}$ \\
  NGC\_2632     & 661297901272035456  & DA & $0.26$  & $8.93_{-0.11}^{+0.17}$ \\
  NGC\_2632     & 661311267210542080  & DA & $0.26$  & $8.85_{-0.06}^{+0.06}$ \\
  NGC\_2632     & 661353224747229184  & DA & $0.26$  & $8.86_{-0.06}^{+0.08}$ \\
  NGC\_2632     & 661841163095377024  & DA & $0.26$  & $8.87_{-0.04}^{+0.04}$ \\
  NGC\_2632     & 662798086105290112  & DA & $0.26$  & $9.24_{-0.20}^{+0.24}$ \\
  NGC\_2632     & 664325543977630464  & DA & $0.26$  & $8.91_{-0.06}^{+0.10}$ \\
  NGC\_2632     & 665139697978259200  & DA & $0.26$  & $8.94_{-0.08}^{+0.15}$ \\
  RSG\_5        & 2082008971824158720 & DA & $-0.19$ & $8.30_{-0.09}^{+0.10}$ \\
  Ruprecht\_147 & 4087806832745520128 & DA & $0.12$  & $9.51_{-0.37}^{+0.43}$ \\
  Ruprecht\_147 & 4088108859141437056 & DB & $0.12$  & $9.69_{-0.40}^{+0.32}$ \\
  Ruprecht\_147 & 4183928888026931328 & DA & $0.12$  & $9.76_{-0.37}^{+0.27}$ \\
  Ruprecht\_147 & 4184196073644880000 & DA & $0.12$  & $9.76_{-0.38}^{+0.28}$ \\
  Stock\_2      & 458778927573447168  & DA & $0.03$  & $9.38_{-0.26}^{+0.47}$ \\
  Theia\_517    & 2170776080281869056 & DA & $-0.16$ & $8.59_{-0.09}^{+0.10}$ \\
  \bottomrule
  \end{tabular}
  \tablefoot{
  Column (1): cluster identifier;
  Col. (2): \textit{Gaia} DR4 \texttt{source\_id};
  Col. (3): Spectral type;
  Col. (4): assumed metallicity;
  Col. (5): total age.\\
  }
\end{table*}

\begin{table*}[ht!]
  \caption{Comparison of cluster ages from WDs and isochrone fitting.}
  \label{tab:age_comparison_wd}
  \centering
  \begin{tabular}{@{}lcccc@{}}
  \toprule\toprule
  \multicolumn{1}{c}{cluster} &
  \multicolumn{1}{c}{isochrone $\log age$} &
  \multicolumn{1}{c}{$N_{\text{WD}}$} &
  \multicolumn{1}{c}{WD $\log age$} &
  \multicolumn{1}{c}{Tension ($\sigma$)} \\
  \multicolumn{1}{c}{(1)} &
  \multicolumn{1}{c}{(2)} &
  \multicolumn{1}{c}{(3)} &
  \multicolumn{1}{c}{(4)} &
  \multicolumn{1}{c}{(5)} \\
  \midrule
  Melotte\_111  & $8.61_{-0.27}^{+0.27}$ & 1  & $8.75 \pm 0.04$ & $0.5$ \\
  Melotte\_22   & $8.08_{-0.01}^{+0.00}$ & 1  & $8.15 \pm 0.05$ & $1.7$ \\
  Melotte\_25   & $8.92_{-0.09}^{+0.07}$ & 7  & $8.76 \pm 0.08$ & $1.3$ \\
  NGC\_2632     & $8.84_{-0.02}^{+0.02}$ & 11 & $8.84 \pm 0.14$ & $0.1$ \\
  RSG\_5        & $7.47_{-0.05}^{+0.08}$ & 1  & $8.30 \pm 0.09$ & $7.3$ \\
  Ruprecht\_147 & $9.31_{-0.07}^{+0.06}$ & 4  & $9.71 \pm 0.12$ & $2.8$ \\
  Stock\_2      & $8.73_{-0.01}^{+0.01}$ & 1  & $9.38 \pm 0.37$ & $1.8$ \\
  Theia\_517    & $8.02_{-0.05}^{+0.08}$ & 1  & $8.59 \pm 0.09$ & $4.9$ \\
  \bottomrule
  \end{tabular}
  \tablefoot{
  Column (1): cluster identifier;
  Col. (2): estimated age from isochrones;
  Col. (3): number of WDs;
  Col. (4): estimated age from WD;
  Col. (5): difference in $\sigma$.\\
  }
\end{table*}

\begin{table*}[ht!]
  \caption{Results of the Bayesian isochrone fits for the fundamental OC parameters of the new clusters. }
  \label{tab:cluster_ages_new_clusters}
  \centering
  \begin{tabular}{@{}lcccc@{}}
  \toprule\toprule
  \multicolumn{1}{c}{cluster} &
  \multicolumn{1}{c}{$\log age$} &
  \multicolumn{1}{c}{$A_V$} &
  \multicolumn{1}{c}{$\mu$} &
  \multicolumn{1}{c}{$[M/H]_{\text{post}}$} \\
  \multicolumn{1}{c}{(1)} &
  \multicolumn{1}{c}{(2)} &
  \multicolumn{1}{c}{(3)} &
  \multicolumn{1}{c}{(4)} &
  \multicolumn{1}{c}{(5)} \\
  \midrule
  GaiaDR4\_OC\_1 & $7.81_{-0.41}^{+0.40}$ & $0.85_{-0.15}^{+0.15}$ & $12.34_{-0.33}^{+0.33}$ & $-0.24_{-0.18}^{+0.17}$ \\
  GaiaDR4\_OC\_2 & $8.94_{-0.17}^{+0.18}$ & $1.22_{-0.19}^{+0.20}$ & $14.23_{-0.29}^{+0.35}$ & $-0.23_{-0.18}^{+0.17}$ \\
  GaiaDR4\_OC\_3 & $7.74_{-0.20}^{+0.28}$ & $2.31_{-0.09}^{+0.08}$ & $13.44_{-0.18}^{+0.19}$ & $-0.24_{-0.17}^{+0.16}$ \\
  GaiaDR4\_OC\_4 & $8.90_{-0.33}^{+0.17}$ & $1.21_{-0.19}^{+0.22}$ & $13.12_{-0.37}^{+0.41}$ & $-0.25_{-0.17}^{+0.17}$ \\
  GaiaDR4\_OC\_5 & $8.21_{-0.28}^{+0.39}$ & $1.99_{-0.16}^{+0.14}$ & $13.03_{-0.41}^{+0.27}$ & $-0.25_{-0.17}^{+0.17}$ \\
  GaiaDR4\_OC\_6 & $8.78_{-0.24}^{+0.18}$ & $2.67_{-0.19}^{+0.16}$ & $12.18_{-0.33}^{+0.32}$ & $-0.25_{-0.17}^{+0.17}$ \\
  GaiaDR4\_OC\_7 & $8.17_{-0.59}^{+0.46}$ & $1.48_{-0.16}^{+0.15}$ & $12.46_{-0.31}^{+0.34}$ & $-0.26_{-0.16}^{+0.18}$ \\
  GaiaDR4\_OC\_8  & $8.86_{-0.32}^{+0.37}$ & $0.75_{-0.15}^{+0.13}$ & $12.74_{-0.25}^{+0.28}$ & $-0.30_{-0.14}^{+0.17}$ \\
  GaiaDR4\_OC\_9 & $7.94_{-0.83}^{+0.63}$ & $2.33_{-0.19}^{+0.18}$ & $13.72_{-0.34}^{+0.56}$ & $-0.25_{-0.18}^{+0.16}$ \\
  GaiaDR4\_OC\_10 & $8.82_{-0.19}^{+0.15}$ & $1.64_{-0.16}^{+0.15}$ & $12.99_{-0.20}^{+0.20}$ & $-0.27_{-0.16}^{+0.17}$ \\
  GaiaDR4\_OC\_11 & $8.61_{-0.28}^{+0.22}$ & $1.35_{-0.15}^{+0.14}$ & $12.79_{-0.23}^{+0.23}$ & $-0.27_{-0.16}^{+0.17}$ \\
  \midrule
  BDSB\_82     & $7.79_{-0.85}^{+1.03}$ & $2.03_{-0.40}^{+0.41}$ & $10.88_{-0.71}^{+1.59}$ & $-0.25_{-0.17}^{+0.17}$ \\
  CWNU\_403    & $8.88_{-0.23}^{+0.21}$ & $0.94_{-0.18}^{+0.16}$ & $11.41_{-0.25}^{+0.27}$ & $-0.33_{-0.12}^{+0.19}$ \\
  CWNU\_425    & $8.41_{-0.55}^{+0.34}$ & $0.89_{-0.15}^{+0.14}$ & $11.58_{-0.25}^{+0.25}$ & $-0.27_{-0.16}^{+0.18}$ \\
  CWNU\_1809   & $8.56_{-0.22}^{+0.19}$ & $2.16_{-0.14}^{+0.14}$ & $12.17_{-0.18}^{+0.19}$ & $-0.24_{-0.17}^{+0.16}$ \\
  CWNU\_2623   & $8.32_{-0.21}^{+0.27}$ & $3.58_{-0.17}^{+0.13}$ & $12.13_{-0.21}^{+0.19}$ & $-0.21_{-0.20}^{+0.15}$ \\
  CWNU\_2687   & $8.43_{-0.27}^{+0.27}$ & $1.63_{-0.18}^{+0.17}$ & $12.79_{-0.23}^{+0.23}$ & $-0.26_{-0.16}^{+0.17}$ \\
  CWNU\_2942   & $8.87_{-0.37}^{+0.19}$ & $1.49_{-0.22}^{+0.24}$ & $13.44_{-0.20}^{+0.22}$ & $-0.28_{-0.15}^{+0.18}$ \\
  CWNU\_2981   & $7.88_{-0.48}^{+0.60}$ & $1.72_{-0.29}^{+0.14}$ & $13.08_{-0.38}^{+0.27}$ & $-0.26_{-0.17}^{+0.18}$ \\
  CWNU\_3039   & $8.87_{-0.30}^{+0.26}$ & $1.29_{-0.20}^{+0.18}$ & $12.26_{-0.39}^{+0.36}$ & $-0.25_{-0.17}^{+0.17}$ \\
  CWNU\_3048   & $9.47_{-0.16}^{+0.32}$ & $2.91_{-0.22}^{+0.20}$ & $12.76_{-0.48}^{+0.43}$ & $-0.22_{-0.18}^{+0.15}$ \\
  CWNU\_3071   & $8.38_{-0.24}^{+0.25}$ & $1.54_{-0.14}^{+0.12}$ & $12.52_{-0.23}^{+0.24}$ & $-0.25_{-0.17}^{+0.17}$ \\
  CWNU\_3074   & $8.31_{-0.82}^{+0.54}$ & $1.79_{-0.17}^{+0.16}$ & $11.47_{-0.27}^{+0.25}$ & $-0.26_{-0.17}^{+0.18}$ \\
  CWNU\_3084   & $8.68_{-0.25}^{+0.19}$ & $1.63_{-0.16}^{+0.13}$ & $11.82_{-0.25}^{+0.24}$ & $-0.22_{-0.18}^{+0.15}$ \\
  CWNU\_3109   & $9.36_{-0.11}^{+0.13}$ & $1.66_{-0.15}^{+0.17}$ & $13.66_{-0.32}^{+0.24}$ & $-0.20_{-0.16}^{+0.14}$ \\
  CWNU\_3124   & $8.90_{-0.28}^{+0.30}$ & $0.83_{-0.17}^{+0.17}$ & $13.04_{-0.35}^{+0.38}$ & $-0.26_{-0.17}^{+0.17}$ \\
  CWNU\_3206   & $8.65_{-0.72}^{+0.32}$ & $1.57_{-0.21}^{+0.22}$ & $12.92_{-0.33}^{+0.33}$ & $-0.25_{-0.17}^{+0.17}$ \\
  CWNU\_3282   & $9.56_{-0.06}^{+0.07}$ & $2.08_{-0.12}^{+0.07}$ & $14.63_{-0.21}^{+0.14}$ & $-0.27_{-0.13}^{+0.16}$ \\
  CWNU\_3300   & $8.95_{-0.54}^{+0.18}$ & $0.57_{-0.19}^{+0.26}$ & $14.80_{-0.30}^{+0.36}$ & $-0.24_{-0.18}^{+0.16}$ \\
  CWNU\_3316   & $9.46_{-0.30}^{+0.34}$ & $1.26_{-0.27}^{+0.41}$ & $13.42_{-0.40}^{+0.72}$ & $-0.18_{-0.21}^{+0.14}$ \\
  CWNU\_3319   & $9.46_{-0.16}^{+0.22}$ & $1.37_{-0.17}^{+0.17}$ & $13.32_{-0.41}^{+0.36}$ & $-0.24_{-0.17}^{+0.16}$ \\
  CWNU\_3375   & $8.94_{-0.24}^{+0.15}$ & $0.84_{-0.21}^{+0.21}$ & $14.10_{-0.29}^{+0.31}$ & $-0.25_{-0.17}^{+0.17}$ \\
  CWNU\_3482   & $8.95_{-0.11}^{+0.08}$ & $1.46_{-0.10}^{+0.12}$ & $13.74_{-0.16}^{+0.17}$ & $-0.29_{-0.14}^{+0.16}$ \\
  CWNU\_3546   & $8.72_{-0.11}^{+0.13}$ & $2.27_{-0.15}^{+0.13}$ & $13.73_{-0.18}^{+0.19}$ & $-0.23_{-0.17}^{+0.15}$ \\
  CWNU\_3602   & $8.93_{-0.11}^{+0.10}$ & $1.73_{-0.15}^{+0.16}$ & $14.37_{-0.31}^{+0.32}$ & $-0.21_{-0.17}^{+0.14}$ \\
  CWNU\_3677   & $8.36_{-0.27}^{+0.29}$ & $1.22_{-0.18}^{+0.13}$ & $13.42_{-0.24}^{+0.24}$ & $-0.23_{-0.17}^{+0.16}$ \\
  CWNU\_4036   & $8.60_{-0.28}^{+0.26}$ & $1.03_{-0.18}^{+0.16}$ & $13.11_{-0.31}^{+0.27}$ & $-0.25_{-0.17}^{+0.17}$ \\
  CWNU\_4056   & $7.85_{-0.30}^{+0.35}$ & $1.24_{-0.09}^{+0.09}$ & $13.51_{-0.21}^{+0.20}$ & $-0.27_{-0.15}^{+0.17}$ \\
  CWNU\_4293   & $8.59_{-0.29}^{+0.23}$ & $1.77_{-0.19}^{+0.16}$ & $13.15_{-0.26}^{+0.29}$ & $-0.26_{-0.16}^{+0.16}$ \\
  FSR\_1025    & $8.71_{-0.18}^{+0.13}$ & $1.42_{-0.17}^{+0.17}$ & $13.82_{-0.28}^{+0.27}$ & $-0.21_{-0.18}^{+0.14}$ \\
  NGC\_2368    & $8.62_{-0.31}^{+0.23}$ & $1.14_{-0.18}^{+0.16}$ & $12.01_{-0.26}^{+0.25}$ & $-0.26_{-0.16}^{+0.17}$ \\
  Patchick\_90 & $8.83_{-0.21}^{+0.15}$ & $2.07_{-0.15}^{+0.15}$ & $13.20_{-0.25}^{+0.22}$ & $-0.21_{-0.18}^{+0.15}$ \\
  Ruprecht\_4  & $9.00_{-0.12}^{+0.11}$ & $1.45_{-0.16}^{+0.12}$ & $12.53_{-0.23}^{+0.24}$ & $-0.37_{-0.09}^{+0.20}$ \\
  SAI\_72      & $8.74_{-0.17}^{+0.17}$ & $1.96_{-0.23}^{+0.16}$ & $12.66_{-0.26}^{+0.23}$ & $-0.23_{-0.17}^{+0.16}$ \\
  Saurer\_1    & $9.63_{-0.11}^{+0.12}$ & $0.65_{-0.12}^{+0.11}$ & $15.16_{-0.21}^{+0.32}$ & $-0.25_{-0.15}^{+0.17}$ \\
  UBC\_613     & $6.98_{-0.32}^{+0.86}$ & $2.16_{-0.12}^{+0.11}$ & $12.92_{-0.41}^{+0.37}$ & $-0.23_{-0.18}^{+0.16}$ \\
  UBC\_1291    & $8.30_{-0.62}^{+0.46}$ & $1.28_{-0.23}^{+0.19}$ & $13.44_{-0.36}^{+0.33}$ & $-0.23_{-0.18}^{+0.16}$ \\
  UBC\_1294    & $8.38_{-0.43}^{+0.27}$ & $1.05_{-0.14}^{+0.13}$ & $12.29_{-0.22}^{+0.22}$ & $-0.25_{-0.17}^{+0.17}$ \\
  UBC\_1338    & $8.14_{-0.17}^{+0.23}$ & $1.45_{-0.10}^{+0.08}$ & $12.81_{-0.21}^{+0.17}$ & $-0.20_{-0.19}^{+0.14}$ \\
  Waterloo\_7  & $7.56_{-0.35}^{+0.46}$ & $1.37_{-0.10}^{+0.10}$ & $12.22_{-0.22}^{+0.21}$ & $-0.26_{-0.17}^{+0.17}$ \\
  \bottomrule
  \end{tabular}
  \tablefoot{
  See the discussion of general trends in Sect.~\ref{subsec:new-clusters}. Column (1): cluster identifier;
  Col. (2): estimated cluster age;
  Col. (3): estimated cluster extinction in the V-band;
  Col. (4): estimated cluster distance modulus;
  Col. (5): metallicity of best-fit isochrone.\\
  }
\end{table*}

\FloatBarrier
\begin{table*}[h!]
    \caption{Cluster RVs and number of sources excluded (extract). }
    \label{table:rv_cluster}
    \centering
    {\small
    \begin{tabular}{lrrrrrrrrrrrrrrrrr@{ $\pm$ }l}
    \hline\hline
    \multicolumn{1}{c}{Cluster} & nb stars & \multicolumn{15}{c}{nb excluded} & \multicolumn{2}{c}{RV [${\rm km\,s}^{-1}$]} \\
    \cline{3-17}
    \multicolumn{1}{c}{(1)} & \multicolumn{1}{c}{(2)} & \multicolumn{1}{c}{(3)} & \multicolumn{1}{c}{(4)} & \multicolumn{1}{c}{(5)} & \multicolumn{1}{c}{(6)} & \multicolumn{1}{c}{(7)} & \multicolumn{1}{c}{(8)} & \multicolumn{1}{c}{(9)} & \multicolumn{1}{c}{(10)} & \multicolumn{1}{c}{(11)} & \multicolumn{1}{c}{(12)} & \multicolumn{1}{c}{(13)} & \multicolumn{1}{c}{(14)} & \multicolumn{1}{c}{(15)} & \multicolumn{1}{c}{(16)} & \multicolumn{1}{c}{(17)} & \multicolumn{2}{c}{(18)} \\ 
    \hline
            ASCC\_108 & 147 &   5 &   0 &  11 &   0 &   0 &   0 &   0 &   1 &   0  &  1  &  0 &   0 &   0 &   0 &   0&  -7.54 &  2.50 \\
             ASCC\_11 & 140 &   7 &   0 &  14 &   0 &   0 &   0 &   0 &   2 &   0  &  5  &  0 &   0 &   0 &   0 &   0& -15.89 &  2.21 \\
            ASCC\_113 & 207 &   4 &   0 &  24 &   2 &   0 &   0 &   0 &   1 &   0  &  7  &  0 &   1 &   0 &   0 &   0&  -4.07 &  0.87 \\
               \multicolumn{1}{c}{...} & ... & ... & ... & ... & ...  & ... & ... & ... & ... & ...  & ... & ... & ... & ... & ... & ... & \multicolumn{2}{c}{...} \\
            NGC\_2287 & 464 &  25 &   0 &  62 &   2 &   1 &   0 &   0 &  10 &   0  & 17  &  0 &   0  &  0 &   0  &  0 & 24.80 &  0.65 \\
               \multicolumn{1}{c}{...} & ... & ... & ... & ... & ...  & ... & ... & ... & ... & ...  & ... & ... & ... & ... & ... & ... & \multicolumn{2}{c}{...} \\
               \hline
    \end{tabular}
    }
    \tablefoot{
    See the sample selection in Sect.~\ref{sec:RVvariability}. Column (1): cluster name; column (2): number of stars with high-confidence membership;
    columns (3) to (17) list the number of stars that were excluded based on the following criteria:
    (3): \texttt{nss\_acceleration\_astro},
    (4): \texttt{nss\_acceleration\_astro\_supp},
    (5): \texttt{nss\_masses},
    (6): \texttt{nss\_masses\_supp},
    (7): \texttt{nss\_multiple\_orbits},
    (8): \texttt{nss\_multiple\_orbits\_supp},
    (9): \texttt{nss\_non\_linear\_spectro},
    (10): \texttt{nss\_two\_body\_orbit},
    (11): \texttt{nss\_two\_body\_orbit\_supp},
    (12): \texttt{rvs\_two\_body\_orbit},
    (13): \texttt{vari\_cepheid},
    (14): \texttt{vari\_eclipsing\_binary},
    (15): \texttt{vari\_long\_period\_variable},
    (16): \texttt{vari\_rotation\_modulation};
    (17): \texttt{vari\_rrlyrae};
    column(18): cluster RV and its uncertainty.\\
    This table is released as part of Table~\ref{tab:mean_cluster_params}.\\
    The full table is available at the CDS.
    }
\end{table*}

\begin{table*}[h!]
    \caption{Stellar RVs and exclusion criteria (extract).}   
    \label{table:rv_cluster_stars}
    \centering
    \begin{tabular}{lrr@{ $\pm$ }lrr}  
    \hline\hline
    \multicolumn{1}{c}{Cluster} & \multicolumn{1}{c}{source\_id} & \multicolumn{2}{c}{RV [${\rm km\,s}^{-1}$]} & \multicolumn{1}{c}{exclude reason} & \multicolumn{1}{c}{z-score} \\
    \multicolumn{1}{c}{(1)} & \multicolumn{1}{c}{(2)} & \multicolumn{2}{c}{(3)} & \multicolumn{1}{c}{(4)} & \multicolumn{1}{c}{(5)} \\
    \hline
        ASCC\_108 & 2072169888963651200 &  -20.57 &    7.69 &                  &  -1.61 \\
        ASCC\_108 & 2072202805594949120 &  -12.80 &    4.08 &                  &  -1.10 \\
        ASCC\_108 & 2072210845773500544 &  -14.06 &    3.78 & 001000000000000  &  -1.44 \\
        \multicolumn{1}{c}{...} & \multicolumn{1}{c}{...} & \multicolumn{2}{c}{...} & \multicolumn{1}{c}{...} & ...  \\
        NGC\_2287 & 2932991389300249984 &   21.69 &    1.95 &                 &   -1.51 \\
        NGC\_2287 & 2933039699093563008 &   23.83 &    2.18 &                 &   -0.42 \\
        NGC\_2287 & 2933044681255574272 &   27.86 &    4.54 & 001000000100000 &    0.67 \\
        \multicolumn{1}{c}{...} & \multicolumn{1}{c}{...} & \multicolumn{2}{c}{...} & \multicolumn{1}{c}{...} & ...  \\
  \hline
    \end{tabular}
    \tablefoot{
    Column (1): cluster name; column (2): \textit{Gaia} DR4 source\_id;
    column (3): RV and its uncertainty.
    column (4): criteria used to exclude this star (if not blank);
    this is a bit pattern with the bits in the following order:
    [1]: \texttt{nss\_acceleration\_astro},
    [2]: \texttt{nss\_acceleration\_astro\_supp},
    [3]: \texttt{nss\_masses},
    [4]: \texttt{nss\_masses\_supp},
    [5]: \texttt{nss\_multiple\_orbits},
    [6]: \texttt{nss\_multiple\_orbits\_supp},
    [7]: \texttt{nss\_non\_linear\_spectro},
    [8]: \texttt{nss\_two\_body\_orbit},
    [9]: \texttt{nss\_two\_body\_orbit\_supp},
    [10]: \texttt{rvs\_two\_body\_orbit},
    [11]: \texttt{vari\_cepheid},
    [12]: \texttt{vari\_eclipsing\_binary},
    [13]: \texttt{vari\_long\_period\_variable},
    [14]: \texttt{vari\_rotation\_modulation};
    [15]: \texttt{vari\_rrlyrae};
    column (5): z-score, comparing the star's RV offset to the cluster RV, normalised by the star's RV uncertainty
    (which also includes the cluster RV uncertainty in quadrature).\\
    This table is released as part of Table~\ref{tab:membership_catalogue}.\\
    The full table is available at the CDS.
    }
\end{table*}

\FloatBarrier 

\section{Bivariate smoothing} 
\label{app:bivariate_smoothing}

Following Eq. C.1 of \cite{Poggio:2022}, we performed the smoothing of $V_R$ in the space of $V_{\phi}$ versus R (see Sect. \ref{sec:OCkinematics}) using a bivariate kernel density estimator:
\begin{equation}
     \overline{V}_R \, (R,V_{\phi})= \frac{\sum^N_i {V_R}_i \, K\left( \frac{R-R_i}{h_R}\right) \,  K\left(\frac{V_{\phi}-V_{\phi,i}}{h_{V\phi}}\right)}{\sum^N_i K\left( \frac{R-R_i}{h_R}\right) \,  K\left(\frac{V_{\phi}-V_{\phi,i}}{h_{V\phi}}\right)} \quad,
    \label{equation:smoothing}
\end{equation} 
where $N$ is the total number of clusters in our sample, while $R_i$, $V_{\phi,i}$ and ${V_R}_i$ are, respectively, the Galactocentric radius, the azimuthal and RV of the i-th cluster. $K$ is an Epanechnikov kernel, with bandwidth $h_R$ along the R-coordinate, and $h_{V\phi}$ along $V_{\phi}$. We tested the impact of different possible choices for $h_R$ and $h_{V\phi}$. As expected, very small bandwidth values produce noisy maps, whereas large values lead to over-smoothing. We therefore adopted values that reasonably balance these two effects. The map obtained with $h_R=300$ pc and $h_{V\phi}=3$ km/s is shown in Fig. \ref{fig:ridges_Vphi_vs_R_colVR}. 

\clearpage 
    
\section{Crowded field evaluation for globular clusters} 
\label{app:crowd}

\begin{figure}[h!]
        \includegraphics[width=0.5\textwidth]{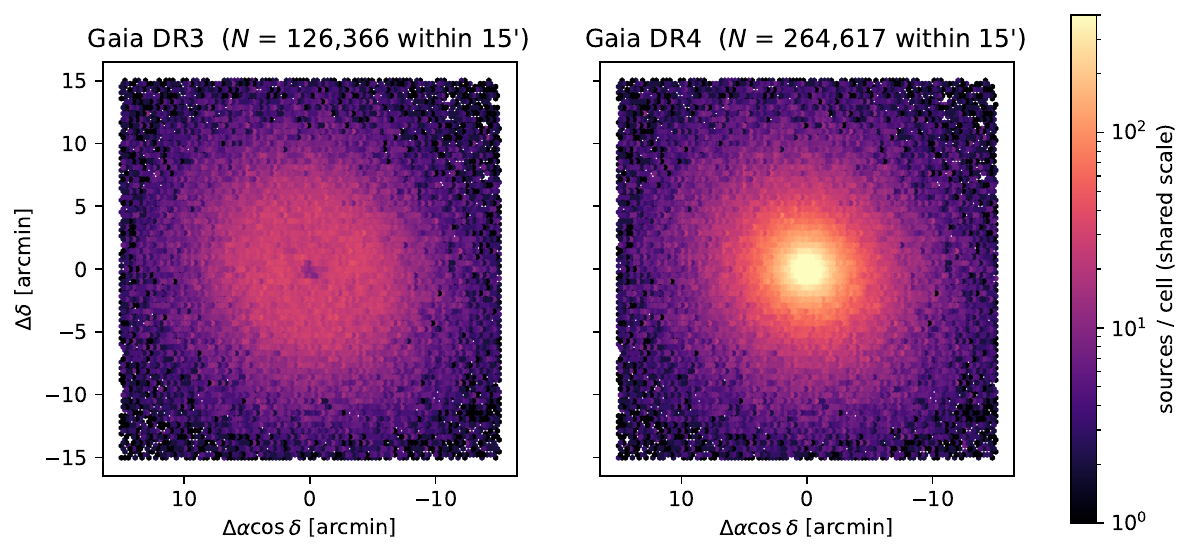}
        \includegraphics[width=0.5\textwidth]{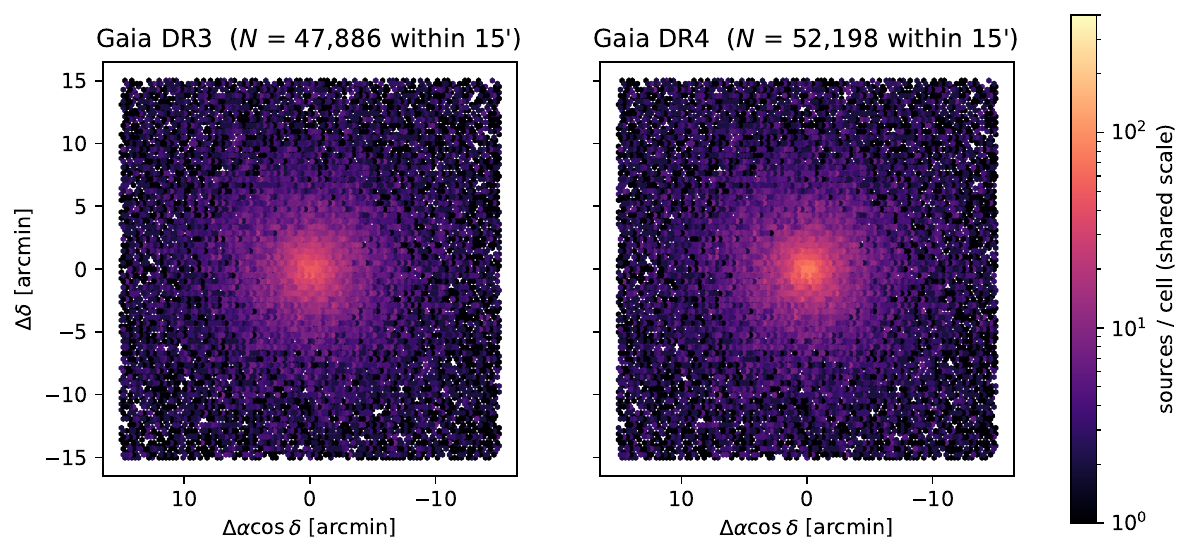}
        \includegraphics[width=0.5\textwidth]{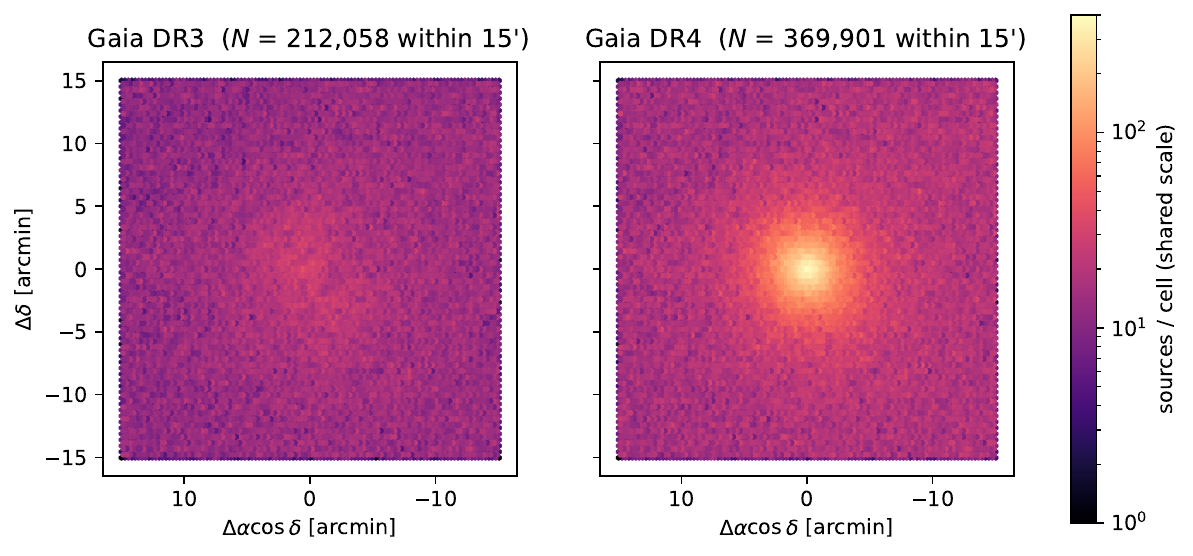}
        \includegraphics[width=0.5\textwidth]{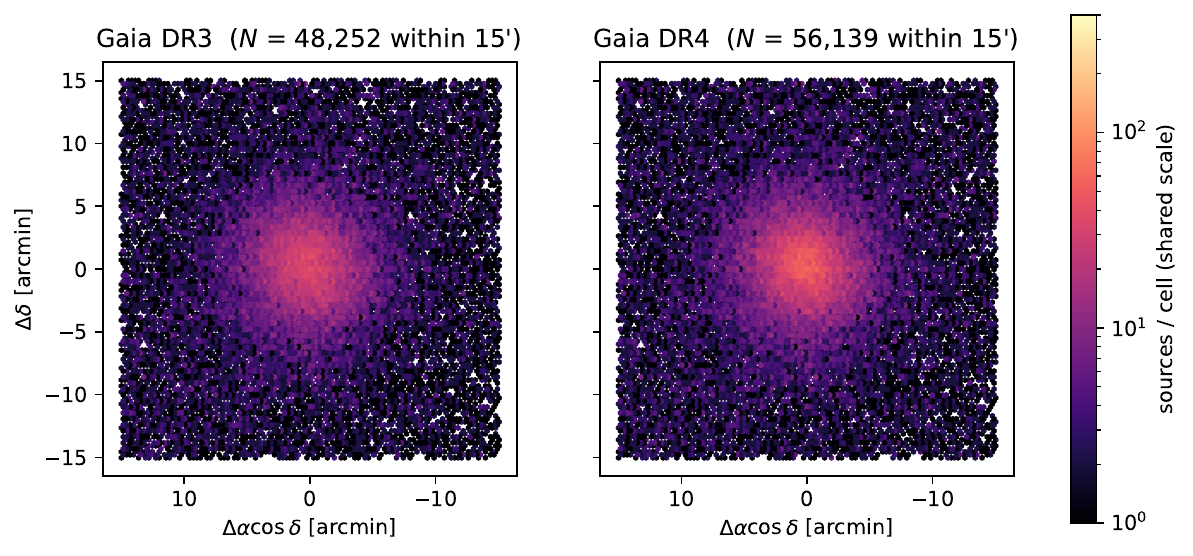}
        \caption{Comparison of the number density of stars, similar to Fig.~\ref{fig:map_omega}, in the core of the GCs 47\,Tuc (top left), M\,4 (top right), M\,22 (bottom left), and NGC\,4372 (bottom right). For each cluster, the left panel shows DR3 and the right panel DR4. The total number of displayed sources is indicated in each panel title line.} 
        \label{fig:map_GC_crowded}
\end{figure}

\begin{figure}[h!]
    \centering
        \includegraphics[width=0.38\textwidth]{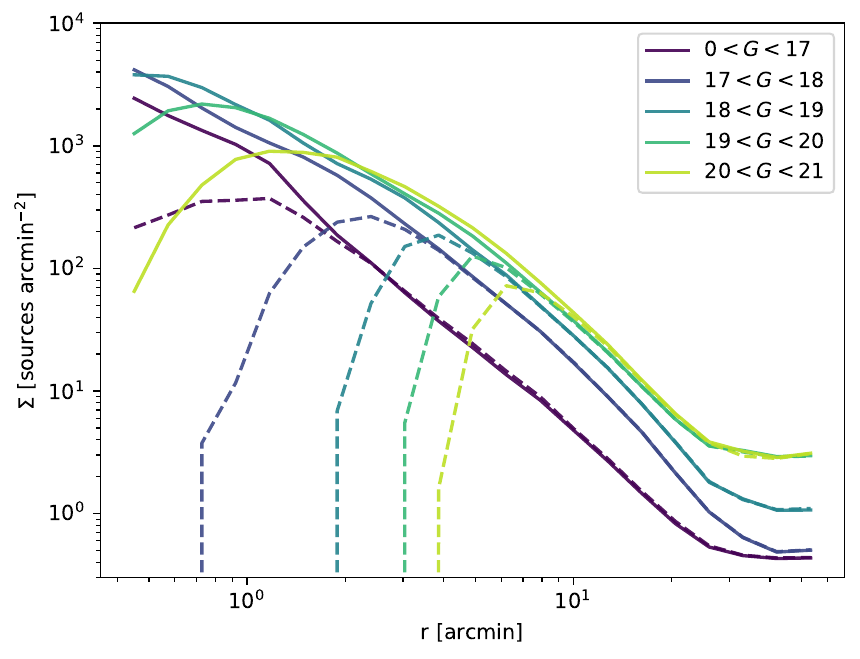}
        \includegraphics[width=0.38\textwidth]{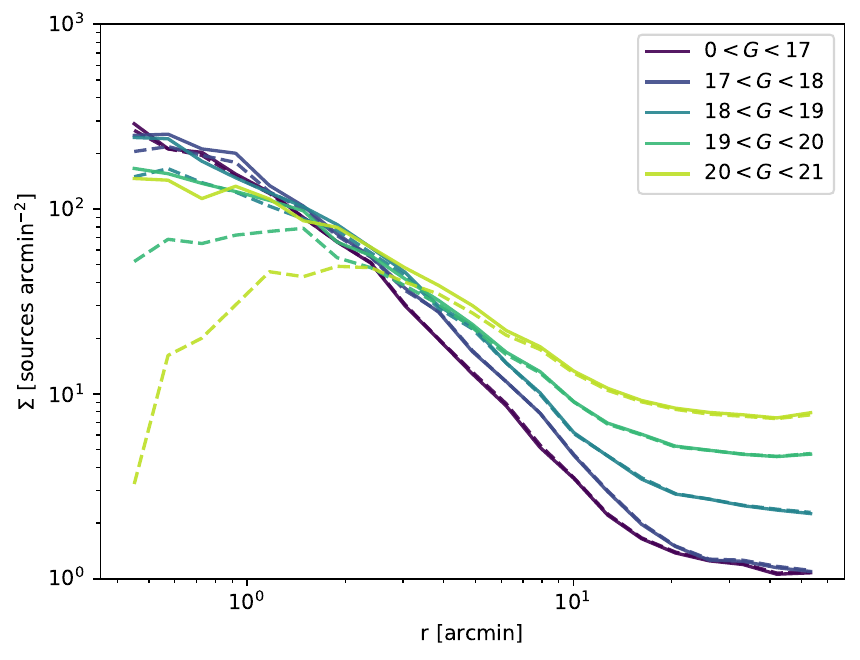}
        \includegraphics[width=0.38\textwidth]{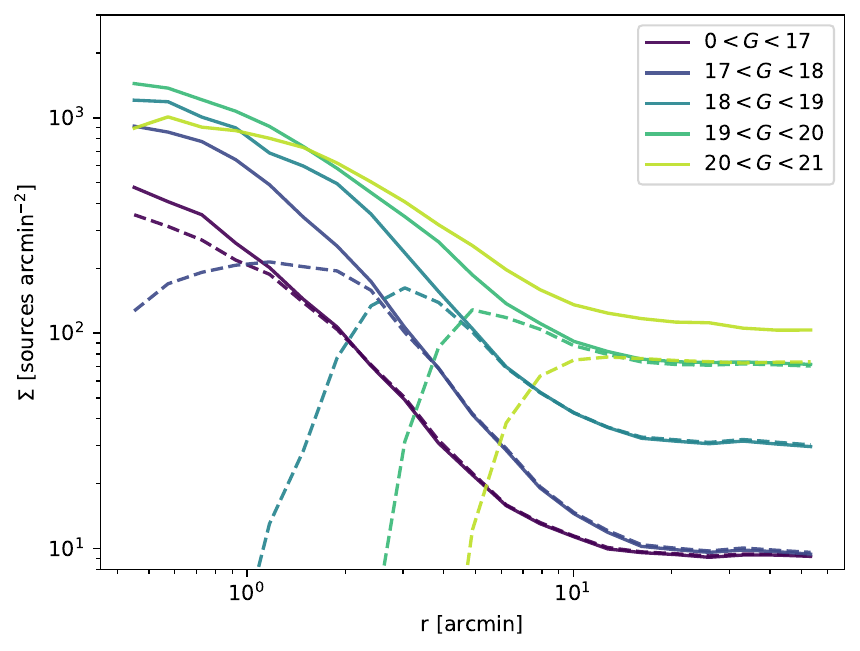}
        \includegraphics[width=0.38\textwidth]{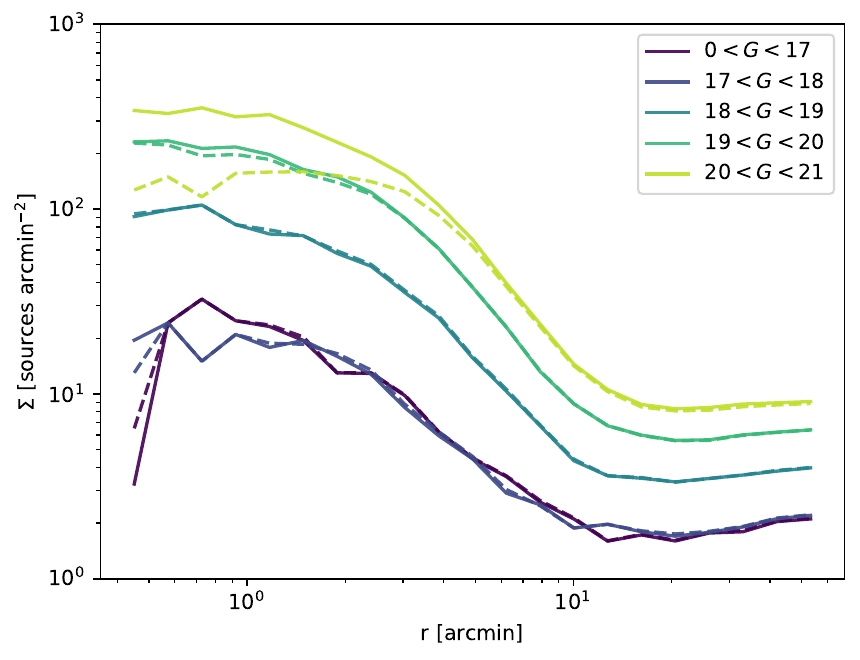}
        \caption{Comparison of the density of sources, similar to Fig.~\ref{fig:rad_omega}, in the centre of the GCs 47\,Tuc (top left), M\,4 (top right), M\,22 (bottom left), and NGC\,4372 (bottom right), as a function of radius, in DR3 (dashed lines) and DR4 (solid lines), in different magnitude bins, as labelled.}
        \label{fig:rad_GC_crowded}
\end{figure}

\end{appendix}

\end{document}